\documentclass[fleqn,usenatbib]{mnras}
\usepackage{graphicx}	
\usepackage{amsmath}	
\usepackage{mathtools}
\usepackage{amssymb}	
\usepackage{comment,orcidlink}

\usepackage{threeparttable}
\usepackage{caption}

\def\msun{{\rm M_{\odot}}}
\newcommand\rsun{{\rm R_{\odot}}}

\def\be{\begin{equation}}
\def\ee{\end{equation}}

\def\del#1{{}}
\newcommand\mearth{{\,{\rm M}_{\oplus}}}
\newcommand\mj{{\,{\rm M}_{\rm J}}}
\newcommand\rj{{\,{\rm R}_{\rm J}}}

\usepackage[normalem]{ulem}

\newcommand\MSunPerYear{~${\rm M_{\odot}}$~yr$^{-1}$\,}

\newcommand{\bref}[1]{{ #1}}

\title[Planets in binaries]{Planet formation in binaries}

\author[Nayakshin et al.]{Sergei Nayakshin$^{1 \orcidlink{0000-0002-6166-2206}}$, Luyao Zhang$^{1}$, Clement Baruteau$^2$, Philippe Thebault$^3$, and Fabo Feng$^{4 \orcidlink{0000-0001-6039-0555}}$ \\
$^{1}$School of Physics and Astronomy, University of  Leicester, Leicester, LE1 7RH, UK. \\
$^2$ IRAP, Universit\'e de Toulouse, CNRS, Toulouse, France\\
$^3$ LIRA, Observatoire de Paris, Université PSL, 5 Place Jules Janssen, 92195 Meudon, France\\
$^4$ Tsung-Dao Lee Institute \& School of Physics and Astronomy, Shanghai Jiao Tong University, Shanghai 201210, China\\
}

\date{Accepted XXX. Received YYY; in original form ZZZ}

\pubyear{2026}

\begin{document}
\label{firstpage}
\pagerange{\pageref{firstpage}--\pageref{lastpage}}

\maketitle

\begin{abstract}
Developed for single stars, Core Accretion theory posits that planets grow over Millions of years in dynamically cold near circular orbits. We have recently detailed how gas giants and Brown Dwarfs (BDs) may form in violent environments of tight binary systems by Gravitational Instability (GI). Here we argue that GI can explain all types of planets in binaries. In 1951, Gerard Kuiper hypothesised that planets smaller than Jupiter are remnants of tidally disrupted GI fragments.  Simulations of planet formation in single stars confirmed Kuiper's hypothesis viability but did not yield robust discriminants from Core Accretion. We perform 2D hydrodynamical simulations of GI fragment dynamics during growth of single and binary stars. Our models include treatment of fragment internal evolution, and can produce planets of all masses within binaries as tight as $\sim 15$~au naturally. Our simulations predict that, in tight binaries, smaller planets must be smaller, gas giants more massive, and the intermediate mass ($10\mearth$) planets must be exceedingly rare. Furthermore, GI-made planets must be partially suppressed in tight binaries but over-abundant in wide binaries. We show that observations are consistent with these predictions, and point out examples of observed systems where alternatives to GI are firmly excluded. Our simulations also yield circumbinary planets around binaries wider than tens of au. Observations of planets/BDs in binary systems with TESS, GAIA, ROMAN, and other telescopes will constrain the inner workings of GI and finally turn it into a predictive theory of planet formation.

\end{abstract}

\begin{keywords}
protoplanetary discs -- planets and satellites: formation -- stars: formation -- binaries: general -- brown dwarfs
\end{keywords}


\section{Introduction}\label{sec:introduction}

In total, 851 binary or multiple stellar systems hosting  S-type planets\footnote{"S-type": satellite type}, i.e., planets orbiting one of the stars, are known at this time \citep{Thebault_25_planets_in_binaries}. Forming the planets in the tightest of binaries, here defined as those with separation $a_{\rm bin}\le 30$~au, is an accute challenge to the two classic planet formation theories. In the Core Accretion framework, planets grow in dynamically quiet environments \citep[][]{Safronov72,Wetherill90} over time scales exceeding Myrs \citep{PollackEtal96,IdaLin04b,Mordasini14,Bern20-2}. The circumprimary discs in tight binary systems are expected to be too low mass, hot, more perturbed and short lived for CA to work \citep[e.g.,][]{Thebault_15_Stype_binaries,Nigioni_26_planets_in_binaries}. Disc fragmention via classic Gravitational Instability \citep[e.g.,][]{KratterL16} can yield giant planets as quickly as $\lesssim 10^4$ years, but its domain of operation is beyond 50 au \citep{Rafikov05,Clarke09,KratterEtal10}, whereas circum-primary discs in tight binaries are expected to be truncated to $\sim$ a qurater of $a_{\rm bin}$ \citep{Artymowicz94}, depending on disc viscosity and binary eccentricity.

\cite{Kuiper51b} hypothesised that the planets in the Solar System all began as much larger molecular gas fragments, with initial mass $M_{\rm p}\sim 3\mj$. In his scenario, dust grew and sedimented to the centres of the clumps, making solid cores there. Those closest to the Sun lost their envelopes due to stellar tides, whereas giant planets lost various fractions of the initial gas envelope. There were a number of inconsistencies in the hypothesis, i.e., the clumps needed to be relatively long lived for the dust to grow \citep{McCreaWilliams65} yet disrupted when appropriate \citep{HW75}, and be hatched by GI as close to the Sun as $R\sim 1$~au \citep[this is impossible due to the disc cooling constraints, see][]{Gammie01,Rafikov05}.

Modern hydrodynamical simulations show that Kuiper's hypothesis can be made self-consistent \citep{BoleyEtal10,Nayakshin10c,ChaNayakshin11a} if physical processes that were not known in the previous century are taken into account. While disc fragmentation hatches gas fragments only at $R\gtrsim 50$~au, the fragments usually migrate inward in as little as $\sim 5,000$ years \citep{VB06,MachidaEtal10,MichaelEtal11,BaruteauEtal11}, which is just long enough to hatch the cores within the planets \citep{Boss98,HS08,Nayakshin10b}. Additionally, processes such as pebble accretion \citep{HN18,Baehr19-pebble-accretion} and gas accretion on GI fragments \citep{Stamatellos_07_BDs,VB10,ZhuEtal12a} can give rise to a very wide range of outcomes -- objects with masses from as little as $\sim 1\mearth$ to as massive as a BD or a stellar companion, and with orbital separation from $\lesssim 0.1$~au to $\gtrsim 100$~au \citep[for a review, see][]{Nayakshin_Review}.  
However, detailed predictions of this ``extended GI" scheme vary strongly between the authors \citep[e.g.,][]{ForganRice13b,NayakshinFletcher15,MullerEtal18} due to uncertain disc microphysics, such as \bref{disc turbulence} \citep[e.g.,][]{HumphriesEtal19}, initial disc configuration, and fragment {\bf properties} \citep{Deng_21_GI_Neptunes,Kubli-GI-MHD-23,Schib_25_dipsy_1,Xu_25_RHD_disc_fragmentation,Ni_25_GI_RHD}.

In the absence of robust predictions from the extended GI, it is difficult \citep[e.g.,][]{HelledEtal13a} to differentiate its products from those produced by the far better explored CA scenario. Nevertheless, such differentiation is possible in areas where CA struggles to explain observations. For example, making gas giant planets (with mass $M_{\rm p}\geq 0.1\mj$) orbiting M-dwarf stars appears difficult in CA since the discs in the scenario lack the necessary mass budget \citep{Liu_19_CA_low_Mstar,Miguel_20_CA_Mdwarfs,Mulders_21_CA_Mdwarfs,Schlecker_22_giants_in_Mdwarfs,Bryant_25_giant_around_Mdwarf}, while GI simulations show disc fragmentation is possible even for stars with mass as low as $M_*\sim 0.1\msun$ \citep{Young_26_GI_sims_Mdwarfs}. Similarly, GI formation channels are favoured for massive gas giants and BDs orbiting FGK hosts  both at very short and very large separations, since their observed host-star metallicity correlations \citep{Schlaufman18,Stevenson_23_BD_desert,Cui_26_BD-desert} are consistent with GI \citep{Carter_26_GI_at_different_Z} but not CA predictions \citep[e.g.,][]{MordasiniEtal12}. \bref{Additionally, eccentricity distribution of massive BDs makes it very clear that BDs form ``as stars" \citep{Cui_26_BD-desert,Pennell_26_BDs_are_stars}. Thus, observations offer direct support for migration of gas giants in M-dwarfs and BDs in FGK stars from their birth locations beyond $\sim 50$~au to their observed positions at $\sim 0.1$ to few au.}

Free Floating Planets \citep[FFPs;][]{Mroz-23-Microlensing-planets-review} and planets observed within tight binaries \citep[so called S-type planets, see][]{Thebault_25_planets_in_binaries} have recently arisen as new fault lines where the theories can potentially be differentiated. Both FFPs and S-type planets hint that planets can form in dynamically violent environments, which is not expected in the CA scenario \citep{Thebault_15_Stype_binaries,Nigioni_26_planets_in_binaries} since the theory assumes very dynamically cold initial conditions \citep{Wetherill92,PollackEtal96} and subdued disc turbulence \citep[][]{Johansen_26_streaming_instability}.

In a series of papers \citep[papers I-III;][]{Calovic_25_FFP-1,Nayakshin_25_FFP-2,Zhang_26_planets_in_binaries}, we showed that in the GI scenario, planets may form before the binary (the secondary star) progenitor does. As the secondary star grows in mass and migrates inward, the shrinking binary ejects some of the planets as FFPs, with other surviving as S-type planets. Thus, GI planet formation in binaries may be a promising framework for producing both FFPs and planets within tight binaries. However, in paper III we found that the surviving planets are typically more massive than Saturn, whereas many smaller planets have been observed within tight binaries \citep{Thebault_25_planets_in_binaries}, with some having very small mass indeed, i.e., as low as $M_{\rm p} < 1\mearth$.

In this paper, we detail the predictions of the extended GI scenario for the population of planets forming in stellar binaries. We improve our numerical methodology significantly. Simulations in papers I-III assumed point-like fixed mass planets. Here we introduce a model for the internal evolution of GI protoplanets, including dust growth, solid core formation, and planet tidal disruption. \bref{In \S 2, we discuss observational puzzles of currently known planets in tight binaries. In \S 3, we present our model and examples of planet/binary evolution for indestructable point-mass planets. In \S \ref{sec:TD_basics} we introduce our model for the internal evolution of planets, while \S \ref{sec:2D-1D} shows how this modelling is combined with the 2D disc hydrodynamics. In \S  \ref{sec:2D_TD_2planets_single_star} and \S \ref{sec:2D_TD_planets_in_binaries} we present results of the model for planet evolution in discs of single and binary stars, respectively. The discussion of observational implications is given in \S \ref{sec:observational_implications}. Due to the length of material, appendixes, including discussion of specific systems which we argue could not have formed other than via the extended GI scenario, are included as online materials PDF file.}

\section{Observational facts and challenges}\label{sec:observations}

\begin{figure}
    \centering
    \includegraphics[width=0.5\textwidth]{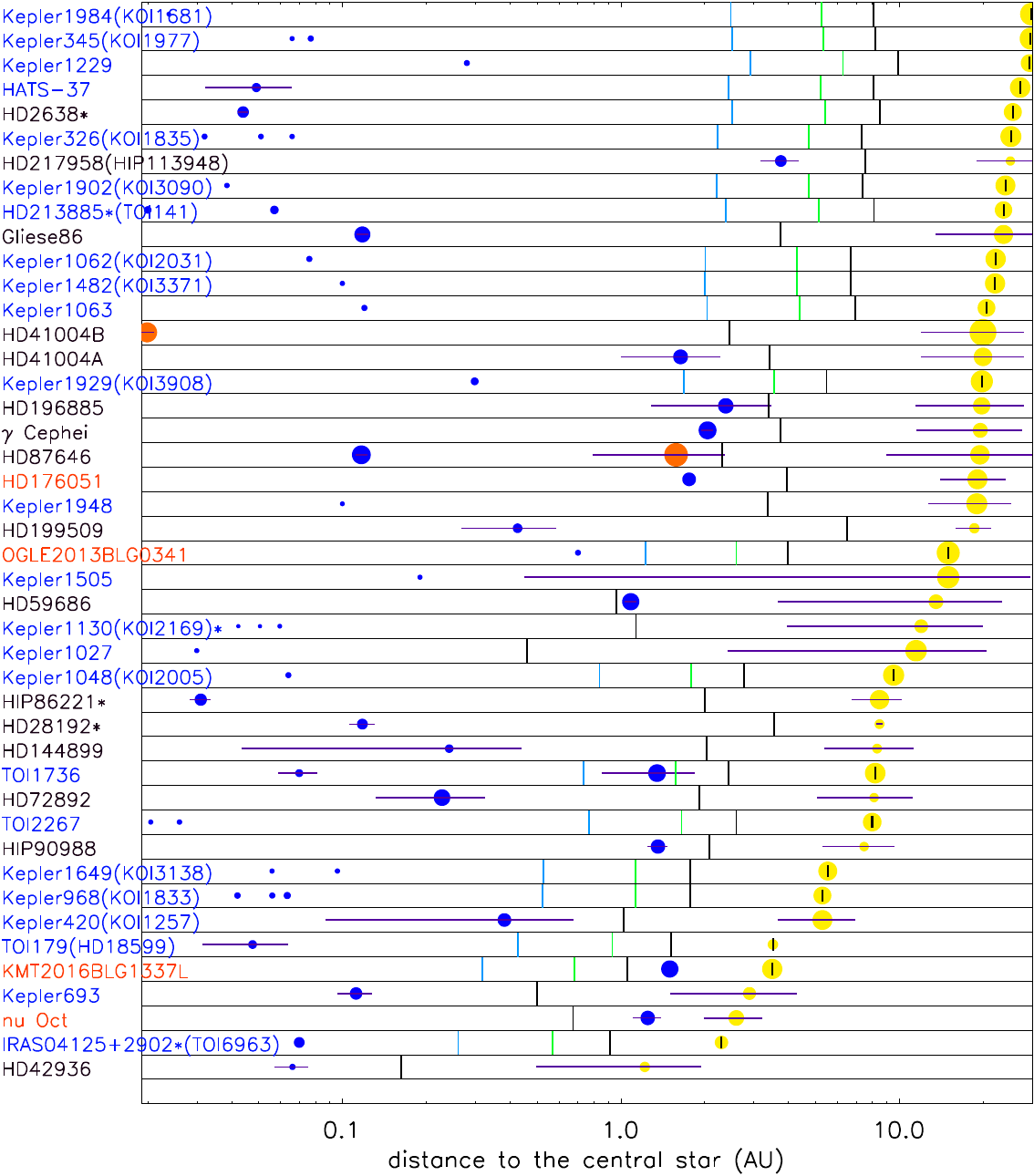}
    \caption{The census of currently known planets within stellar binaries tighter than $a_{\rm bin}=30$~au. Blue, red and yellow circles show planet, BD and stellar companion semi-major axes (or projected separations if orbit is unknown). The size of the circles is proportional to object mass. The horisontal lines show the radial extent of object's orbit, when known. The vertical lines separating planets and the secondary star show planet orbital stability limits (see Thebault \& Bonanni 2025 for detail). }
    \label{fig:TB_25}
\end{figure}

\subsection{The formation challenge}

Fig. \ref{fig:TB_25} is an abridged and updated version of Fig. 5 from \cite{Thebault_25_planets_in_binaries}, showing the architecture of the currently known planets within binary systems with semi-major axis $a_{\rm bin}  \le 30$~au. In these systems, both the primary and the secondary stars are above Hydrogen burning limit\footnote{Although note that from the stand-point of formation of companion objects through GI in the circumprimary disc, the division between a massive BD and a low mass star is an artificially erected boundary.} of $\sim 0.08\msun$. The binary systems are sorted by binary separation (yellow symbols). Blue and red dots depict orbits of planets and BDs, respectively. The horisontal bars show the radial extent of the orbits of planets and the secondary, when known. The main challenge for the classical CA and GI scenarios in explaining these systems is the small extent of the circum-primary discs. Binary torques are expected to truncate the discs at $\lesssim 1/3$ of $a_{\rm bin}$ \citep{Artymowicz94}. Such discs are too small for the classic planet formation scenarios to work  \citep{Thebault_15_Stype_binaries}. We will come back to Fig. \ref{fig:TB_25} to discuss some specific systems later.

\subsection{The mass function puzzles}\label{sec:data_mass_function} 
 
 The sample of \cite{Thebault_25_planets_in_binaries} is heterogeneous, with planets detected by a variety of methods  (mainly transits or RV). Nevertheless, this is a significant sample that can be analysed for differences in planetary populations versus binary properties. In the following, we define a tight binary planet sample, a wide binary one, and that in single star systems. We limit the samples to planets with mass $2\times10^{-4}\mj \leq M_{\rm p} \leq 13\,\mj$, and define

\begin{itemize}
    \item Tight binaries sample: binaries with secondary semi-major axis $a_{\rm bin} \le 50$~au and the critical planet semi-major axis $a_{\rm cri} \le 10$~au for orbital stability \cite[following ][]{Holman_Wiegert_99}. This sample contains 87 planets;
    \item Planets in wide binaries are defined as those with $a_{\rm bin} > 100$~au (938 planets). 
    \item Planets in single-star systems, selected from the NASA Exoplanet Archive\footnote{\url{https://exoplanetarchive.ipac.caltech.edu/}} by requiring a measured orbital semi-major axis, and the condition \texttt{sy\_snum = 1} (1950 planets).
\end{itemize}

\begin{figure}
    \centering
    \includegraphics[width=0.48\textwidth]{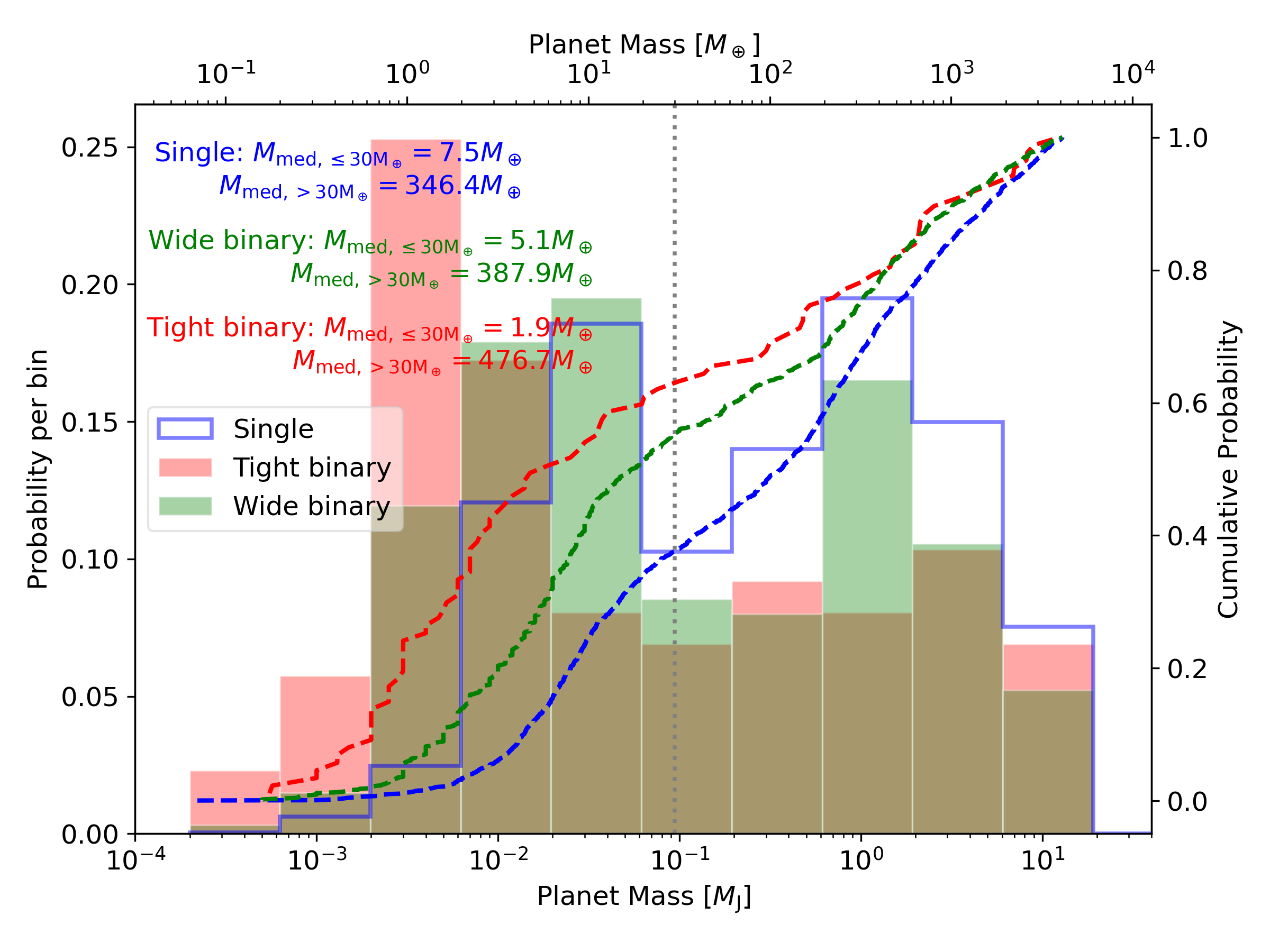}
    \caption{The observed raw count planet mass function for planets hosted by single stars (blue unfilled bars), tight binary systems (red filled bars; $a_{\rm bin} \le 50\,\mathrm{au}$ and $a_{\rm cri} \le 10\,\mathrm{au}$), and wide binary systems (green filled bars; $a_{\rm bin} \ge 100\,\mathrm{au}$). Only planets with masses in the range $2\times10^{-4} \leq M_{\rm p} \leq 13\,\mj$ are included. The coloured dashed curves show the corresponding cumulative distributions, while the vertical grey dotted line marks $30\,M_\oplus$. The median planet masses in the low- and high-mass regimes ($<30\,M_\oplus$ and $>30\,M_\oplus$, respectively) are labelled in the figure. }
    \label{fig:Planets_in_binaries}
\end{figure}

The histogramms in Fig.~\ref{fig:Planets_in_binaries} show the raw count planet mass functions of these three samples. The coloured dashed curves represent the respective cumulative mass function distributions.
The vertical dotted line divides the planets into two groups, based on their likely physical nature. Planets with mass $M_{\rm p} \le  30\mearth \approx 0.1 \mj$, which we call ``small'' here, are likely to be strongly dominated by their solid cores, with Hydrogen/He making up a small fraction. Higher mass planets are gas giants, most likely to be made mainly of Hydrgen/He gas. 
Fig. \ref{fig:Planets_in_binaries} lists the median mass of the small and gas giant planets for the three samples. 

The planet mass functions from Fig. \ref{fig:Planets_in_binaries} show divergent trends for small and gas giant planets: the former are less massive, while the latter more massive, in tight binaries compared with wide binaries and single stars. This is significant.


\subsubsection{Cores in tight binaries are tiny}\label{sec:obs_tiny_cores}



For single star hosts, Super-Earths and sub-Neptunes are the most abundant planets detected by exoplanet surveys \citep[e.g.,][]{BatalhaEtal13,Petigura_18_planet_statistics}. This is reflected in the small planets in the single sample in Fig. \ref{fig:Planets_in_binaries} having median mass $M_{\rm med}\sim 7.5 \mearth$. In wide binaries, this mass is reduced to $M_{\rm med} = 5.1\,M_\oplus$, and in the tight ones, $M_{\rm med} = 1.9 \mearth$. While our sample of planets in tight binaries is small, the relative rarity of intermediate mass planets must be real, as we do not see an obvious de-selection bias for these planets, given the numbers of the less massive ones observed in binaries (which should be biased against more strongly). 
The data tell us that small mass planets do not tend to grow beyond a few $\mearth$ in tight binaries.


\subsubsection{The rarity of intermediate mass planets in binaries}\label{sec:obs_no_10_mearths}

A corollary to the preponderance of small planets in tight binaries is the rarity of intermediate mass, $M_{\rm p}\sim 10-15\mearth$, planets. This has important theoretical implications. In the CA theory, such cores are the necessary and immediate predecessors to gas giant planets. Once cores grow this massive or more, runaway gas accretion onto them sets in \citep{Mizuno80,Stevenson82}, which results in planets rapidly traversing the intermediate mass range, and becoming gas giants \citep{IdaLin04a}. The planet mass function for single stars is well known to have an abrupt cliff at around this mass \citep{MayorEtal11}, which is believed to confirm CA predictions for the accretion runaway \citep[e.g., see Fig. 19 in][]{Bern20-2}.

The rarity of the inermediate mass planets we see in tight binaries in Fig. \ref{fig:Planets_in_binaries} is consistent with previous studies for wider systems. \cite{Sullivan_24_small_planets_in_binaries} investigated the radius distribution of small planets detected by the Kepler mission. They find a strong sub-Neptune (planet radius $2.2 \leq R_{\rm p} \leq 3.5 R_\oplus$) suppression in binaries with separation $a_{\rm bin} < 100$~au compared to 
wider ($a_{\rm bin} > 300$~au) ones and single star systems. Specifically, the ratio of raw planet counts of super-Earth planets to sub-Neptunes is over 2.5 times higher in their $a_{\rm bin} < 100$~au binaries compared to their wider 
ones. \cite{Sullivan_26_Kepler_planets_in_binaries} improved this analysis by accounting for observational biases, generating the first occurence rate study of transiting planets in binary star systems. In their binary separation integrated sample, they find no evidence for the radius cliff at $R_{\rm p}\gtrsim 2.7 R_\oplus$ (which corresponds in mass to our intermediate mass planets).

\cite{Michael_24_Binary_GAIA} plot the detected planet mass vs the relative strength of the companion ``perturbation potential'' to that of the primary star at the planet\footnote{This quantity is equal to the ratio $M_{\rm s} a_{\rm p}/(M_* a_{\rm bin})$, where $M_*$ and $M_{\rm s}$ are the primary and the secondary star masses, and $a_{\rm p}$ is the planet semi-major orbital radius.}, in their Fig. 6. While this metrics is different from the binary separation that we and other authors usually use, close binaries in \cite{Michael_24_Binary_GAIA} will have larger $\phi_{\rm Comp}/\phi_{\rm pr}$ than their wider counterparts, thus a qualitative comparison to our analysis is possible. One observes that intermediate mass planets are present in wide systems but indeed disappear in their Fig. 6 for closer binaries, similar to what we find here.

\subsubsection{Gas giants and BDs}\label{sec:obs_gas_giants}

Fig.~\ref{fig:Planets_in_binaries} indicates that the typical mass of gas giant planets increases somewhat from single-star systems to wide and then tight binaries. For planets with $M_{\rm p} > 30\,M_\oplus \approx 0.1\,\mj$, the median masses are $M_{\rm med} \approx 1.1\,\mj$, $1.2\,\mj$, and $1.5\,\mj$ for single stars, wide binaries, and tight binaries, respectively. It is qualitatively consistent with the fact that super-Jupiter presence appear to be suppressed in close binaries less than that of lower mass planets \citep{FC_BG_21,Michael_24_Binary_GAIA}, and the early finding of \cite{Zucker02_giants_in_binaries} that massive gas giants and BDs are found almost exclusively in binary stars. Similarly, \cite{Fontanive_19_giants_in_wide_binaries} showed that the multiplicity rate of host stars of super-Jupiters and BDs may even exceed that of field stars in certain binary separation ranges. 

Note that Fig. \ref{fig:Planets_in_binaries}  excludes BDs from the mass function, but such objects, with masses as high as $\gtrsim 50\mj$, are present in Fig. \ref{fig:TB_25} sample only as members of systems where planets are also present \citep[there are also BD-only systems not included in the database, e.g.,][]{FC_BG_21,Zucker02_giants_in_binaries}. Not only gas giants but also BDs are able to grow in tight binaries.

\section{The model and simple examples}\label{sec:the_model}


Our scenario was presented in papers I-III. Planets begin their lives as a few $\mj$ gas clumps, whereas stellar companions are born as higher mass ``oligarch" fragments, $M_{\rm p}\gtrsim 10\mj$. Analytical arguments and numerical simulations \citep[e.g.,][]{Nayakshin17a,Lee_26_planet_feedback} show that planetary and BD mass fragments follow diverging evolutionary paths. Planetary fragments migrate inward very rapidly into the inner few au, and perhaps even into the central stars, accreting little gas (due to inefficient radiative cooling and strong radiative feedback from accretion at low masses), and with some being tidally disrupted instead. The oligarch fragments, in contrast, accrete gas in a runaway fashion, becoming massive BDs or low mass stars,  eventually opening a deep gap in the disc. 

The earliest generation of planets may be able to migrate deep into the circumprimary disc by the time the secondary star is born. These planets have a better chance of surviving the violent system rearrangement that occurs once the newly born binary system shrinks, possibly ejecting many planets as FFPs (papers I-III). 

In this paper we contrast the \bref{modern version} Kuiper's GI scenario \bref{(which includes planet migration and pebble accretion)} outcomes for a typical single star host and a binary system. We hypothesise that the discs \bref{that give rise to} binaries are far more massive and also more extended than discs of single stars. Indeed, this would (a) provide a higher mass budget needed to assemble the secondary; (b) increase the initial fragment mass, needed for its runaway accretion transformation into the secondary. As a consequence, we expect GI fragments in single star discs to be of lower mass than their cousins in binary system discs. Although there is still a significant uncertainty in the exact masses of the fragments (see \S 2 in paper II), we will assume that $M_{\rm p} \sim 1-3\mj$ in single and $M_{\rm p} \gtrsim 4-5\mj$ in binary discs, respectively.

Clearly, the parameter space for our modelling is very large, so we limit our study to the case of just two fragments embedded in a massive self-gravitating disc. As in papers I-III, our discs are massive but not fragmenting, which avoids more fragments being hatched by the disc. Compared with papers I-III, here we include internal planet evolution (\S \ref{sec:TD_basics}).

\subsection{Model single star and binary system discs}\label{sec:initial_discs_2D}

Before we present  simulations with realisitc planet internal structure, we study point-like planet evolution in model discs of single and binary stars.
In this paper we perform 2D fixed grid hydrodynamic simulations with the code \texttt{FARGO-ADSG}, modified from the original \texttt{FARGO} \citep{Masset00}. Our code includes disc self-gravity \citep{Baruteau_Masset_08_typeI} and radiative cooling \citep{Baruteau_Masset_08_radiative_disc,Marzari_12_circumbinary_discs}. We assume the \cite{Bell94} opacity, and take into account the von Neumann-Richtmyer artificial viscous heating. The disc is irradiated by the central star, with the irradiation temperature fixed at $T_{\rm irr} = 20 (100 \hbox{ au}/R)^{1/2}$ K. Our 2D computational grid extends from $R=1$~au to $R_{\rm out} =1000$~au with $500\times 400$ cells in the radial and azimuthal directions, respectively, with a radial spacing uniform in $\log R$. \bref{The indirect terms arising from the action of the disc and all of the planets/secondary onto the star \citep{Crida_25_reflex_instability} are all included.}

We set up a self-gravitating disc as in papers II-III. We start with a disc that has \cite{Toomre64} $Q$-parameter $\gg 1$ everywhere at time $t=0$. We then add external material into the disc in a narrow ring, choosing here deposition radius $R_{\rm dep}=60$~au, and deposition rate $\dot M_{\rm dep} = 2\times 10^{-5}$\MSunPerYear.

\begin{figure}
    \centering
    \includegraphics[width=0.23\textwidth]{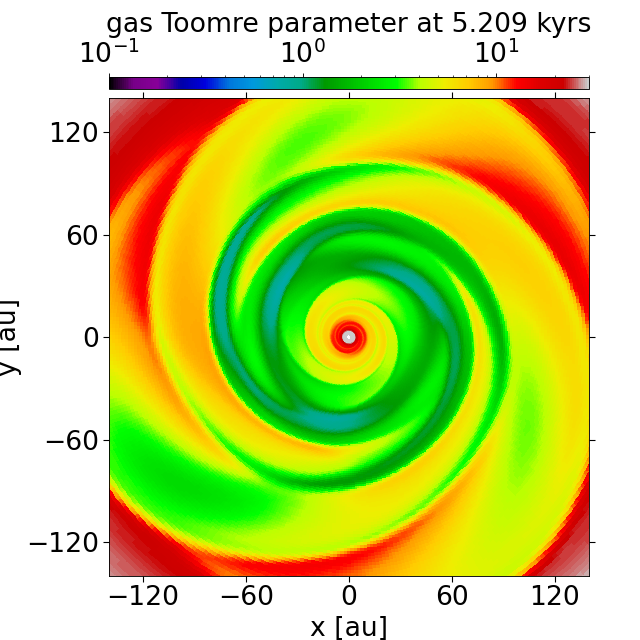}
    \includegraphics[width=0.23\textwidth]{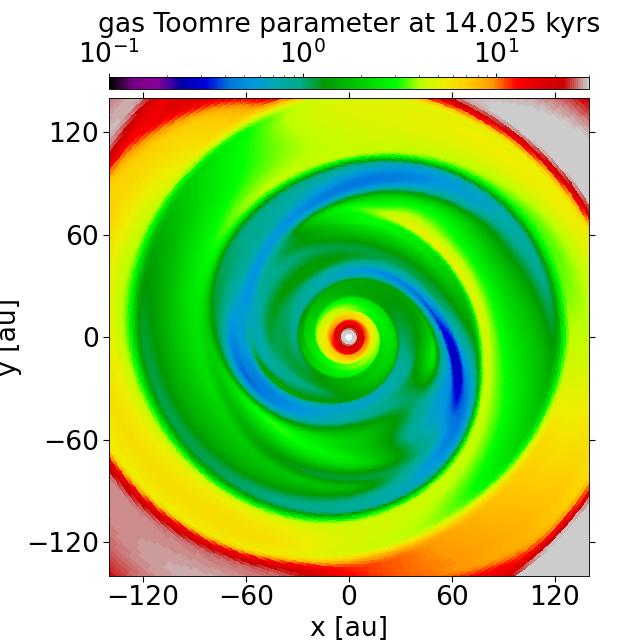}
    \caption{The Toomre $Q$ parameter of the discs in which we inject planets in this paper. Left: ``Single" disc case, time $t=5.1$~kyr, when the disc mass is $M_{\rm disc}\approx 0.2\msun$. Right: the ``binary" disc case, same as the left panel, but at time $t=14$~kyr, when the mass of the disc grew to $M_{\rm disc}\approx 0.375 \msun$.}
    \label{fig:Initial_discs}
\end{figure}

Fig. \ref{fig:Initial_discs} shows the 2D map of the $Q$-parameter for our disc at two consecutive moments. For isothermal discs, fragmentation is expected when $Q\le 1$, but for realistic discs, the disc must additionally cool rapidly enough \citep{Gammie01,Clarke09}. As the mass of our disc grows, it develops strong spiral density arms, but it does not fragment \citep[our setup is similar to][who find that for fragmentation, $\dot M_{\rm dep}$ needs to be a few times higher at this $R_{\rm dep}$, cf. their Fig. 1]{ZhuEtal12a}. At the  
time $t=5.1$~kyr (left panel) the total mass of the disc is $M_{\rm d} \approx 0.2\msun$, whereas at $t=14$~kyr, the mass increased to $0.375\msun$.

We will use these two moments in the disc evolution in the rest of the paper, calling the one in the left panel of Fig. \ref{fig:Initial_discs} the ``single star'' disc, and the one in the right panel the ``binary'' one. When objects are inserted into these two discs, we assume no further mass deposition, for simplicity. N-body interac-
tions in \textsc{FARGO-ADSG} are computed with the 5th order Runge-Kutta scheme. We implemented sub-cycling (cf. paper II) to further improve the N-body integrator's accuracy.





\subsection{Indestructible planets in the low mass disc}\label{sec:indestructable_single_disc_examples}

\begin{figure}
    \centering
    \includegraphics[width=0.23\textwidth]{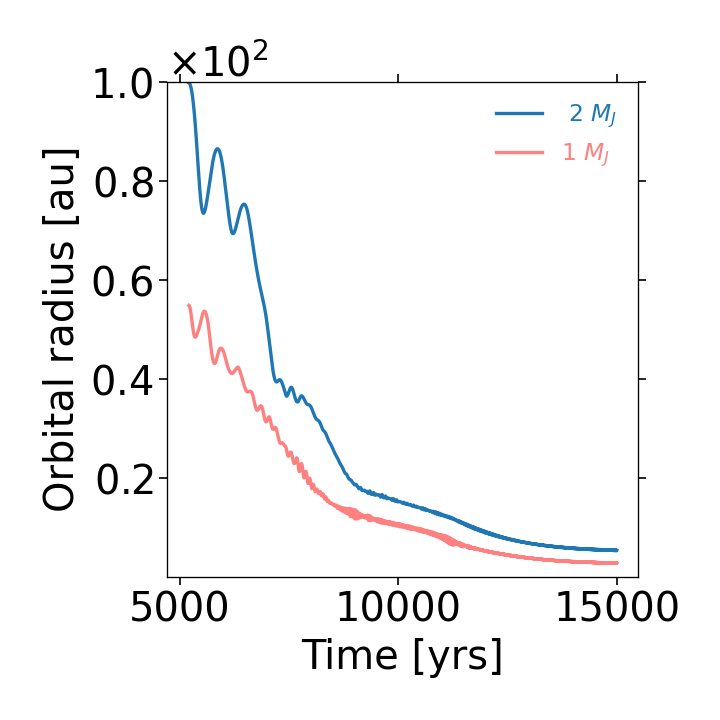}
    \includegraphics[width=0.23\textwidth]{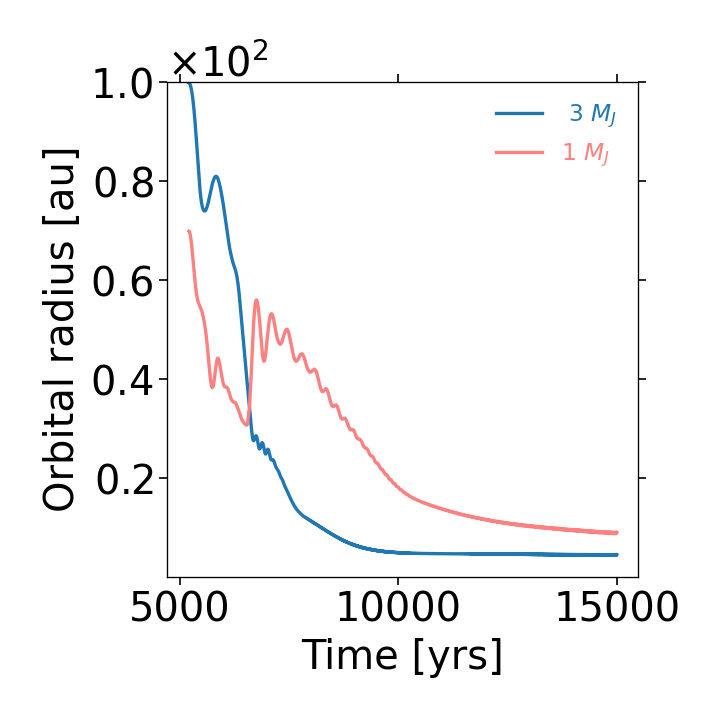}
    \caption{Separation vs time for two planets injected into the low mass (``single star") disc (see \S \ref{sec:indestructable_single_disc_examples}). Left: an example of convergent migration resulting in a 2:1 MMR configuration; Right: an example of orbital switch of the planets.}
    \label{fig:t_r_single_2planets}
\end{figure}

In this section we present a grid of planet injection experiments similar to papers I-III, but here both objects are Jovian mass planets.
An inner planet with mass $M_{\rm p} = 1\mj$ is injected into the disc at $R_{\rm init}=40$, 55, 70 or 85 au. An outer planet with $M_{\rm p} = 1$, 2 or $3\mj$ is injected at initial radius of $100$~au. As in papers I-III, we do not tapper planet mass at injection for any of our simulations.
In paper I and paper II (section 6.3 there, in particular), we found that planet-mass mass objects generally do not eject one another from self-gravitating discs. In accordance with that, none of the planets were ejected, with two typical outcomes shown in Fig. \ref{fig:t_r_single_2planets}. In the left panel, $R_{\rm init}=55$~au, and the outermost planet has  $M_{\rm p} = 2 \mj$. The two planets migrate towards the inner disc boundary, and since the outer planet migrates inward faster, converge and get locked into a 2:1 MMR. In the right panel, $R_{\rm init}=70$~au, and $M_{\rm p} = 3 \mj$ for the outermost planet. In this case, the planets go through a close interaction, in which they swap order, with the lower mass planet semi-major axis increasing by almost a factor of 2. However, its inward migration soon resumes. None of our experiments yielded a planet on an orbit wider than $\sim 10$~au.

Based on these simulations, we expect Jovian mass planets to migrate inward within $\sim 5$~kyrs in the low mass disc, even if there is more than one planet per disc. In the simulations, the planets stall near the inner boundary for numerical reasons, due to our open boundary there (cf. paper III). In realistic discs they may continue migrating inward, potentially as deep in as $R\leq 0.1$~au \citep{Nayakshin-23-FUOR}.

The assumption of the planets being (softened) point masses is questionable for the simulation in the right panel of Fig. \ref{fig:t_r_single_2planets} because the distance of closest approach between the two planets turns out to be $\approx 0.3$~au (or $\sim 600 \rj$). Pre-collapse GI planets have physical radii of that order or even larger (cf. \S \ref{sec:planet_contraction_disruption} below), so these two planets could either merge or be disrupted \citep{Matzkevich_clump_collisions_24}, exemplifying the need for internal planet structure modelling for GI planets.

\subsection{An indestructible planet and a growing secondary in the massive disc}\label{sec:indestructable_massive_disc_examples}

In this section, the more massive ``binary star" disc from \S \ref{sec:initial_discs_2D} was used. The planet mass was fixed at $3\mj$, and its starting position covered the same $R_{\rm in}=40-85$~au range of values as in \S \ref{sec:indestructable_single_disc_examples}. The secondary star was initialised at separation of 120 au and with 3 values of initial mass, $M_{\rm in,s} = 8$, 12 and $15\mj$, which was allowed to grow as described in \S \ref{sec:2D-1D}. In these experiments, the secondary grows in mass rapidly early on, but its growth stalls when reaching mass $M_{\rm s}\sim 0.1-0.15\msun$ (which is of order the isolation mass, see paper II) when it opens a deep gap in the disc. 

Similar to paper III, we find that massive GI planets are almost never ejected as FFPs (only one out of 12 experiments in this section). This is because both $M_{\rm p}=3\mj$ planets and the secondary initially migrate inward very rapidly, hence the chance of a close interaction that can impart a strong velocity kick to the planet is relatively remote. Generally, the closer to the primary the planet is initialised, the more likely it is to become an S-type planet orbiting the primary. On the other hand, planets starting off at wider separations have a greater chance of being perturbed by the secondary into a wide P-type (circumbinary planet) orbit, or being ejected.

\begin{figure}
    \centering
    \includegraphics[width=0.23\textwidth]{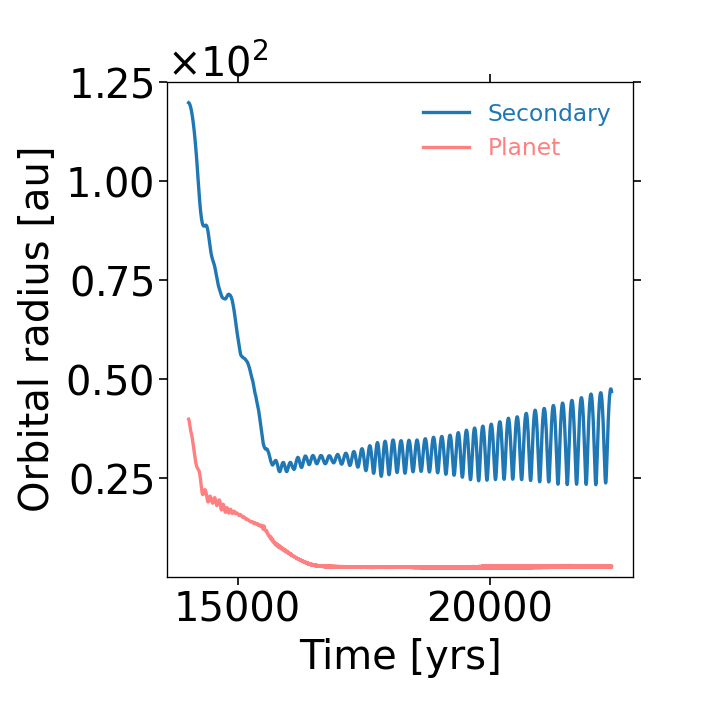}
    \includegraphics[width=0.23\textwidth]{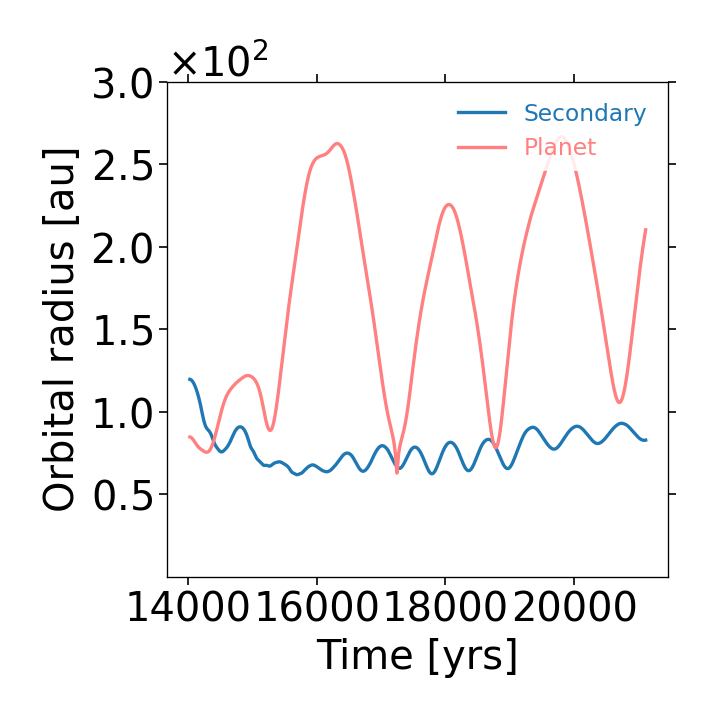}
    \caption{Separation vs time for the planet and the secondary embryo injected into the massive ``binary" disc, for two different initial planet/secondary parameters (see \S \ref{sec:indestructable_massive_disc_examples}). In the Left panel, the end result is an S-type planet in a nearly circular orbit with semi-major axis $\approx 3$~au, in a binary with separation $a_{\rm bin}\approx 35$~au. In the Right panel, a wide orbit eccentric circumbinary planet forms, which is likely to be ejected as FFP on longer time scale.}
    \label{fig:t_r_Binary_point_mass}
\end{figure}

Fig. \ref{fig:t_r_Binary_point_mass} shows two examples: planets with injection radius, $R_{\rm in} = 40$ and 85~au in the left and right panels, respectively. The initial secondary mass, $M_{\rm sec} = 8$ and $15\mj$ for the two panels, respectively. The end mass of the secondary in these simulations is similar, $M_{\rm sec} \approx 0.12$ and $0.125\msun$, but the more massive secondary seed opens a gap in the disc sooner, hence producing a wider binary. The planet in the right panel may well be ejected by the secondary on longer time scales. Also note that the eccentricity of the binary grows with time in the left panel of Fig. \ref{fig:t_r_Binary_point_mass}, which may be the way to produce the generally eccentric observed systems (Fig. \ref{fig:TB_25}).

The assumption of the planet being a point mass is questionable for both of the examples. In the left panel of Fig. \ref{fig:t_r_Binary_point_mass}, the Hill radius of the planet at the end of the simulation is $\sim 0.3$~au, and we expect it to be disrupted if it contracts slowly (see \S \ref{sec:TD_basics}). Similarly, the radius of the closest approach between the secondary and the planet in the simulation on the right is less than 4 au, and it could also suffer tidal disruption, albeit by the secondary star in this case.

\section{Internal evolution of GI planets}\label{sec:TD_basics}


\subsection{Planet contraction and disruption}\label{sec:planet_contraction_disruption}

GI planets formed by disc fragmentation start off as highly extended molecular clumps, with radii of up to a few au, and central temperatures a few hundred K \citep{Bodenheimer74}. Depending on their mass and opacity, these {\em pre-collapse} GI planets spend $\sim 10^3$--$10^6$~yrs cooling and contracting before undergoing dynamical collapse into {\em post-collapse} planets that are several orders of magnitude denser \citep{GraboskeEtal75,BodenheimerEtal80,HelledEtal08}\footnote{Note that this evolution is reminiscent of the First Core formation, later collapsing into the Second Core, in star formation \citep{Larson69,Masunaga00}. The pre-/post-collapse planets are hence analogous to the First/Second cores. The main difference is that in star formation, the core is enveloped by a much more massive ($\sim 1\msun$) gas cloud that is collapsing onto the core, whereas in planet formation it is reasonable \citep{Lee_26_planet_feedback} to neglect the presence of the envelope. This distinction is crucial, as the continuos addition of extra mass forces the First Cores to collapse much faster than they would purely due to radiation losses.}.

\begin{figure}
    \centering
    \includegraphics[width=0.5\textwidth]{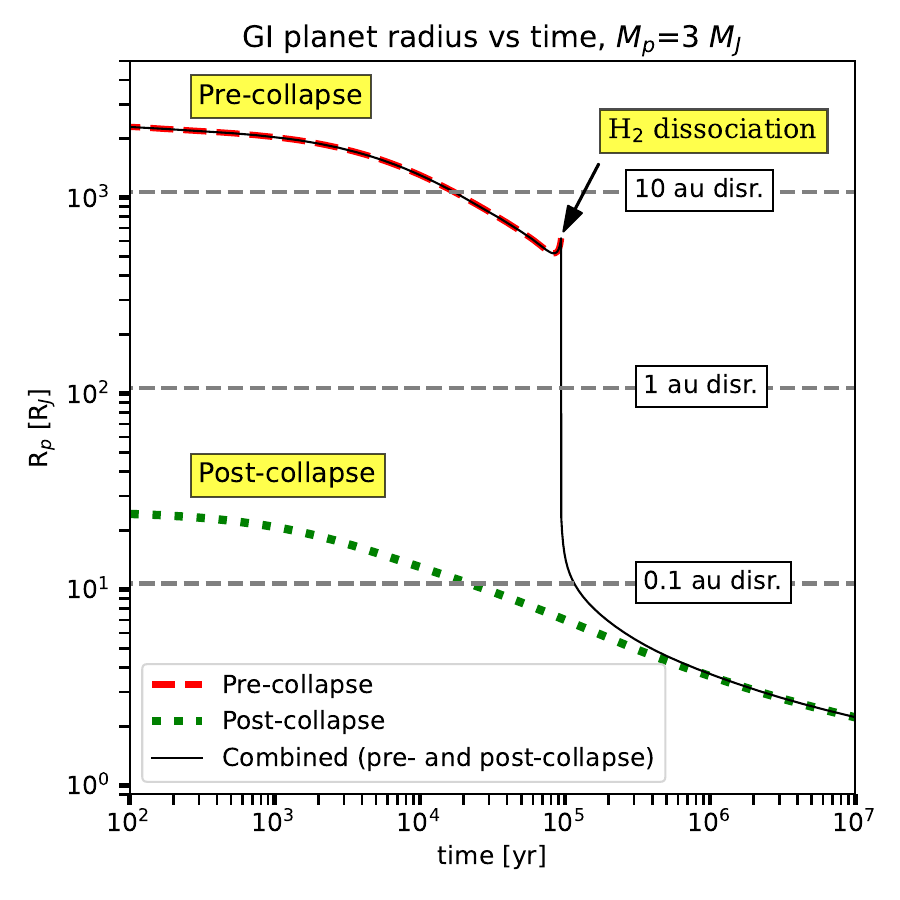}
    \caption{Radius evolution of an isolated $M_{\rm p} = 3\mj$ GI planet with Solar composition. The planet is initially an extended pre-collapse object, taking $\sim 0.1$~Myr to contract and then collapse dynamically via H$_2$ dissociation to the post-collapse phase. Horisontal dashed lines show the radius of the planet at the point of its disruption at 10, 1, and 0.1 au. See text for detail.}
    \label{fig:Rp_Allona}
\end{figure}

Fig. \ref{fig:Rp_Allona} shows the radius evolution of a $M_{\rm p} = 3\mj$ GI planet computed using two stellar evolution codes, and published separately previously. The pre-collapse phase (the red dashed curve) is modelled with the code of \cite{VazanHelled12,VazanEtal13}. The planet is assumed to be isolated, i.e., not irradiated and not accreting gas or solids, and its opacity is that of interstellar dust at Solar metallicity, [M/H]=0 \citep{Pollack85-Opacity,Bell94}. Such models were computed for a range ($0.5\mj$ to 12$\mj$) of planet masses, for metal abundances of [M/H]$=-0.3, 0, +0.3$, as reported in \cite{HumphriesEtal19}. Fig. \ref{fig:Rp_Allona} shows that the planet initial radius is about 1 au; it contracts slowly for $\sim 0.1$~Myr before collapsing dynamically to a post-collapse object with radius $R_{\rm p}\sim 20\rj$. These models were used in 1D population synthesis by \cite{HumphriesEtal19,Schib_25_dipsy_1,Schib_25_dipsy_2}.

The post-collapse phase of the planet is shown in Fig. \ref{fig:Rp_Allona} with the green dotted curve, and is computed with MESA \citep{Paxton13-Mesa-2}, as detailed in \S 7.1 of \cite{Nayakshin-23-FUOR}. For reference, the green curve shows the post-collapse planet radius evolution with time counted from the collapse, whereas the solid curve in Fig. \ref{fig:Rp_Allona} shows the combined pre- and post-collapse radius evolution. The post-collapse planet is much smaller and denser than it was before the collapse. It contracts further as the planet cools. 

The horizontal dashed lines show the radius of the planet at the point of its tidal disruption at 10, 1, and 0.1 au. Because pre-collapse planets are fuzzy rotating objects with large pressure scale heights \citep{ZhuEtal12a,Vorobyov-Elbakyan-19}, we assume  they are disrupted when planet radius is equal to half the Hill radius \citep{GalvagniEtal12}.

Very importantly for this paper's main results, planet collapse time is a strongly decreasing function of its mass,  $t_{\rm coll}\propto M_{\rm p}^{-2}$ \citep[e.g., Fig. 3 in][]{Schib_25_dipsy_1}. 
An important microphysical uncertainty exists. Planets in realistic discs may have opacity either larger or smaller than the [M/H]=0 ISM dust opacity models, slowing down or speeding up their contraction. To take this into account, we introduce an opacity reduction factor, $f_{\rm red}$, discussed below. \cite{HumphriesEtal19} computed planet contraction tracks for three different planet metallicities, $Z_{\rm p}/Z_\odot = 10^{-0.3}, 1, 10^{0.3}$, assuming that dust opacity scales linearly with $Z_{\rm p}$. Here $Z_\odot = 0.015$ is the Solar bulk metal abundance.
We find that the following time transformation,
\begin{equation}
    t(Z_{\rm p}) = t_{\rm model}(Z=Z_\odot)\, \times f_{\rm red}^{-0.8}\;,
    \label{t_transform}
\end{equation}
where $f_{\rm red} = Z_{\rm p}/Z_\odot$\footnote{Note that $f_{\rm red}$ can be either smaller or larger than 1}, approximates the scaling of the planet contraction tracks with $Z_{\rm p}$ quite accurately, with errors $\lesssim$ a few \% for most of the planet masses. Below we use eq. \ref{t_transform} to transform the planet contraction tracks of \cite{HumphriesEtal19} for any $f_{\rm red}$. 

In our paper, $f_{\rm red}$ is the result of two multiplicative factors. Grain opacity in planetary envelopes can be reduced by a factor, $f_{\rm op}$, exceeding $\sim 100$  from the ISM opacity due to grain growth \citep[e.g.,][]{PollackEtal96,Mordasini14,Zhu+21_opacity}. On the other hand, gas giant planets are observed to be over-abundant in metals compared to their host stars \citep[e.g.,][]{MillerFortney11,ThorngrenEtal15}. In GI models, this may occur due to \bref{planetesimal} \citep{HB11} or
pebble accretion by the fragments \citep[e.g.,][]{HN18,Baehr19-pebble-accretion}.  Approximating the trends in \cite{ThorngrenEtal15}, we set the bulk metal abundance of our planets as $Z_{\rm p} = \text{min}[Z_\odot,5 Z_\odot (M_{\rm p}/\mj)^{-0.6}]$. Expecting dust opacity to scale linearly with $Z_{\rm p}$, we write 
\begin{equation}
    f_{\rm red} = f_{\rm op} \; \frac{Z_{\rm p}}{Z_\odot}\;.
    \label{f_red}
\end{equation}

\subsection{A model for core growth within the planets}\label{sec:isolated_core_growth}

The process of solid core growth by dust sedimentation is highly dependent on the dust properties, such as grain-grain fragmentation velocity, $v_{\rm fr}$, the presence or absence of convection in the planet \citep{HS08,HB11}, and of course the planet's properties \citep[e.g.,][]{Nayakshin14b,Nayakshin15c}. In the simplified model we use here, we follow the simpler model of grain growth from \cite{Nayakshin10a}. Grains grow by sticking collisions as large grains sediment and sweep smaller ones \citep{Kuiper51b,Boss98}. 
Grains sedimenting into the core are assumed to be of a single (``typical" large grain) size, $a_{\rm gr}$, which is a function of time. 
Grains increase in size due to collisions at the rate \citep[cf. eq. 22 in][]{Nayakshin15c}
\begin{equation}
    \frac{d a_{\rm gr}}{dt} = \frac{\rho_{\rm gr}}{4\rho_{\rm a}} v_{\rm sed} \, \text{max} [0, 1 - v_{\rm sed}/v_{\rm fr}]\;,
    \label{dadt0}
\end{equation}
where $v_{\rm sed}$ is the grain sedimentation velocity, $\rho_{\rm gr}$ is the mean volume density of grains in the planet, and $\rho_{\rm a} = 3.5$~g~cm$^{-3}$ is the grain material density. The last factor in eq. \ref{dadt0} ensures that grain growth terminates when $v_{\rm sed} > v_{\rm fr}$. The grain fragmentation velocity is expected to be in the range of $v_{\rm fr}= 1-10$~m~s$^{-1}$ \citep[e.g.,][]{BlumWurm08}. Equation \ref{dadt0} is solved with an initial condition, $a_{\rm gr}(0)=a_0 \gtrsim 10^{-3}$ cm, a free parameter of the model, specified and varied below.

Our planets are predominantly hotter in the centre \citep[e.g., see Fig. 3 in][]{Schib_25_dipsy_1} than the vaporisation temperature of water and refractory organics (CHON; $\sim 400$~K). Hence, only silicate grains can sediment into the cores. The silicates abundance relative to that of all solids is set to 0.5 \citep[e.g.,][]{PollackEtal94}. The core growth is modelled via 
\begin{equation}
\frac{d M_{\rm core}}{dt} = \frac{M_{\rm Z}(t)}{t_{\rm sed}} \;,
\label{dMc_dt0}
\end{equation}
where $M_{\rm Z}(t)$ is the mass of condensible metals in the planet, and $t_{\rm sed}$ is the sedimentation time of the grains. Due to mass conservation, at time $t$, $M_{\rm Z}(t) = M_{\rm Z}(0) - M_{\rm core}(t)$, where the initial mass of metals is $M_{\rm Z}(0) = 0.5 Z_{\rm p} M_{\rm p}$. The grain sedimentation time is given by \citep[cf. \S 3.4 in ][]{Nayakshin10a}
\begin{equation}
    t_{\rm sed} = \frac{3 c_s}{4\pi G \rho_{\rm a} a_{\rm gr}} \frac{\lambda}{a_{\rm gr} +\lambda}\;.
    \label{tsed0}
\end{equation}
Here, $c_s$ is the gas sound speed in the planet centre, which we find from \cite{HumphriesEtal19} models, and $\lambda$ is the mean free path of H$_2$ molecules in the planet.

\subsection{Isolated planet evolution examples}\label{sec:isolated_planet_1D}

\begin{figure*}
    \centering
    \includegraphics[width=0.32\textwidth]{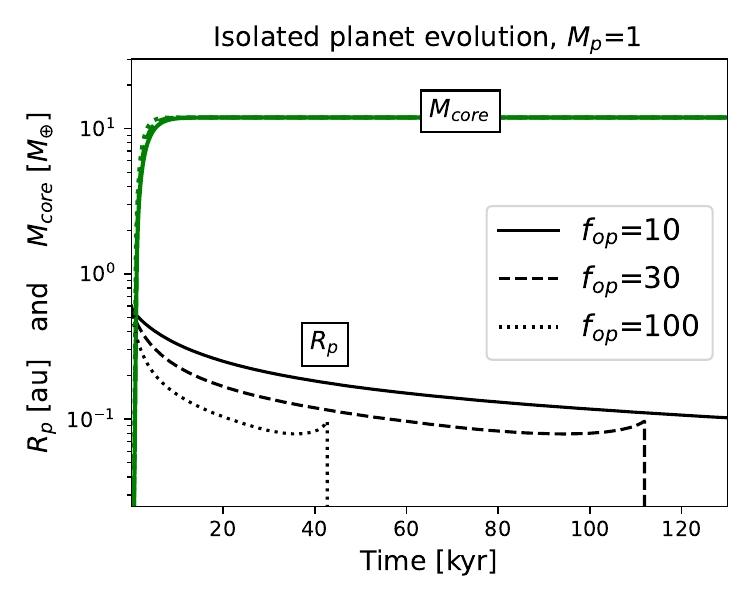}
   \includegraphics[width=0.32\textwidth]{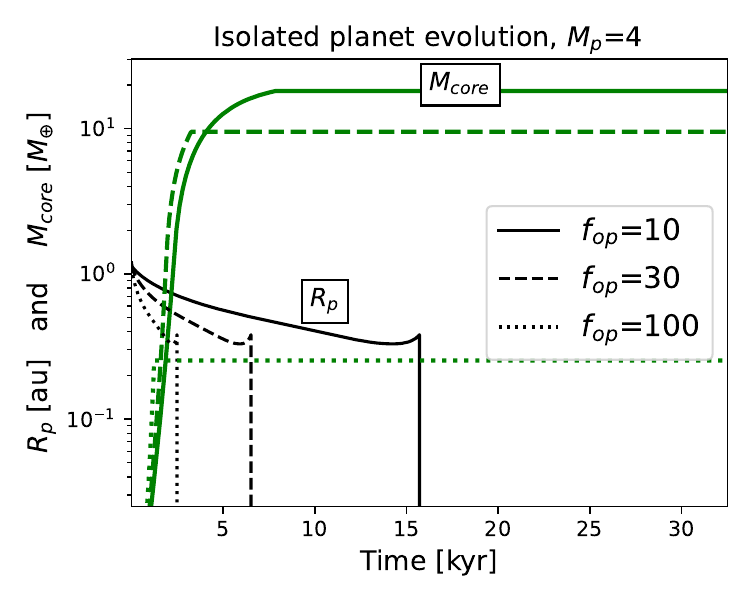}
   \includegraphics[width=0.32\textwidth]{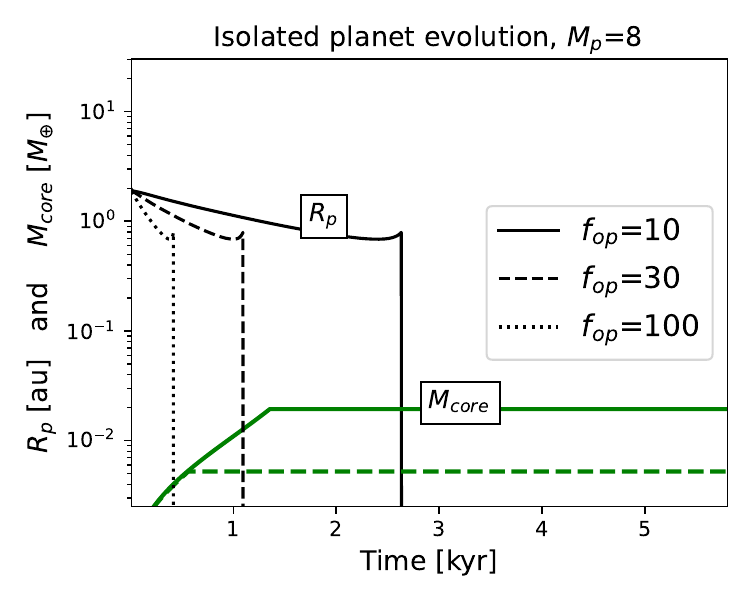}
    \caption{Planet radius and core mass as a function of time for isolated (non-migrating) planets of three different masses. For each of the planets, we consider three values of the opacity reduction factor, $f_{\rm op}$ (cf. \S \ref{sec:isolated_core_growth}). Note the main result: more massive planets collapse much more rapidly and do not ``have time" to assemble massive cores.}
    \label{fig:Isolated_core_growth}
\end{figure*}

Fig. \ref{fig:Isolated_core_growth} shows planet radius and core mass versus time for three values of $M_{\rm p} = 1, 4$ and $8\mj$, and three values of opacity reduction factor, $f_{\rm op} = 10, 30, 100$. Here, $a_{\rm gr}(0)=10^{-3}$~cm and $v_{\rm fr}=1$~m/s. We see that, the more massive the planet, the faster it cools and collapses \citep[this is well known;][]{HS08,VazanHelled12}. Decreasing the opacity (increasing $f_{\rm op}$ in eq. \ref{f_red}) speeds planet collapse too. 

Fig. \ref{fig:Isolated_core_growth} shows that if the planet cools ``slowly", i.e., $t_{\rm coll} \gtrsim 10$~kyrs, then $M_{\rm core}$ reaches the asymptotic value of $M_{\rm Z}(0)$, the total mass of the silicates in our planets, which is between $\sim 10$ and $\sim 30\mearth$ for $1 \mj \le M_{\rm p} \le 8 \mj$. This is to be expected. The dust sedimentation time, $t_{\rm sed}$, in pre-collapse planets is of order a few thousands years \citep{Kuiper51b,Boss98}. If $t_{\rm coll}\gg t_{\rm sed}$, then all of the grains in our planets are able to settle into the core before they collapse. On the other hand, for rapidly cooling planets in Fig. \ref{fig:Isolated_core_growth}, i.e., $M_{\rm p} \geq 4\mj$, the core mass is much smaller than the total condensible mass: the planet centre becomes hotter than grain vaporisation temperature quickly, so the core growth terminates before the grains can rain down into the core.

We see that there exists a critical planet mass, $M_{\rm no\, core}$, above which the planets are unable to make massive cores because the planets collapse too quickly \citep[e.g.,][]{HS08}. The value of $M_{\rm no\, core}$ appears to be quite robust, depending on values of  $a_{\rm gr}(0)$ and $v_{\rm fr}$ only weakly.  For example, setting $v_{\rm fr} = 0.1$, 1 (as in Fig. \ref{fig:Isolated_core_growth}) and 10~m/s leads to  $M_{\rm no\, core} \sim 3$, 4 and $\sim 6 \mj$, respectively. Appendix A (online materials) shows plots similar to Fig. \ref{fig:Isolated_core_growth} but with $a_{\rm gr}(0)$ and $v_{\rm fr}$  both increased by an order of magnitude.

\subsection{Single GI planets in discs}\label{sec:single_disc_post_processing}



\begin{figure*}
    \centering
    \includegraphics[width=0.32\textwidth]{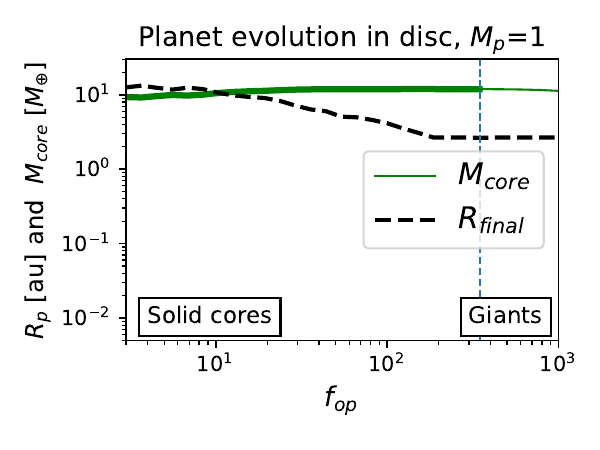}
   \includegraphics[width=0.32\textwidth]{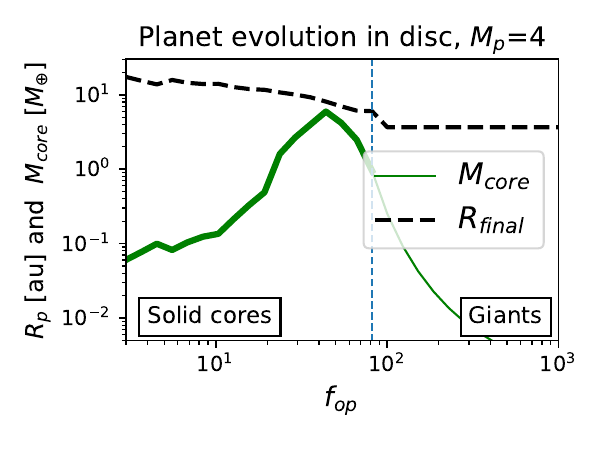}
   \includegraphics[width=0.32\textwidth]{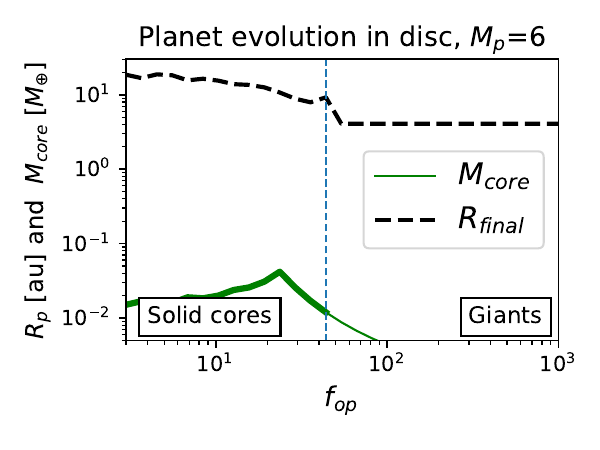}
    \caption{Planet-star separation (thick dashed) and core mass, $M_{\rm core}$, green solid curves, versus the opacity reduction factor, $f_{\rm op}$ for the four planet migration tracks shown in Fig. \ref{fig:Isolated_core_growth}. To the left of the vertical line, the planets are tidally disrupted, leaving behind only the solid cores. Planets to the right of the vertical line survive as gas giants. }
    \label{fig:Single_disc_planet_2D1D}
\end{figure*}

In \S \ref{sec:2D-1D}, we combine our 2D \texttt{FARGO-ADSG} simulations of planet dynamics in discs with the 1D models of their internal structure. Here we make a simpler exercise to illuminate the more complex scenarios presented later in the paper. In \S \ref{sec:initial_discs_2D} we introduced two  disc models, one ``low" mass ($\approx 0.2\msun$) and the other high mass ($\approx 0.38\msun$). These discs mimic those from which a single and a binary star will  emerge. 

In this section we embed one fixed mass planet in the single star disc to  study its evolution. This gives us a migration track, $R(t)$, of the planet-star separation vs time, and the planet Hill radius vs time, $R_{\rm H}(t) = R(t)\, (M_{\rm p}/3 M_*)^{1/3}$. We then perform the  {\em internal} planet evolution calculations presented in \S \ref{sec:isolated_planet_1D}, terminating them {\em if and when} the planet is tidally disrupted. In this post-processing of \texttt{FARGO-ADSG} calculations, we assume that the planets evolve unperturbed by the disc until their radius is equal to half the Hill sphere (cf. \S \ref{sec:planet_contraction_disruption}), when they are disrupted. The advantage of such approach is that we can cover a large parameter space in the internal planet evolution parameters (which do not affect our 2D simulations).
This imforms us about when we expect GI planets to survive as gas giants, and when we expect them to turn into much smaller core-dominated remnants.

Here we pick $f_{\rm op}$ as the problem parameter we explore.
The black dashed curves in Fig. \ref{fig:Single_disc_planet_2D1D} show the planet-star separation at the end of these experiments -- either where the planet is at the point of its disruption, or the final planet location in the disc in the 2D calculation if it is not disrupted.
In the latter case, all the planets migrate to the inner boundary of our grid, where they stall due to numerical artefacts -- our outflow boundary conditions (cf. paper III). We can expect their migration in realistic discs continuing closer to the primary star.

On the horizontal axis in Fig. \ref{fig:Single_disc_planet_2D1D}, we have the opacity factor, $f_{\rm op}$, cf. eq. \ref{f_red}. At lower values of $f_{\rm op}$, planets contract much slower than they migrate, and they are tidally disrupted for all $M_{\rm p}$. At the opposite end, planets contract faster than they migrate, so they are not disrupted. The dashed vertical line in Fig. \ref{fig:Single_disc_planet_2D1D} separates these two regimes of GI planet formation: disrupted planets (cores) to the left and gas giants to the right of the line.

The solid green curves in Fig. \ref{fig:Single_disc_planet_2D1D} show the mass of the core asembled in the planets. For those to the left of the vertical line, the cores become separated from the gas envelope of the planet \citep[see][for an example of a 3D calculation of this process]{ChaNayakshin11a}. The planets to the right of the vertical lines collapse before they are tidlly disrupted, thus these cores are still a part of the planets (like the cores in Saturn or Jupiter).

A crucial conclusion from Fig. \ref{fig:Single_disc_planet_2D1D} is that, whatever the value of the poorly known parameter $f_{\rm op}$, only low mass giants, $M_{\rm p} = 1-2\mj$, produce massive cores reliably. These planets contract slowly but they assemble cores quickly (cf. Fig. \ref{fig:Isolated_core_growth}), so when they are disrupted, the cores are released into the disc. Also, the opacity factor must be very high, $f_{\rm op} \gtrsim 100$, to seriously curtail core growth.

In contrast, core formation in high mass GI planets gets terminated early whether $f_{\rm op}$ is relatively low (less than tens) or high, $f_{\rm op} > 100$. At lower values of $f_{\rm op}$, the more rapid migration of massive planets 
implies they are tidally disrupted quickly, before they contract, and before a significant core can be made. At high values of $f_{\rm op}$, on the other hand, these planets cool and collapse too quickly (Fig. \ref{fig:Isolated_core_growth}).

\section{2D-1D simulations: Methods}\label{sec:2D-1D}

In \S \ref{sec:single_disc_post_processing} we post-processed \texttt{FARGO-ADSG} planet migration tracks, combining them with our 1D model of the internal planet evolution to predict if and where planet disruption would occur for planets on these tracks, and what the core mass at that point would be. This is useful for quick searches of the parameter space, but can be misleading in discs featuring several planets and/or growing secondary stars. 

We ported the 1D planet evolution model into \texttt{FARGO-ADSG}. Our 2D simulations now start with planets injected into the disc starting off at $t=0$ of \cite{HumphriesEtal19} tracks, with $M_{\rm core}=0$, and evolving as described in \S \ref{sec:TD_basics}. These planets begin their evolution in cold reaches of the disc, where their Hill radii are much larger than the planet radius. As before, they are tidally disrupted if $R_{\rm p}\ge R_{\rm H}/2$. Alternatively, they can collapse if they cool sufficiently rapidly, in which case we set their radius to $20 \rj$. Post-collapse planets are very unlikely to be tidally disrupted in our 2D simulations because we do not resolve scales of $R\ll 1$~au where this could occur (see Fig. \ref{fig:Rp_Allona}), therefore we simply neglect post-collapse planets contracting further.

Generally, except close to the point of their disruption, our planets have radii $R_{\rm p} \ll R_{\rm H}\sim H$. Therefore, as a first step in joining the 2D simulations with the 1D planet models, we continue with the default \texttt{FARGO-ADSG} approach of planets being softened point masses, with the gravitational softening parameter of the planets (and the secondary stars) set to $0.6 H$, where $H$ is the local disc scaleheight. The planets are not allowed to accrete gas from the disc. 

As we found in paper I, planets and the secondary can have close interactions that could disrupt pre-collapse planets. Therefore, the planet Hill's radius is defined as
\begin{equation}
    R_{\rm H} = \text{min} \left[ R_{\rm Hp}, R_{\rm Hs}\right]\;,
\end{equation}
where $R_{\rm Hp}$ is the usual primary-centric Hill radius, whereas $R_{\rm Hs} = R_{\rm p-sec} (M_{\rm p}/3 M_{\rm sec})^{1/3}$ is the Hill radius with respect to the secondary of mass $M_{\rm sec}$. Here $R_{\rm p-sec}$ is the distance between the planet and the secondary.

When the condition $R_{\rm p}\ge R_{\rm H}/2$ is satisfied, we tidally disrupt the planet by decreasing its mass according to
\begin{equation}
    \frac{d M_{\rm p}}{dt} = - \frac{M_{\rm p}}{t_{\rm loss}}\;,
    \label{planet_mass_loss}
\end{equation}
where $t_{\rm loss} = \pi/(2 \Omega)$, i.e., a quarter of the orbital period of the planet around the central star. Such a rapid planet disruption can be expected for pre-collapse but not post-collapse planets due to their different internal structure that regulates their responce to mass loss \citep{NayakshinLodato12,Nayakshin23-FUORi-2}. The planet mass is not allowed to decrease below the core mass.

To conserve the mass and momentum in the simulations, the mass and momentum lost by the planet are injected into the simulation domain inside the Hill radius ($R_{\rm Hp}$) around the planet. A grid cell of area $\Delta A$, situated a distance $\Delta R$ away from the planet, with column density $\Sigma_{\rm cell}$, gains mass at the rate
\begin{equation}
   \Delta A \,\frac{d \Sigma_{\rm cell}}{dt} = - \frac{d M_{\rm p}}{dt} \times \frac{1}{\sigma_r \sqrt{2\pi}} \exp\left[- \frac{\Delta R^2}{2\sigma_r^2}\right]\;,
   \label{mass_deposition}
\end{equation}
where $\sigma_r = R_{\rm Hp}/2$. The rate of momentum deposition into the cell is $\Delta A \,(d\Sigma_{\rm cell}/dt) \times  {\bf v}_{\rm p}$, where ${\bf v}_{\rm p}$ is the planet 2D velocity.

\begin{figure}
    \centering
    \includegraphics[width=0.4\textwidth]{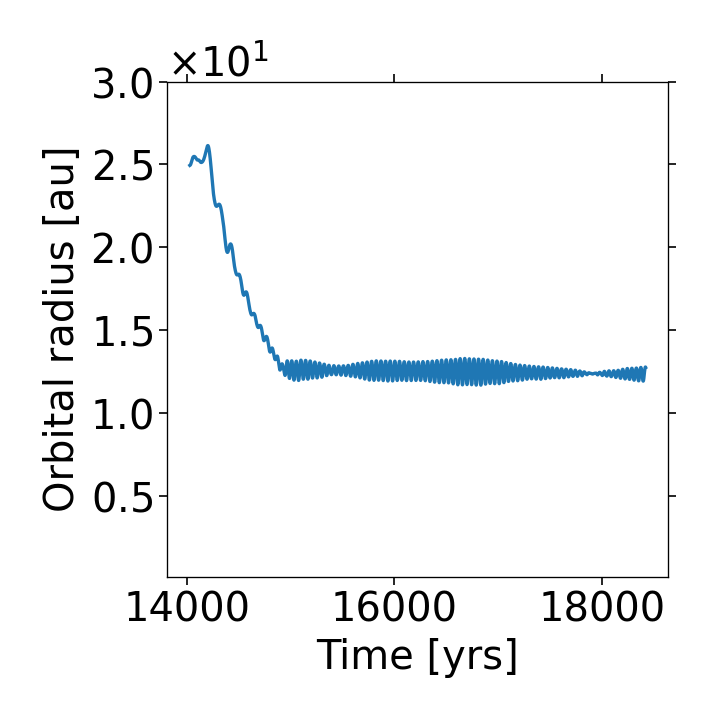}
    \caption{Planet-star separation, $R$, versus time for a $2 \mj$ planet in a massive ``binary'' disc. }
    \label{fig:t_r_Disruption_example}
\end{figure}
\begin{figure*}
    \centering
    \includegraphics[width=0.24\textwidth]{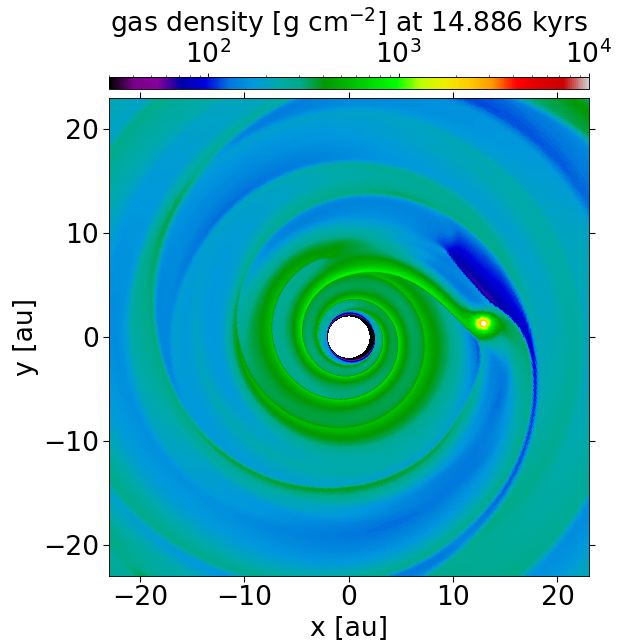}
   \includegraphics[width=0.24\textwidth]{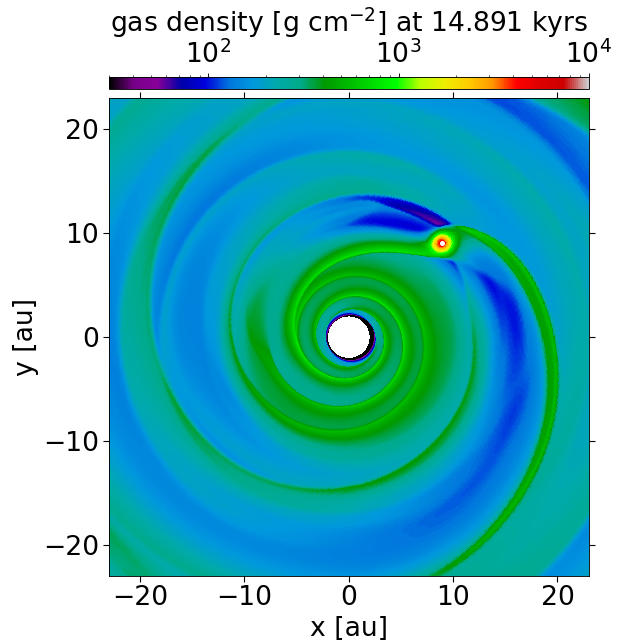}
   \includegraphics[width=0.24\textwidth]{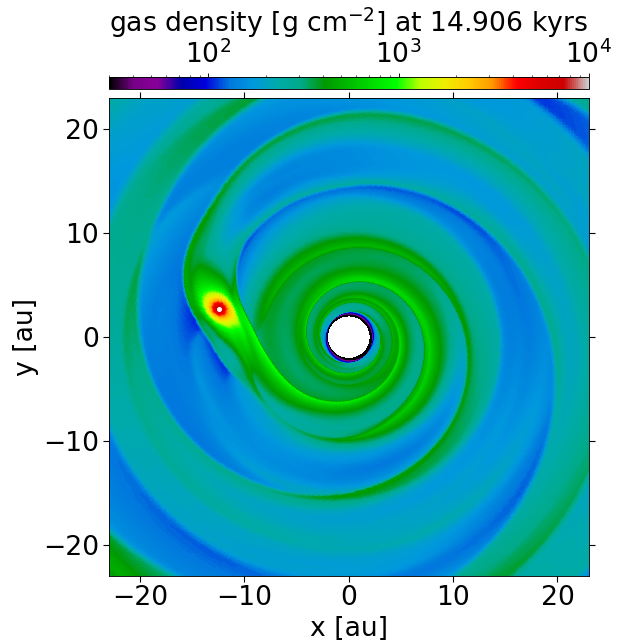}
   \includegraphics[width=0.24\textwidth]{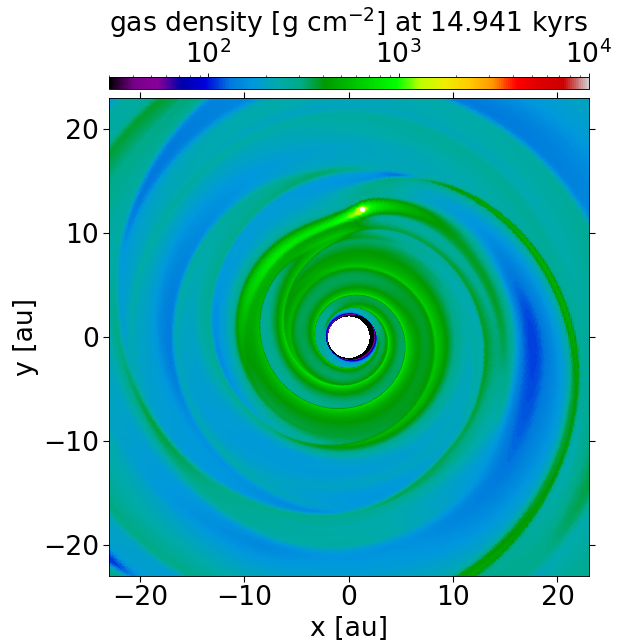}
    \caption{An example of planet disruption. The panels show, from left to right, the moments just before the disruption; an early stage close to mass loss commensing; time when the planet mass is reduced by a factor of $\sim 3$; a stage close to the end of planet mass loss.}
    \label{fig:Planet_disruption_2D_examples}
\end{figure*}

Figs. \ref{fig:t_r_Disruption_example} \& \ref{fig:Planet_disruption_2D_examples} show an example of a $2\mj$ planet injected into the disc at $R=25$ au, with the dust opacity factor $f_{\rm red}=10$. The planet satisfies our tidal disruption criterion at $t=14.888$~kyrs, when its separation to the star is $\sim 12.5$~au. It then loses its mass quickly, as described by the equations \ref{planet_mass_loss} and \ref{mass_deposition}, until it reaches the arbitrarily set core mass of $M_{\rm p} = 10\mearth$. Fig. \ref{fig:t_r_Disruption_example} indicates that after disruption, the planet migration slows to a crawl when its mass decreases by a factor of $\sim 60$. This is expected as type I migration time scales as $t_{\rm migr}\propto 1/M_{\rm p}$ \citep{Tanaka02}. A single GI planet evolution in massive discs hence proceeds via one of the two channels: rapidly cooling GI giant planets are able to migrate all the way into the inner disc, whereas slowly cooling ones are disrupted, with the solid cores then migrating inward $\sim 2-3$ orders of magnitude slower. However, just like in Core Accretion models \citep[where the solid cores are typically born at distances from a few to $\sim 10$~au, e.g., see][]{Bern20-2}, the solid cores made by GI will be able to also migrate all the way into the inner disc on time-scales of $\sim 1$~Myr, unless the disc is dispersed earlier. We do not simulate these ``long" time scales in this paper.

In our simple model, core growth inside the planet depends on two parameters: the initial grain size, $a_0$, and grain fragmentation velocity, $v_{\rm fr}$. It is desirable to explore the dependence of our results on $a_0$ and $v_{\rm fr}$, but we are mindful of the large parameter space that this entails, given all the other free parameters of the problem (e.g., planet mass, 2D system configuration, and $f_{\rm op}$). The saving grace here is that we found in \S\S  \ref{sec:isolated_planet_1D} \& \ref{sec:single_disc_post_processing} that the final core mass depends on $a_0$ and $v_{\rm fr}$ weaker than on other problem parameters, such as planet or disc mass. Furhermore, experiments such as the one presented in Figs. \ref{fig:t_r_Disruption_example} and \ref{fig:Planet_disruption_2D_examples} show that the dynamics of the disrupted planet -- the core -- depends little on its actual mass, at least during the $\sim O(10^4)$~years that our simulations below cover. That is because planets of mass $M_{\rm core} \lesssim 10\mearth$ are essentially test particles when contrasted with the mass of the disc, an undisrupted gas giant planet, or the growing secondary object. Therefore, in 2D simulations below we follow the following approach. The simulations are run with a given initial value of the planet mass and the dust opacity factor, $f_{\rm op}$. If a gas giant planet is tidally disrupted in the 2D simulations, then it looses mass down to a set ``dummy core mass'' of $3\mearth$. After the simulations are completed, we post-process the data, integrating the core growth equations from \S \ref{sec:isolated_core_growth} to establish what the actual mass of the core at that point should be.

In our model, binaries grow from particularly massive GI fragments, $M_{\rm p}\gtrsim 10\mj$, whereas planets are unable to grow due to thermal constraints on the accretion process \citep{Lee_26_planet_feedback}. As described in paper II, we model gas accretion onto massive collapsed objected with a modified prescription of \cite{Kley_99_planet_accretion}. Briefly, in this prescription, gas is removed from grid cells within distance $R_{\rm acc}$ from the planet, at the rate given by $ f_{\rm acc} \Omega d A \Sigma$, where $f_{\rm acc} \leq 1$ is a dimensionless parameter, $\Omega$ is the Keplerian angular frequency of the secondary around the primary star, $\Sigma$ and $dA$ are the cell surface density and area, respectively. Based on a comparison of \textsc{FARGO-ADSG} simulations with 3D \textsc{Phantom} SPH runs from \cite{Lee_26_planet_feedback}, to be reported elsewhere, we use $R_{\rm acc}=0.5 R_{\rm H}$, where $R_{\rm H}$ is the secondary's Hill radius, as $R_{\rm acc} = R_{\rm H}$ appears to over-estimate gas capture rate\footnote{In 3D SPH simulations, gas accretion on embedded dense particles (``sinks") is far better resolved than in our global disc fixed grid simulations due to the adaptive nature of SPH \citep[e.g.,][]{Springel10,Price18-Phantom}.}.

\section{Planets evolving in discs of single stars}\label{sec:2D_TD_2planets_single_star}

Here we simulate two low mass giants injected into the low mass ``single star'' disc introduced in \S \ref{sec:initial_discs_2D}. These experiments are setup analogously to \S \ref{sec:indestructable_single_disc_examples}, where we assumed the planets to be indestructable. In this section, however, the planets can be tidally disrupted following the methods from \S \ref{sec:2D-1D}. The simulations begin with injection of a $2\mj$ planet into the disc at $R=120$~au for all of the experiments, and a $1\mj$ planet injected at $R=40, 55, 70,85$ or 100~au. For each of these runs,  three values of the dust opacity factor are explored: $f_{\rm op} = 30, 100, 300$. 

We find that the results of these runs generally agree with the simpler one-planet experiments shown in Fig. \ref{fig:Single_disc_planet_2D1D}. The larger the values of $M_{\rm p}$ and/or $f_{\rm op}$, the more likely the planets to avoid tidal disruption. This is because more massive planets, and planets with larger opacity factor, contract and collapse more rapidly. Additionally, the more distant the injection location of the planet, the longer it takes to migrate into the inner $\sim 10$~au, and the more likely it is to survive as a gas giant. Amongst the two planets, the $M_{\rm p}=1\mj$ planet is more likely to be disrupted in these experiments because it contracts much slower (Fig. \ref{fig:Single_disc_planet_2D1D}) than the $2\mj$ one. 
On the other hand, the one-planet trends found in \S \ref{sec:single_disc_post_processing} can be somewhat modified here by the interactions of the two planets. 

\begin{figure*}
    \centering
    \includegraphics[width=0.24\textwidth]{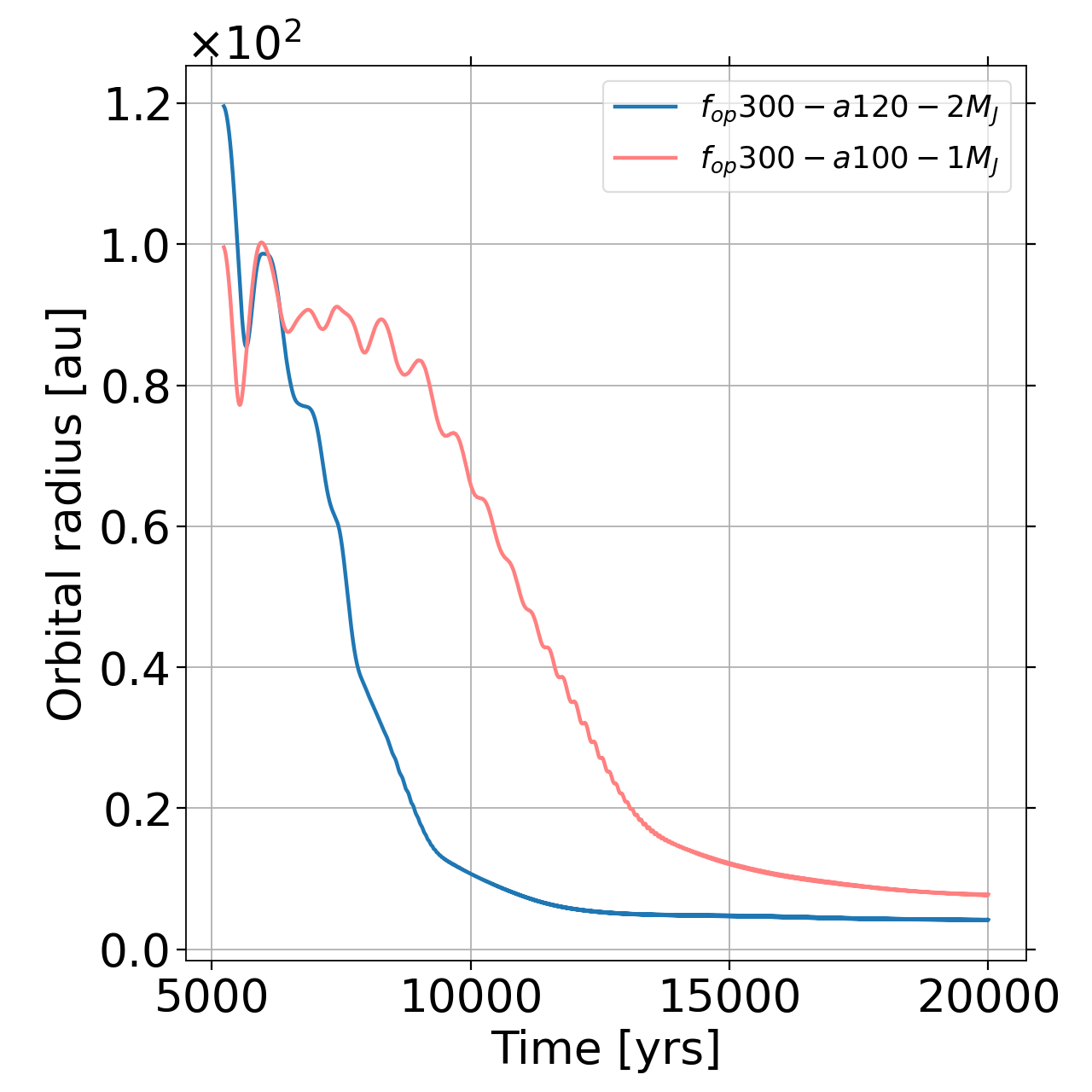}
   \includegraphics[width=0.24\textwidth]{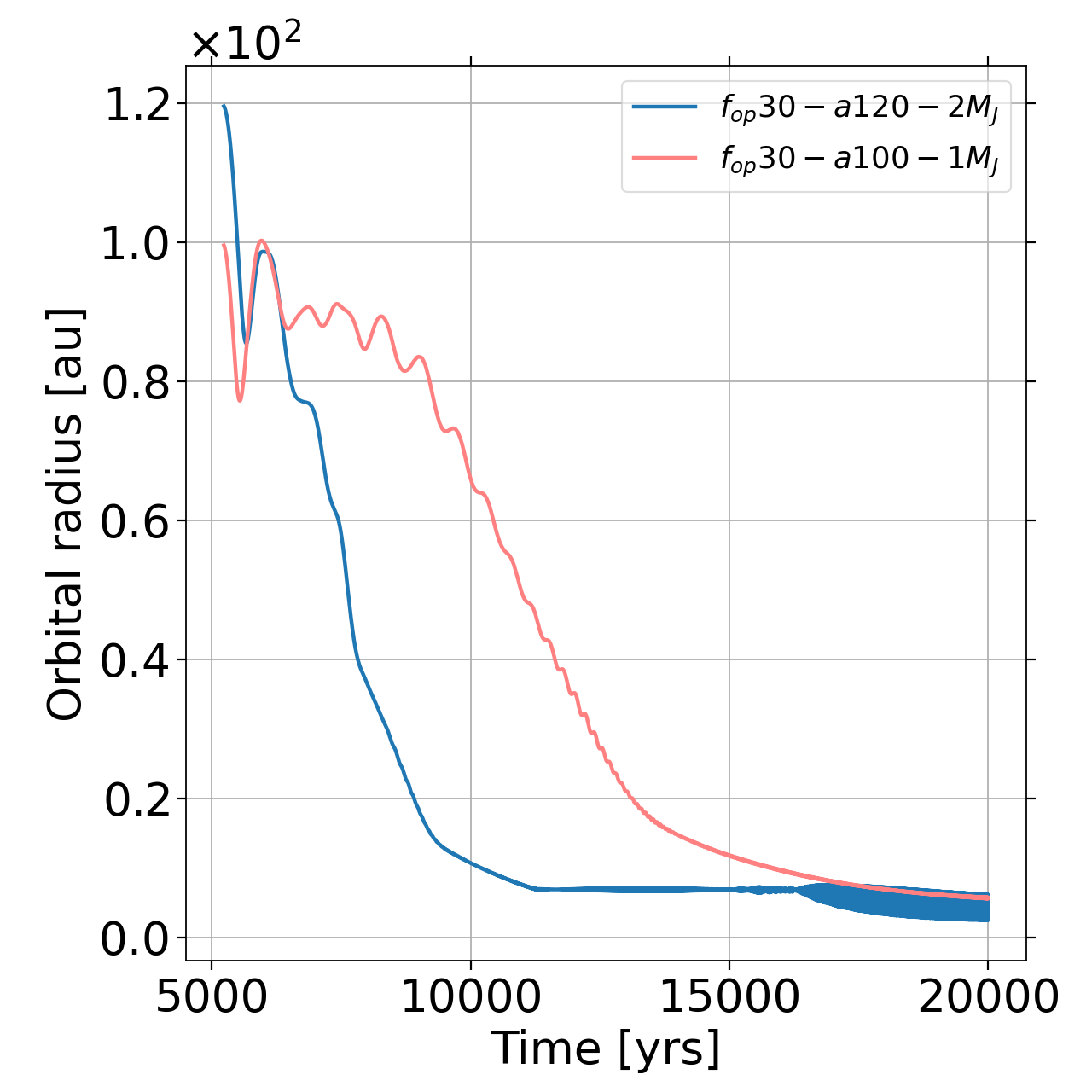}
   \includegraphics[width=0.24\textwidth]{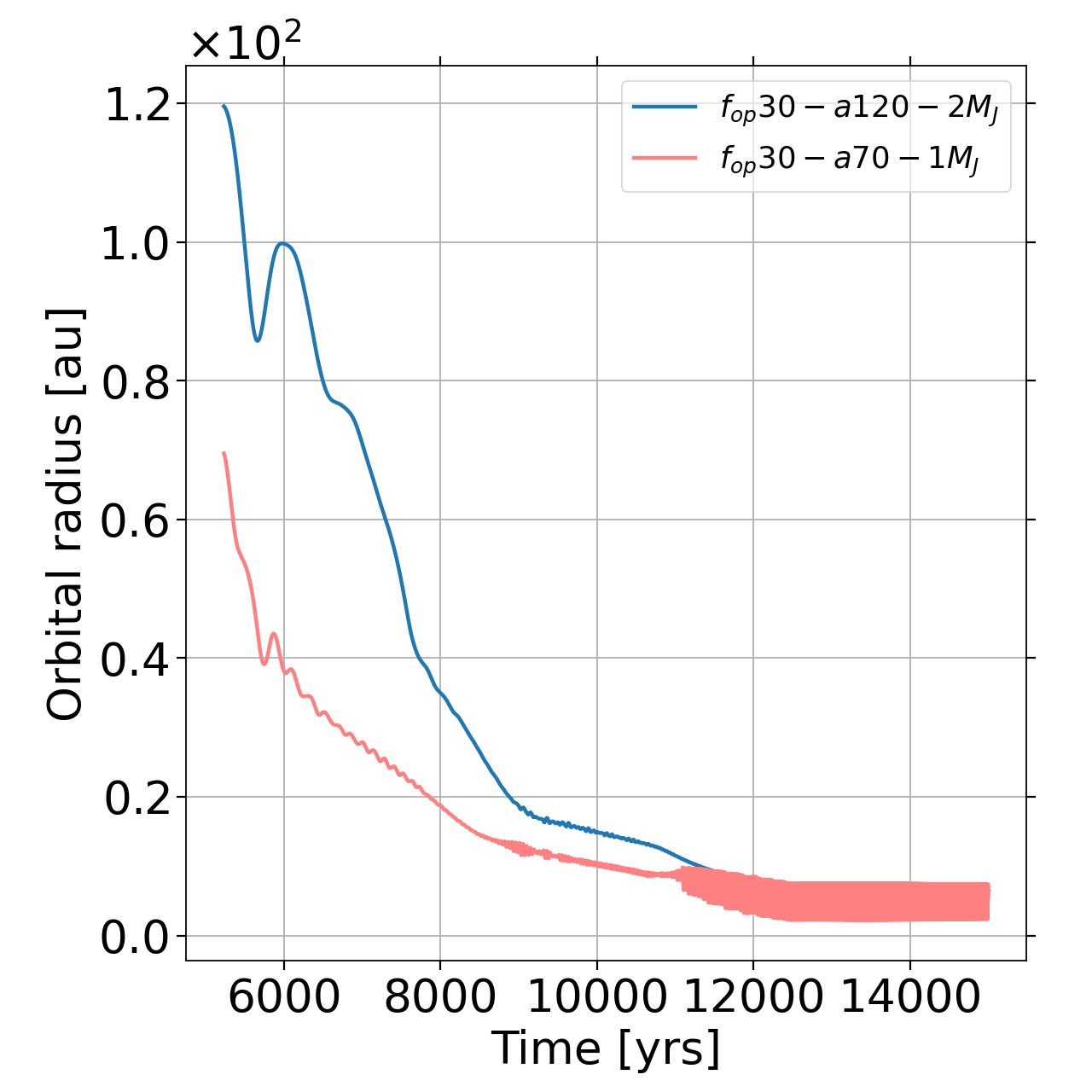}
   \includegraphics[width=0.24\textwidth]{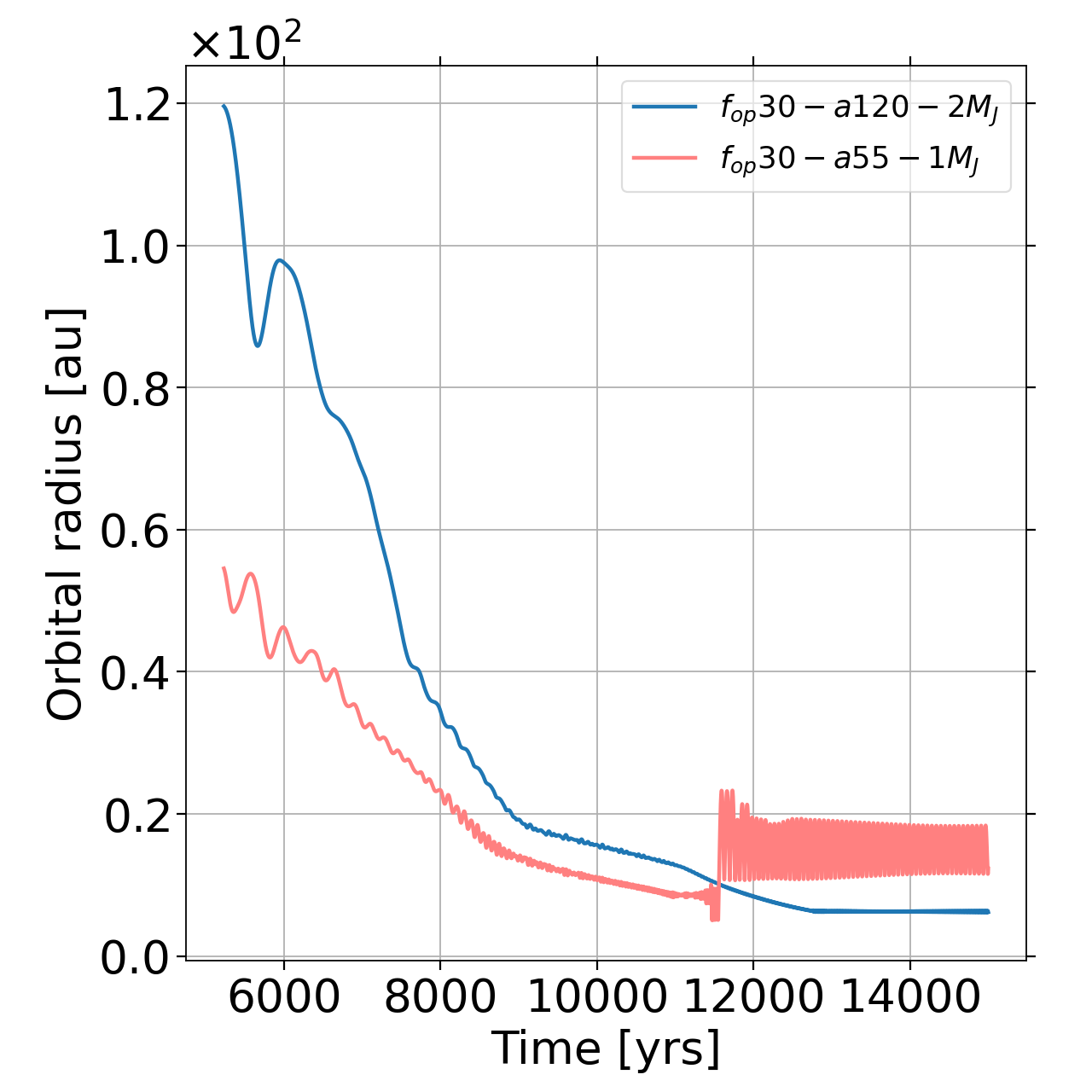}
    \caption{Examples of the experiments with two planets injected into a low mass (model single star) disc; see \S \ref{sec:2D_TD_2planets_single_star}. The dust opacity reduction factor is $f_{\rm op} =300$ in the leftmost panel, and 30 for the three other panels. The starting location of the $M_{\rm p}=1\mj$ planet (shown in red) in the four planets are 100, 100, 70 and 55 au, respectively. In the leftmost panel, the planets cool rapidly enough to avoid tidal disruption. In the rest of the panels, the planets cool slowly, and are all tidally disrupted.}
    \label{fig:t_r_2D1D_2Planets_single}
\end{figure*}

Fig. \ref{fig:t_r_2D1D_2Planets_single} shows planet migration tracks for four of the experiments. The planets in the leftmost panel contract rapidly ($f_{\rm op}=300$), hence both survive as gas giants. Their dynamics is similar to the point-mass planet experiments shown in Fig. \ref{fig:t_r_single_2planets}, with the more massive planet out-migrating the less massive one, and the planets switching the positional order. For the same starting configuration of planets, but with slower cooling, $f_{\rm op} = 100$, there is a surprise: the  $2\mj$ planet gets disrupted, whereas the $1\mj$ one collapses and hence survives. This occurs because planet interactions conspire to delay the $1\mj$ planet arrival in the inner disc, giving it a better chance of survival. When the $1\mj$ planet starts off much closer to the star, as in the two rightmost panels in Fig. \ref{fig:t_r_2D1D_2Planets_single} (injection radius of 70 and 55 au, respectively), the more massive planet is unable to catch up with the $1\mj$ one until both enter the inner $\sim 3-10$~au of the disc. Because both planets are relatively slowly cooling in these two panels ($f_{\rm op}=30$) both 1 and $2\mj$ planets are tidally disrupted.

Although not presented until \S \ref{sec:Implications_PMF_binaries}, we note that the final masses of the cores in these runs are all rather large, i.e., $M_{\rm core}\gtrsim 10\mearth$ -- independently of whether the planet is disrupted or not. This is consisent with earlier single planet models (\S \ref{sec:isolated_planet_1D} and \S \ref{sec:single_disc_post_processing}), where we showed that low mass gas giants, $M_{\rm p} = 1-2 \mj$, form massive cores very rapidly. We experimented with just two planet masses, $M_{\rm p}=1$ and $2\mj$ here. We repeated $f_{\rm op}=300$ experiments, first replacing the $1\mj$ planet with $4\mj$ planet. We then also doubled the masses of both planets. In both of these scenarios, the two planets had masses $2$ and $4\mj$, but evidently their initial positions were switched. In all 10 of these additional runs, the $4\mj$ planet survived as a gas giant with a very low mass core, $M_{\rm core} \sim 10^{-2} \mearth$. This is expected based on Fig. \ref{fig:Single_disc_planet_2D1D}. These additional experiments indicate that presence of more massive planets in discs of single stars would produce more gas giants but would not challenge the preponderance of $\sim 10\mearth$ cores.

\section{Planets in close binaries}\label{sec:2D_TD_planets_in_binaries}

In this section we explore the evolution of GI planets in the more massive ``binary disc'' introduced in \S \ref{sec:initial_discs_2D}.

\subsection{Close binary formation}\label{sec:2D_binaries}

To study what binaries our scenario forms, we performed a grid of simulations in which the initial mass of the secondary, $M_{\rm s}$, was either $10$ or $15 \mj$, while the secondary injection location, $R_{\rm in,s}$, was either 75, 100 or 150 au. Additionally, for $R_{\rm in,s} = 150$ au we also tried $M_{\rm s} = 30 \mj$. This yields 7 pairings of $M_{\rm s}$, $R_{\rm in,s}$.  As planet migration tracks depend on the azimuthal angle of the injected object \citep{BaruteauEtal11}, we performed four simulations for each pairing, setting  $\phi_0 = 0, \pi/2, \pi, 3\pi/2$. We fixed  accretion efficiency at $f_{\rm acc}=0.25$. This gives us 28 simulations in total.

\begin{figure*}
    \centering
  \includegraphics[width=0.27\textwidth]{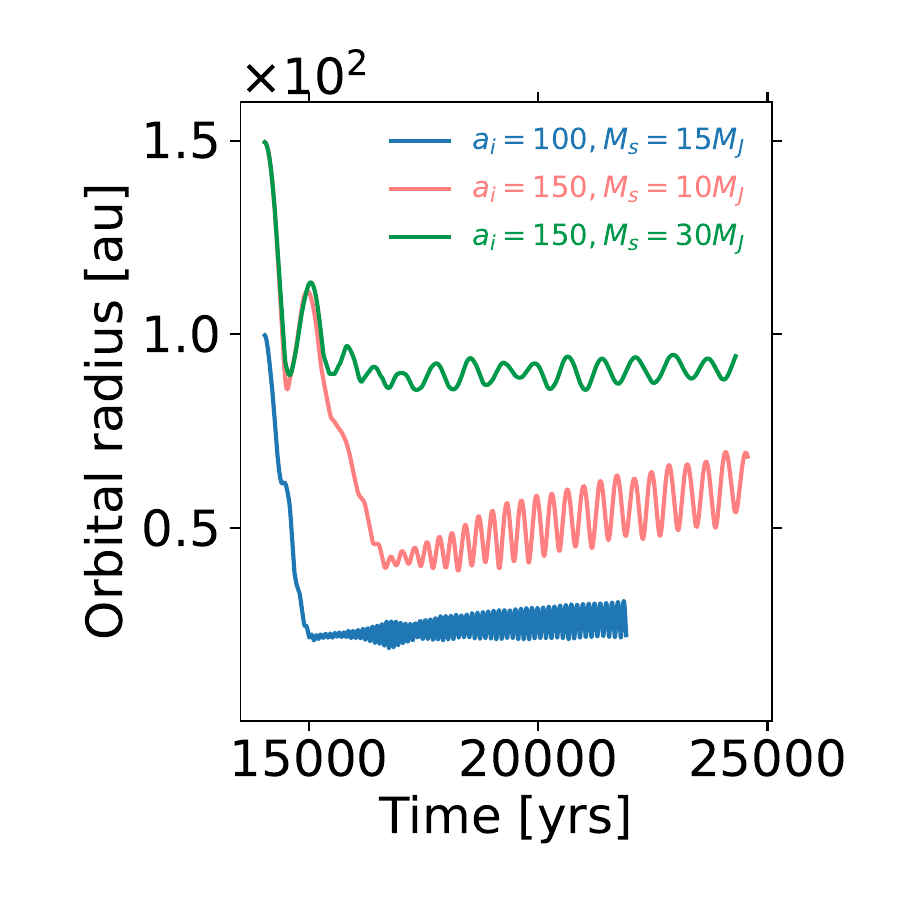}
   \includegraphics[width=0.27\textwidth]{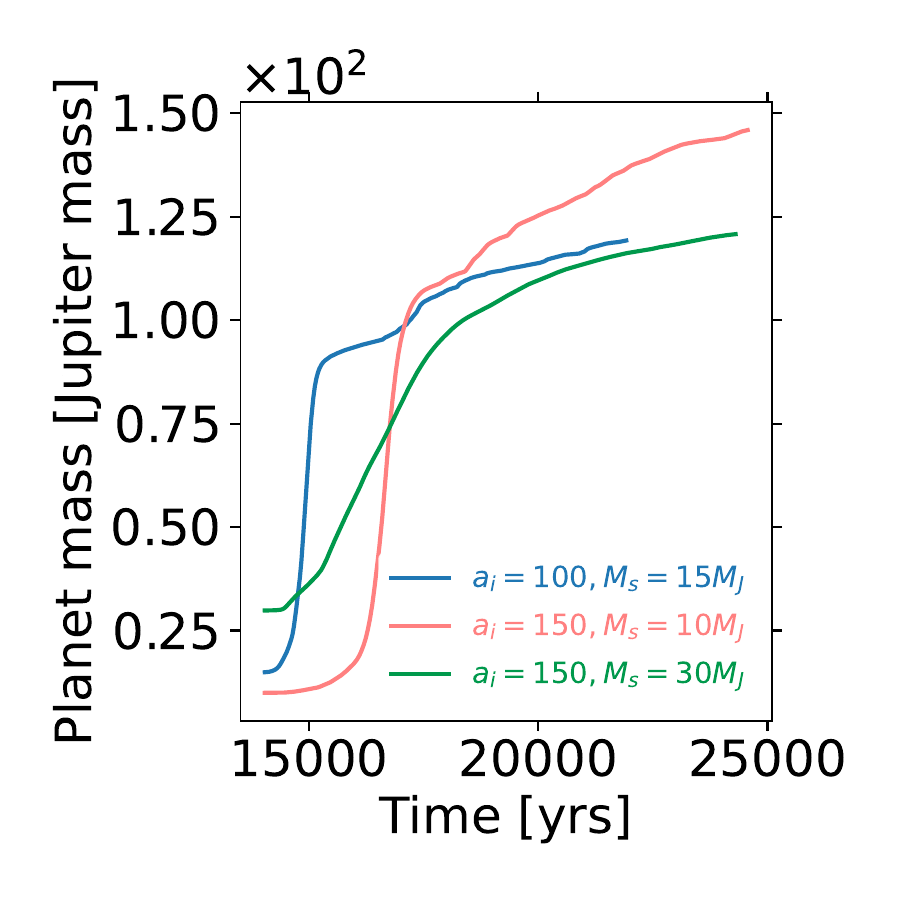}
   \includegraphics[width=0.44\textwidth]{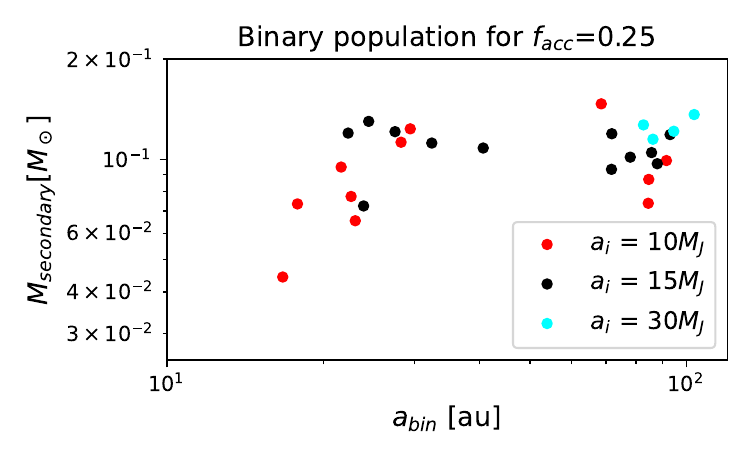}
    \caption{Left and middle panels: three examples of secondary object evolution, showing its separation and mass vs time, respectively. These examples are chosen for further planet-formation experiments in \S \ref{sec:subsection_2D_planets_binaries}. Right panel: final secondary star mass and separation for a suite of binary formation experiments, with three initial values for separation (75, 100 and 150 au), and three initial secondary masses, as distinguished by the symbol colors. See  \S \ref{sec:2D_binaries} for further detail.}
    \label{fig:Binary_population}
\end{figure*}

The left and middle panels of Fig. \ref{fig:Binary_population} show three examples of the binary system evolution in these runs for $\phi_0=3\pi/2$, and the end state of all 28 of the binaries formed, presented in the secondary mass-separation plane. The three specific examples have their parameters stated in the left panel of Fig. \ref{fig:Binary_population}. We see that the secondary initially migrates very rapidly, on the time scale of 1-2 orbits. It accretes mass very rapidly as well, and soon opens a deep gap in the disc, switching to type II migration \citep{MalikEtal15,Stamatellos-15}. The smallest initial separation binary ($R_{\rm in,s} = 100$ au, $M_{\rm s} = 15 \mj$, blue curves) makes the smallest binary in the end. The two other examples have a larger secondary injection radius, $R_{\rm in,s}=150$~au, and widely different masses, $M_{\rm s} = 10$ and $30\mj$, respectively. The heaviest secondary makes one of the widest binaries in our simulations, with $a_{\rm bin} \sim 90$ au. The $M_{\rm s} = 15\mj$ secondary migrates much deeper in initially, but then migrates outward while continuing to gain mass.

The right panel of Fig. \ref{fig:Binary_population} shows that the companions in these runs span the mass range from massive BDs ($M_{\rm s} = 40-80 \mj$) to low mass stars, $M_{\rm s} \approx 0.08 - 0.14\msun$. Binary separation spans the range from $\sim 20$ to $\sim 100$~au.

\subsection{Planet evolution in close binaries}\label{sec:subsection_2D_planets_binaries}

The three binary systems shown in the left and middle panels of Fig. \ref{fig:Binary_population} cover an observationally interesting parameter space in terms of final binary separation, $a_{\rm bin} \sim (20-90)$~au. Therefore, we select these binary starting configurations to study GI planet formation in the same systems further. In this section we use the same initial conditions from these three experiments and inject an additional planet in the disc. Since in our scenario the GI fragments are more massive in the more massive binary system discs than they are in single star discs), here we consider more massive planets, $M_{\rm p} \geq 4\mj$, only (\bref{In appendix \S C, for completeness, we present some experiments with $M_{\rm p} = 1$ and $2\mj$ planets}.)

For each of the experiment from the left panel of Fig. \ref{fig:Binary_population}, our planet formation experiments sample the following planet parameters:
\begin{itemize}
    \item Initial planet mass: $M_{\rm p} = 4$ or  $5\mj$. 
    \item Initial planet injection radius, $R_{\rm in} = 40, 50, 60, 70, 80$~au. Note that this implies that the planet is always on a smaller orbit than the secondary in the beginning of the runs. The planet azimuthal injection angle is fixed at $\phi_0=0$.
    \item As in \S \ref{sec:2D_TD_2planets_single_star}, the dust opacity reduction factor, $f_{\rm op} = 30, 100, 300$.
\end{itemize}
We label these experiments by the initial secondary star mass, the planet injection radius and mass, followed by the dust opacity label. For example, M30-r70m4-Op30 is the case of the secondary injected into the disc at 150 au with the mass of $30\mj$, and the planet injected at $R= 70$ au with mass of $4\mj$, and the dust opacity reduction factor, $f_{\rm op}=30$.

Note that the range in planet masses is small, but the results will be seen to be very sensitive to $M_{\rm p}$, so it is easy to interpolate what happens for larger planet masses. \bref{Additionally, the expriments presented in appendix \S C  show that presence of lower mass planets in the disc is also unlikely to significantly change our main conclusions. In agreement with paper III, lower mass gas giants migrate inward too slowly to escape being caught up with by the secondary. As a rule, $M_{\rm p}=1$ and $2\mj$ planets are ejected or become wide orbit P-type planets (\S C).}

\subsubsection{Binary and planet formation may be co-dependent}\label{sec:Binary_planet_co_dependent}

\begin{figure*}
    \centering
  \includegraphics[width=0.48\textwidth]{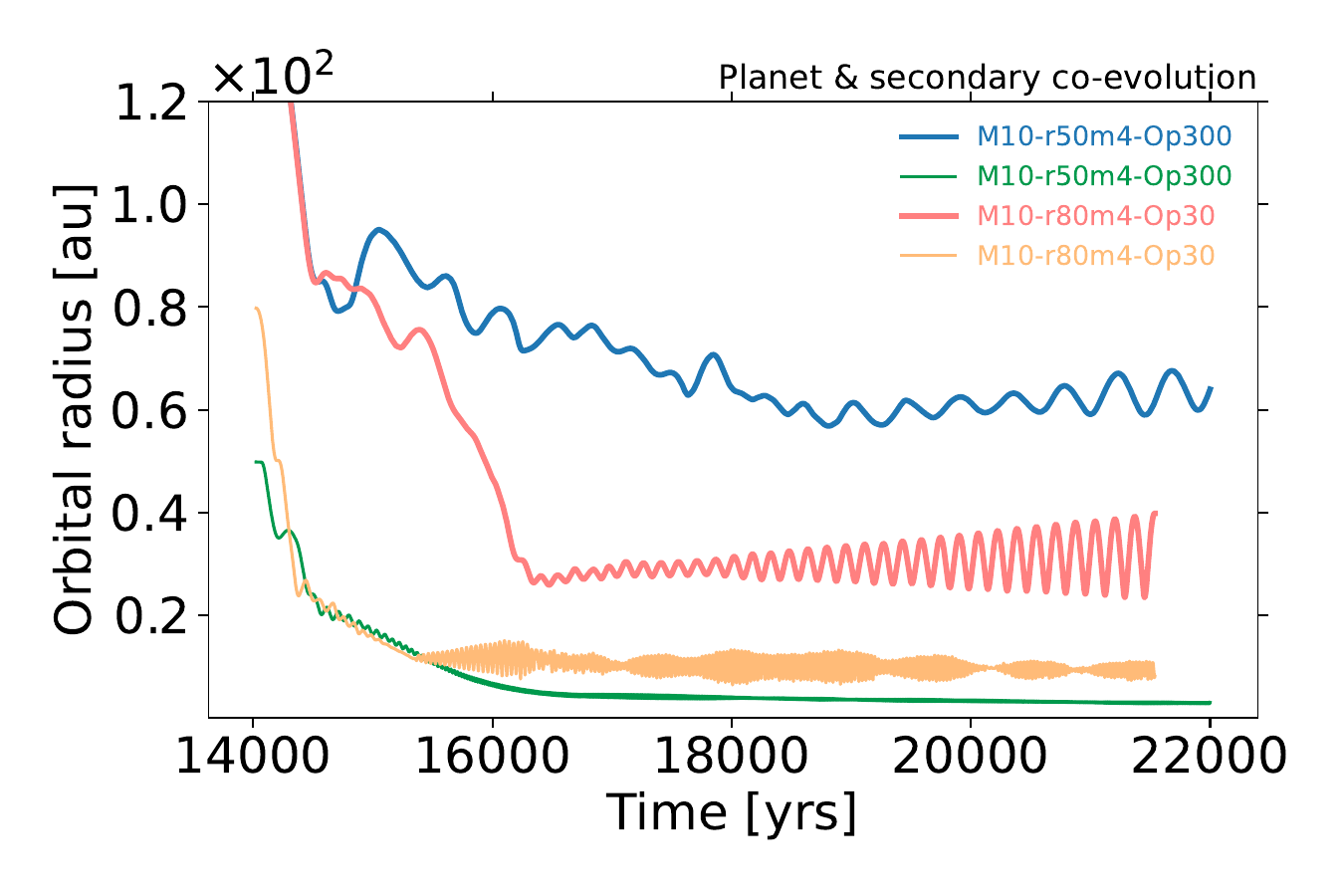}
   \includegraphics[width=0.48\textwidth]{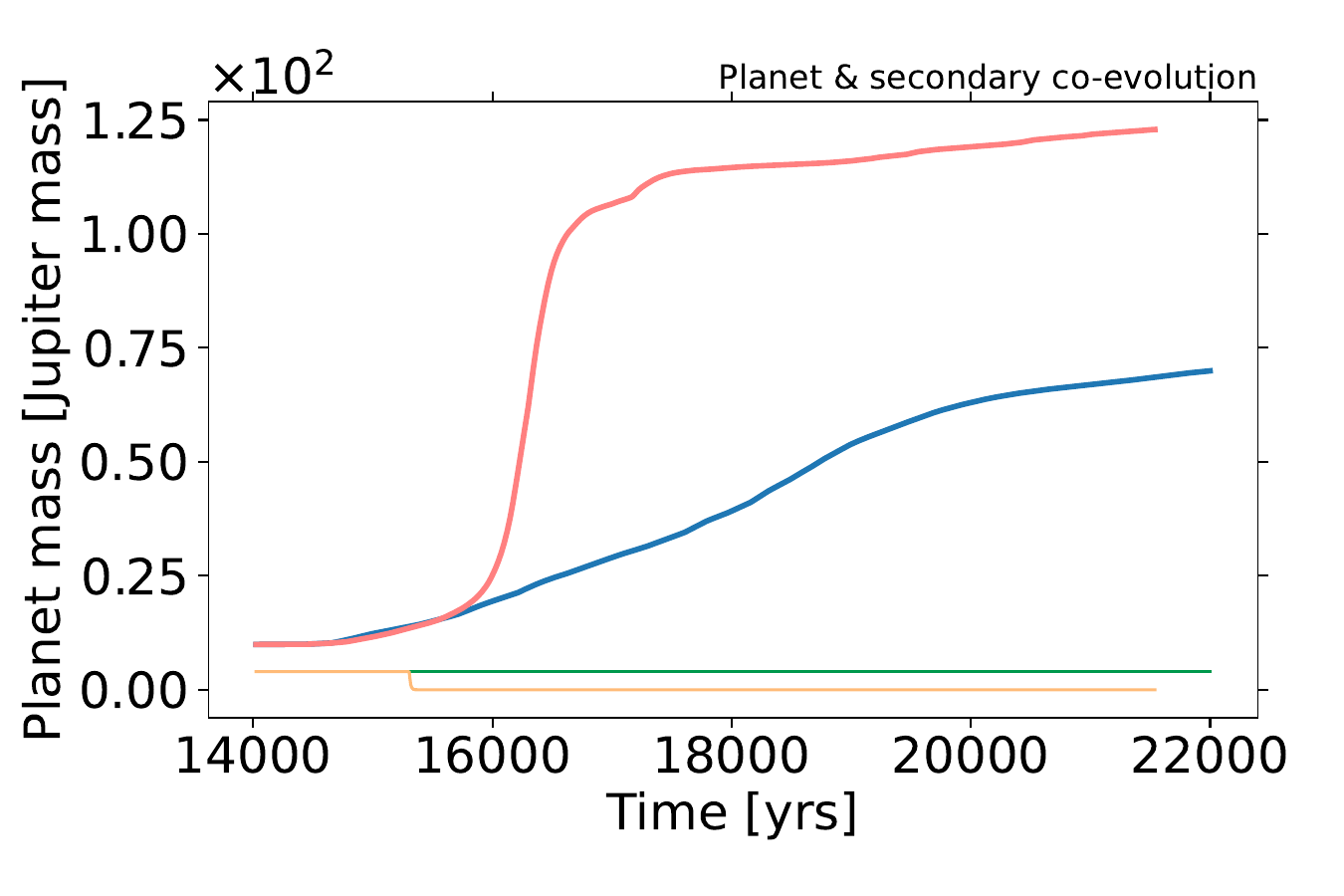}
    \caption{Comparison of system evolution for two binaries  different by the planet injection radius and the dust opacity  factor. {\em Left:} Separation  vs time (secondaries and planets are shown with thick and thin lines, respectively). {\em Right:} Binary and planet masses evolution. One of the planets is disrupted (cf. yellow line in the right panel). Note that early on, the secondary is comparable in mass to the planet, and their interactions are sufficiently strong to alter the end configuration of the binary. See \S \ref{sec:Binary_planet_co_dependent} for detail.}
    \label{fig:t_rm_compare}
\end{figure*}

Fig. \ref{fig:t_rm_compare} shows two examples of the same initial binary configuration, $M_{\rm s}=10\mj$, $R_{\rm in,s} = 150$~au, and the same planet mass, $M_{\rm p}=4\mj$, but one with the planet injected at 50 au and cooling rapidly ($f_{\rm op} = 300$), and the other injected at 80 au and cooling slowly ($f_{\rm op}=30$). Thick curves show the secondary radius (left panel) and mass (right panel), whereas thin curves show the same for the planets. Although the secondary eventually comes to dominate system evolution, Fig. \ref{fig:t_rm_compare} shows that {\em early binary growth may be strongly affected by gas giant planets in the system. } This comes about because the secondary may be just a few times more massive than the planets early on. For this reason, the end system configuration in the two simulations is very different. In the $f_{\rm op}=30$ run in Fig. \ref{fig:t_rm_compare}, planet contraction time is relatively long, and therefore the planet is tidally disrupted at time $\approx 15.2$~kyr (cf. the right panel of Fig. \ref{fig:t_rm_compare}) when it migrates to $\sim 12$~au. Its semi-major axis then evolves much slower, but its eccentricity undergoes a more significant evolution. In contrast, the rapidly cooling planet ($f_{\rm op}=300$) is able to migrate to $\sim 3.3$~au, where its migration stalls due to the inner boundary effects (cf. paper III).

\subsubsection{Not only S-type planets: an FFP and a P-type planet}\label{sec:Ptype_and_FFPs}

\begin{figure*}
    \centering
  \includegraphics[width=0.48\textwidth]{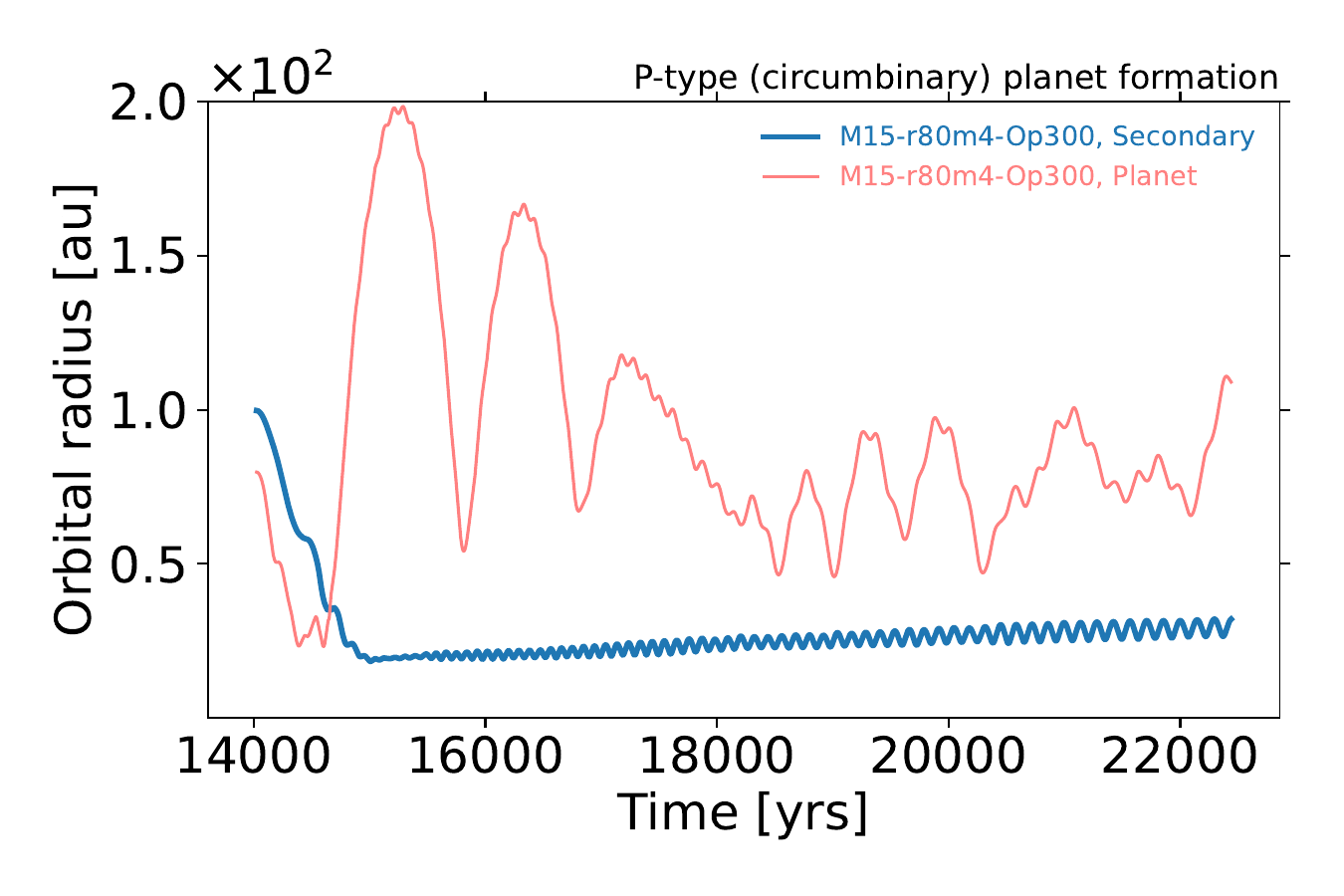}
   \includegraphics[width=0.48\textwidth]{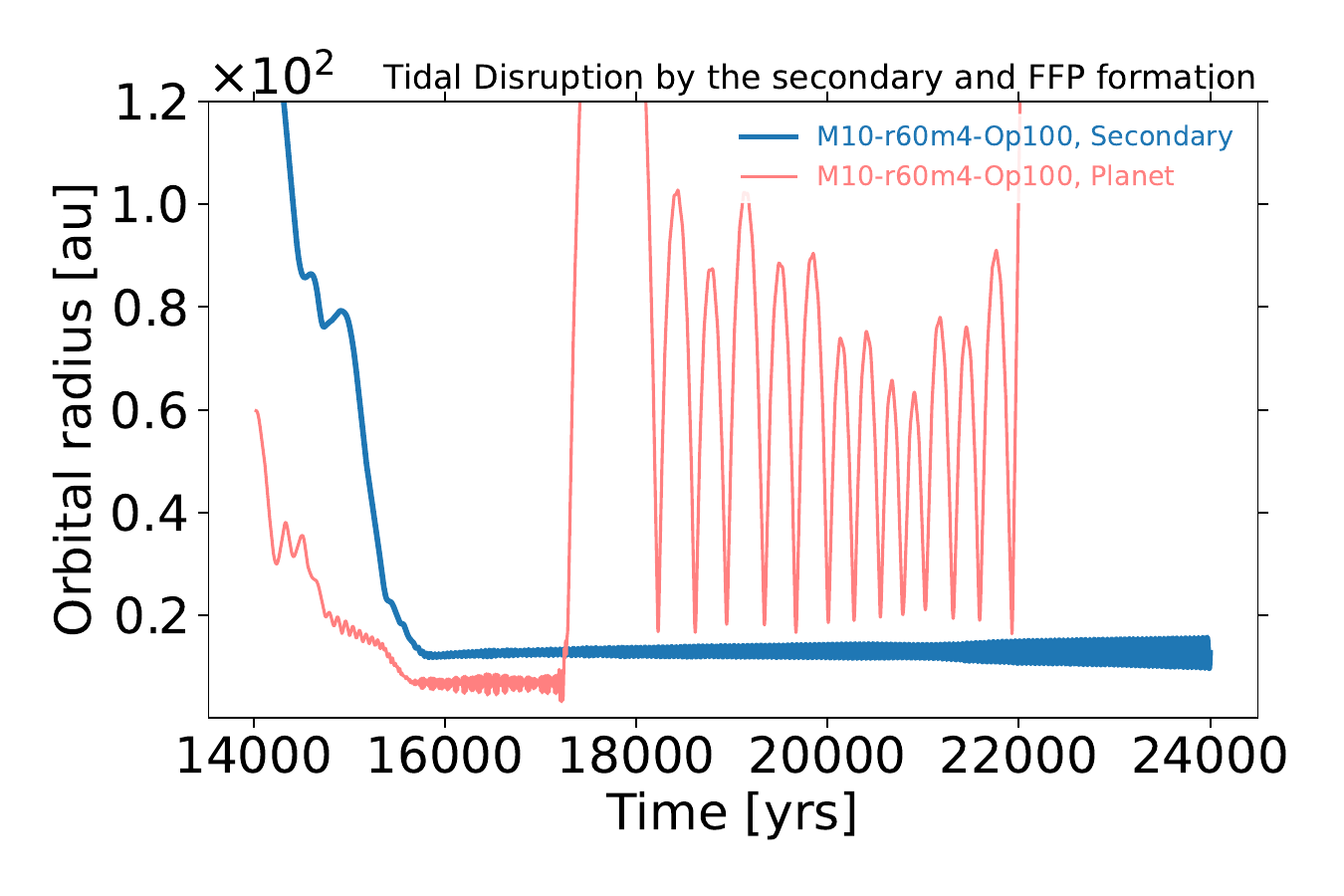}
    \caption{{\em Left:} Separation  vs time for the secondary and the planet in the case when the planet is perturbed onto a wide P-type (circumbinary) orbit. {\em Right:} Another case of a planet being perturbed onto a wider orbit. In this case, however, the distance of the closest approach between the planet and the secondary is only 0.3 au at about 17.3 kyr, so the planet is tidally disrupted. It then undergoes a sequence of close interactions until it is ejected as an FFP. See \S \ref{sec:Ptype_and_FFPs} for detail.}
    \label{fig:t_r_Ptype_FFP}
\end{figure*}

Since dynamics of planets and the secondary is quite stochastic in gravito-turbulent discs \citep{BaruteauEtal11,Rowther_20_stalled_GI_migration}, not all of the planets end up in S-type configuration. The left panel of Fig. \ref{fig:t_r_Ptype_FFP} shows a rapidly cooling planet undergoing a close interaction with the secondary that gives a significant velocity kick to the planet, sending it on a very eccentric orbit. The eccentricity of the planet gradually decreases, but that leads to planet migration resuming. By about $\sim 18$~kyrs, the planet migrates to the outer edge of the deep gap opened by the secondary in the disc. Its orbit, however, does not remain stable there due to constant kicks it receives from both the secondary and the disc, which itself is strongly evolving as the secondary continues to grow. 

The right panel of  Fig. \ref{fig:t_r_Ptype_FFP} shows an even more extreme example. The planet here is less rapidly cooling, and undergows an unusually close interaction with the secondary at time just longer of 17 kyr. At the closest approach, the distance between the two is only 0.3 au, and so the planet is tidally disrupted. Because the planet mass after the disruption is much smaller (the default post-disruption value of $3\mearth$, see \S \ref{sec:2D-1D}), its orbital eccentricity is not damped as strongly by the disc as in the left panel of the figure. The planet thus comes back repeatedly to experience rather close interactions with the disc, and is eventually ejected as an FFP.


\subsubsection{Planets in close binaries: statistics of end orbits}\label{sec:Planet_formation_statistics}

\begin{figure*}
    \centering
  \includegraphics[width=0.99\textwidth]{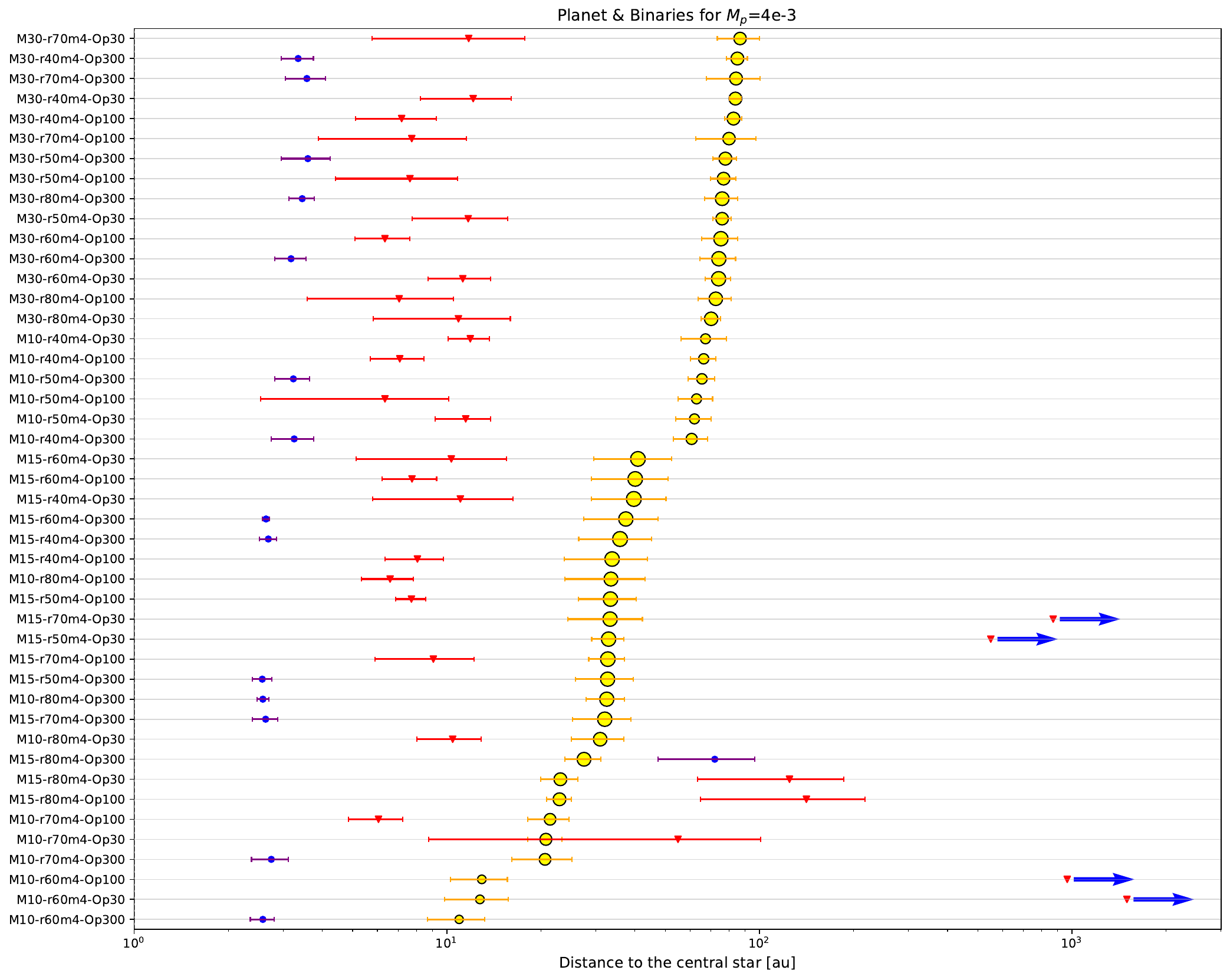}
    \caption{The popultion of planets in binaries formed in the 2D-1D simulations for three initial secondary star seed configurations shown in the two leftmost panels of Fig. \ref{fig:Binary_population}, presented in a similar fashion to observations (Fig. \ref{fig:TB_25}). In these experiments, planets of initial masses $M_{\rm p} =  4\mj$ are injected at five different distances from the primary star, $R_{\rm p} = 40, 50, 60, 70, 80$~au for each of the three binaries. The symbol colors and styles indicate the fate of the planets. Red triangles and blue circles correspond to planets that were tidally disrupted (leaving behind solid cores) or collapsed (survived as gas giants) instead. The results of analogous calculations for $M_{\rm p}=5\mj$ are shown in appendix Fig. B1.  Note that in longer term simulations, these systems can become more compact, and the secondary objects more massive, as discussed in \S \ref{sec:Implications_tightest_binaries}. }
    \label{fig:planets_in_binaries_population}
\end{figure*}

Fig. \ref{fig:planets_in_binaries_population} shows the results of all $M_{\rm p}=4\mj$ runs in the three binary systems explored in this section (the $M_{\rm p}=5\mj$ runs are presented in the Appedix \S B). The symbol colors and styles indicate the final mass of the planets: red triangles for those disrupted, and blue circles for survived gas giants. The size of the yellow circles is proportional to the mass of the secondary's final mass. Blue arrows indicate FFPs.

We see what rapidly contracting ($f_{\rm op}=300$) planets tend to survive as gas giants on S-type orbits, except for just one case, shown previously in the left panel of Fig. \ref{fig:t_r_Ptype_FFP}, where a P-type planet results. Slower contracting planets, especially those with $f_{\rm op}=30$, usually get tidally disrupted; those with $f_{\rm op} = 100$ tend to get closer in to the host star before (if) they are disrupted, because the planets are denser at the same moment in time. 

In paper III we found that very few higher mass planets (the most massive ones considered there was $M_{\rm p}=3\mj$) get ejected as FFPs, whereas planets less massive than $0.3\mj$ were usually ejected. Fig. \ref{fig:planets_in_binaries_population} shows a similar result: none of surviving gas giants are ejected as FFPs. On the other hand, many disrupted planets survive as S-type planets, unlike what was found in paper III. This is due to these cores being able to outrun the binary by {\em hitching the ride inside their parent gas giants}. Their progenitor giants are later disrupted to reveal the cores \citep[as in the single star simulations of, e.g.,][]{BoleyEtal10,ChaNayakshin11a}. Also to note is the fact that the widest binaries in Fig. \ref{fig:planets_in_binaries_population} never eject a planet, whereas the tightest ones do so more often.

\section{Observational implications}\label{sec:observational_implications}

\subsection{Formation of planets within very tight systems}\label{sec:Implications_tightest_binaries}

Our simulations show that \bref{the modern version of} Kuiper's GI can explain formation of planets in tight binary systems, overcoming the challenges faced by the classical planet formation models. The cornerstone of our scenario (papers I-III, and \S \ref{sec:the_model}) is the realisation that planet formation via GI may occur during, and even before, binary formation. This is a major departure from previous literature. That this scenario is actually necessary is most obvious for \bref{binaries} hosting gas giant planets and BDs. The mass budget to form these objects in situ, in \bref{circum-primary} discs smaller than $\sim 1-5$~au is simply unreasonable for such small discs (cf. the discussion in paper III for specific examples of HD 87646, HD 72892, HD 41004 and $\gamma$ Cephei). Here we showed that the Kuiper's hypothesis -- that small planets can also form via GI  -- can provide a natural explanation for the observed smaller planets. 

Comparing the observations (Fig. \ref{fig:TB_25}) with our suite of numerical simulations (Fig. \ref{fig:planets_in_binaries_population} and Appendix Fig. B1 (see online materials), one notes that the observed systems are more diverse in both mass and separation of the objects than our simulations. However, we are confident that this is an artefact of numerical limitations of our simulations and the finite parameter space we covered here, rather than an intrinsic challenge to our scenario. For example, for simplicity we artificially divided the initial fragments into planets and an oligarch. Experiments with a wider range of initial conditions, to be reported elsewhere, show that forming planets, BDs and stellar mass companions in the same disc is possible. Higher mass secondaries can be assembled in longer simulations, \bref{and the binary system separation shrinks compared to what is seen in Fig. \ref{fig:planets_in_binaries_population}}, especially if external mass deposition into the disc is ongoing.

\bref{In a similar vein}, planets in our simulations always finish at radii larger that $R\sim 2.6$~au. This is an artefact of the final radial range covered by the simulations (the inner radius is 1 au), and the outflow boundary condition which makes the planets to ``park'' at a few times the inner boundary. This was discussed in detail in paper III. As our discs are massive, planets are expected to migrate further in in realisitic disc very rapidly, i.e., on timescales of $\sim 10^4$~yrs \citep[e.g.,][]{NayakshinFletcher15,Nayakshin-23-FUOR}.

\subsubsection{HD42936, the tightest known system}\label{sec:HD42936} 

The tightest known planet-hosting binary is made up of $M_A = 0.9\msun$ and $M_B\approx 0.09\msun$ stars on a strongly eccentric orbit, $e=0.6$, with orbital separation of only $a_{\rm bin}\approx 1.2$ au \citep{Barnes_20_DMPP3,Stevenson_23_DMPP3}. The planet has a minimum mass of $2.7\mearth$ and is on an eccentric orbit with $e=0.4$ and $a_{\rm p}  = 0.066$ au \citep{Standing_26_DMPP_planets}. 
In addition to the usual challengest in making planets in tight binaries \citep[e.g.,][]{Thebault_15_Stype_binaries}, for HD42936, the circum-primary disc able to make the planet is inevitably too hot to permit dust existence, and it would also be very short lived. In \S D (online materials, appendix) we present a 1D disc calculation, showing that the model disc immediately heats up to midplane temperatures exceeding $10^4$~K because it undergoes the well known  thermal-viscous Hydrogen ionisation instability (TI hereafter) of protoplanetary discs \citep{Bell94,Nayakshin-24-classic-TI}. Such a hot disc has a very short viscous time: $\sim 90$\% of its gas (and dust, since its in a vapour form) is lost into the star within $\sim 100$~years. The resulting accretion rate is comparable to that of FU Ori outbursts \citep[e.g.,][]{Fischer-PPVII}; hence one would want to make the observed planet during one of such outbursts, if it formed in the circum-primary disc of the present configuration binary.

In our scenario, the small planet was made before the secondary, and it was most likely carried into the inner $\sim 0.1$ of the disc within a post-collapse gas giant. 
The giant lost its gas envelope in the hot inner disc. For examples of tidal disruptions of GI post-collapse planets leaving solid cores behind, see, e.g., \cite{NayakshinLodato12,Nayakshin23-FUORi-2}. In this scenario, the disruption is actually linked to FU Ori outbursts because the GI planet delivers a few $\mj$ worth of gas to $R \lesssim 0.1$~au of the host star, where this gas is deposited into the disc and ultimately powers the outburst \citep{Nayakshin-23-FUOR}. Since it is believed that most protostars have $\sim 0(10)$ FU Ori outbursts \citep{HK96,AudardEtal14}, and since they are most frequent in very young discs \citep[$t \lesssim 0.1-0.5$~Myr][]{VB06,VB10,Contreras-Pena-24}, this channel for small planet formation in tight binaries may well be frequent. Note that the planet in this picture was made by GI some $\sim 10^4$ yrs before the outburst in a cool outer disc, not where it is observed now.

\subsubsection{Kepler 1130}\label{sec:Kepler1130}

Here, a Solar-type primary ($M_A\approx 0.95\msun$) and the secondary with a minimum mass of $M_B\gtrsim 0.2\msun$ orbit each other at separation $a_{\rm bin} \approx 12$~au and a significant eccentricity, $e\approx 0.67$ \citep{Weiss_24_Keck_obs_planets}. The three confirmed small planets, with masses $\sim 0.2, 0.2, 0.4\mearth$, are on orbits with semi-major axis $a$ between $0.04$ to 0.06 au \citep{Valizadegan_22_ExoMiner_planets}. There is also a fourth candidate planet, with mass of only $M_{\rm p} \sim 0.033\mearth$ at $a \approx 0.032$~au \citep{Valizadegan_22_ExoMiner_planets}. 
The peri-centre of the binary orbit is only 4 au, so that the circum-primary disc would have been tidally truncated by the secondary at $\sim 1.5$~au \citep{Artymowicz_91_binaries,Artymowicz94}, depending on disc viscosity. 

The large eccentricity of the binary and the small disc size are the main obstacles to forming planets in this system. In \S D (appendix, online materials) we present 2D simulations of the circumprimary disc evolution in the system to detail the challenges, showing that the disc is hot, evolves rapidly, and excites a significant eccentricity to small planets embedded in it. It appears very unlikely that these planets could have grown via the standard scenario in this system. Kuiper's scenario suggests a more plausible route, in which three GI gas giants migrated into the inner disc and were all disrupted one after the other, releasing their cores into the inner disc.

\subsubsection{Other remarkable systems}\label{sec:other_systems}

Kepler 1027 binary consists of two solar-type stars on a strongly eccentric orbit, $e=0.79$, with orbital separation of only $a_{\rm bin}\approx 11.5$ au. The planet in the system has estimated mass $\sim 0.7\mearth$.
The disc in this system can be expected to be truncated at $R_{\rm tr} \sim 0.6-0.8$~au \citep{Artymowicz94}. As this system is even more eccentric, with a larger $q= M_B/M_A$ mass ratio than for Kepler 1130, we expect the planet formation challenges found for Kepler 1130 to be even more severe in Kepler 1027. 

Kepler 1505 is a pair of two solar-type stars with an extremely eccentric orbit, $e=0.97$, and peri-centre of the orbit of just $\approx 0.5$~au, implying a disc truncated at $\sim 0.15$~au. A planet with mass $\approx 0.7\mearth$ orbits the star at $a_{\rm p}=0.19$~au, formally just inside the unstable zone \citep{Holman_Wiegert_99}. As with HD42936 system, formation of the planet in the present binary configuration is a paradox, but should be possible through the \bref{modern} Kuiper's GI.

\subsection{Planet mass function in binaries}\label{sec:Implications_PMF_binaries}

\begin{figure}
    \centering
   \includegraphics[width=0.48\textwidth]{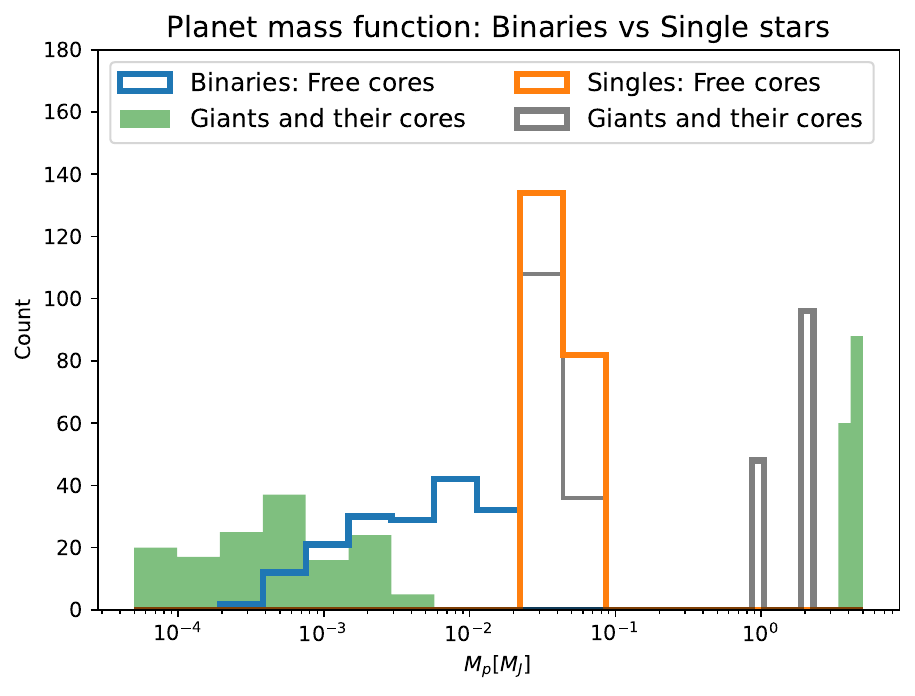}
    \caption{The histogram of the final masses of planets formed in the 2D-1D simulations in binaries and single star systems. For the binary system simulations, green shows gas giants and the cores inside them, whereas blue shows the masses of the free cores -- those released into the disc after disruption of gas giants. Gray and yellow show similar population but for simulations of planets in single star systems. Note that our simulations reproduce the puzzling observational trend from Fig. \ref{fig:Planets_in_binaries}: giants in binaries are more massive than they are in single star systems, whereas the inverse result is true for sub-Neptune planets (cores).}
    \label{fig:mass_function_histogram}
\end{figure}

We previously presented 2D simulations of planets evolving in single (\S \ref{sec:2D_TD_2planets_single_star}) and binary systems (\S \ref{sec:2D_TD_planets_in_binaries}), but we delayed a detailed \bref{comparative} discussion of solid core formation within the planets until this section. \bref{One challenge here} is the large parameter space of the models. Our 2D simulations are numerically expensive, and it is impractical to try and cover all of the relevant parameter space. Hence, we limited the  initial disc and system configuration parameter space to a dozen combinations times the three values of the dust opacity factor, $f_{\rm op}$. In our simple model for the internal evolution of the planet, this is sufficient to uniquely specify whether the planet is disrupted (and when/where)\footnote{If the planet was disrupted, then its mass was grown down to the ``dummy'' solid core mass of $3\mearth$ (see \S \ref{sec:2D-1D}). The dynamics of core-dominated planets in massive  GI discs is close to that of a test particle, at least during the short duration simulations such as ours.}.
However, to establish the actual mass of the solid core formed in a given \texttt{FARGO-ADSG} simulation, in our core growth model (\S \ref{sec:isolated_core_growth}
) we also need to specify the grain fragmentaion velocity, $v_{\rm fr}$, and the initial grain size, $a_0$, which expands the parameter space further.

\bref{To mitigate the parameter space challenge,} we use planet evolution tracks from \texttt{FARGO-ADSG}  single star (\S \ref{sec:2D_TD_2planets_single_star}) and binary system (\S \ref{sec:2D_TD_planets_in_binaries}) runs, computing $M_{\rm core}$ \bref{via post-processing} as described in \S \ref{sec:isolated_core_growth}. 

Here we assume $v_{\rm fr}=3$~m/s, and set the initial grain size to be a random number uniformly distributed in the log space between $10^{-2}$ and $10^{-1}$~cm. In total, we have 90 planets with initial mass of either 4 or $5\mj$ in the binary system simulations, and 30 planets with mass either 1 or $2\mj$ for the single star simulations. Running through the results of these 4 and 12 times, respectively, sampling the initial grain size randonly as explained above, we produce (a better populated) histogram of 360 planet migration experiments for each of these types of environment. 

Fig. \ref{fig:mass_function_histogram} shows the mass function of this population synthesis style post-processing of our 2D simulations of both single and binary star systems. Gray  histograms show the population of survived gas giants and their cores in the single star runs. The yellow histogram shows the population of cores freed of their gas envelopes by tidal disruption. Similarly, the green histogram shows the survived gas giants and the cores inside them for the binary runs, whereas the thick blue histogram is the population of free cores.  

The total number of gas giants surviving the disruption is similar for the single and binary runs, representing just shy of 50\% of the initial 360 GI planets. Their masses are different -- $1-2\mj$ and $4-5\mj$ for the single and binary discs, respectively. This, of course, is the key {\em assumption rather than a result} of our model: both discs and GI-formed gas giants in binaries should be more massive than they are in single stars. However, the core masses obtained in the simulations are {\em not assumed but computed}. 
Furthermore, we experimented with injecting $M_{\rm p}=4\mj$ planets in single star discs (end of \S \ref{sec:2D_TD_2planets_single_star}) and $M_{\rm p}=1-2\mj$ planets into the binary discs. These 30 additional runs indicate that our main conclusions stand as long as most injected planets are low mass in single discs and more massive in binary star discs.

Fig. \ref{fig:mass_function_histogram} shows that our theory correctly reproduces the trend seen in the data: the cores (gas giants) in binaries are less (more) massive than they are in single stars. This is the consequence of pre-collapse fragment contraction and dust sedimentation physics. As explained in \S \ref{sec:TD_basics}, more massive GI fragments may produce less massive cores because they contract more rapidly, and hence dust grains have less time to grow and sediment into massive cores \citep[e.g.,][]{HS08,VazanHelled12,NayakshinFletcher15}. 

Fig. \ref{fig:mass_function_histogram} also shows that cores inside gas giants are less massive than free cores, i.e., those released back into the disc via tidal disruption. This effect stems from the same physics explained just above. Giants that tend to survive are those that contracted most rapidly. Once their central temperature exceeds $\sim 2000$~K, they collapse, and cannot be tidally disrupted in the outer disc we study here. However, even before they collapse, their central regions become hot enough to vaporise dust, which precludes further dust sedimentation, and thus they have smaller cores.

\subsection{Partial suppression of planets in close binaries}\label{sec:Implications_planet_suppression_in_close}

\begin{figure}
    \centering
   \includegraphics[width=0.48\textwidth]{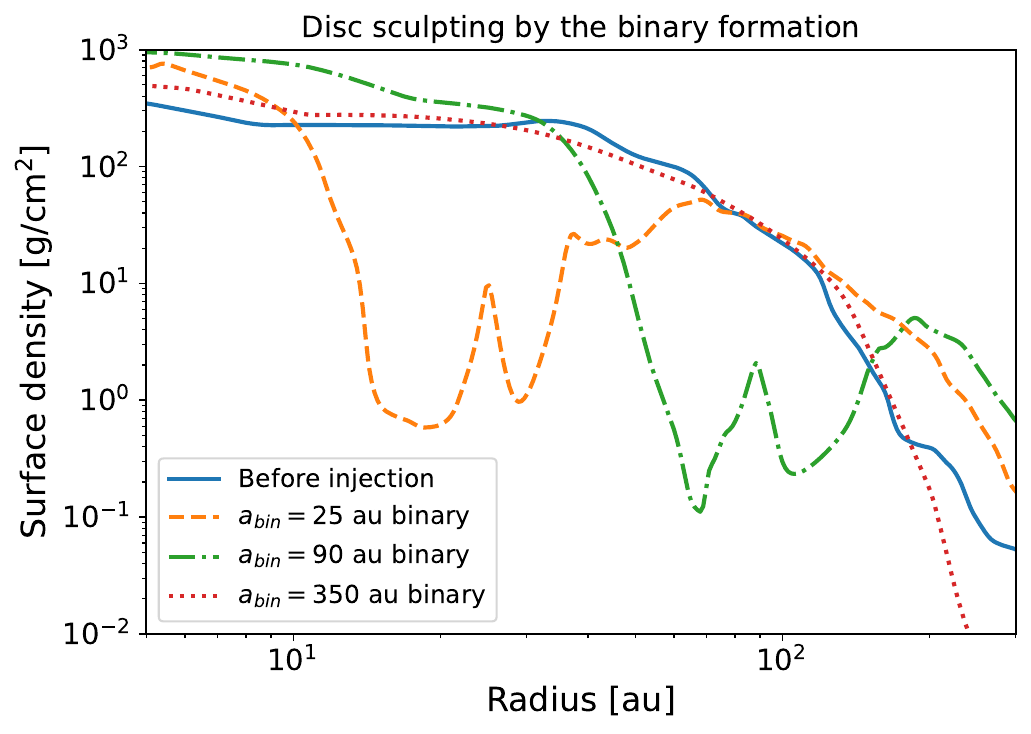}
    \caption{The effects of binary formation on the disc surface density. Close binaries $a_{\rm bin}\lesssim 100$~au remove the disc mass from the planet formation region at $R\sim 50-100$~au, whereas binaries wider than $\sim 300$~au leave this region mainly unperturbed. {\em Once close binaries form}, they suppress further planet formation, whereas wide binaries do not.}
    \label{fig:Sigma_in_binaries}
\end{figure}

Observations show that binaries closer than $a_{\rm bin}\sim 100$~au suppress planet formation \citep[][]{Kraus_16_planets_in_binaries,Moe_21_planets_in_binaries}. For example, \cite{Ngo_16_Friends_of_HJ} find that at binary separations $a_{\rm bin} \leq 50$~au, the multiplicity rate of Hot Jupiter hosts is $\sim 4$ times lower than that of field stars. Qualitatively similar conclusions are obtained by \cite{Ziegler_20_planets_in_binaries}, who studied a sample of TESS survey planet candidates. They find (their Fig. 8) that their tightest binaries ($a_{\rm bin}\leq 7$~au) suppress their small planets (which correspond in our paper to intermediate mass ones, $M_{\rm p}\sim 10-20\mearth$) even more. 

Planet formation suppression by binaries has a natural explanation in the CA theory -- every step in planetary growth, from pebbles to a gas giant planet, is much harder in the dynamic and shorter lasting environment of binaries \citep{Thebault_15_Stype_binaries,Venturini_26_planets_in_binaries,Nigioni_26_planets_in_binaries}. In papers I-III we pointed out that in GI, an alternative explanation is possible -- that the planets do form in binaries in great numbers, but most are ejected as FFPs. The more physically complete model we developed in this paper shows that the situation is more nuanced.

Fig. \ref{fig:planets_in_binaries_population} and Appendix Fig. B1 show that only the closest separation binaries eject planets, and mainly the {\em remnants} of the planets that were disrupted at relatively wide separations, $R\gtrsim 10-15$~au (the $M_{\rm p}=4\mj$ case mainly, Fig. \ref{fig:planets_in_binaries_population}). Rapidly contracting planets tend to avoid tidal disruption and are adept in outrunning the secondary (Fig. B1), surviving as gas giant S-type planets. This is the reason (paper III and \S \ref{sec:Implications_tightest_binaries}) why GI can form planets even in the tightest of binaries where CA struggles. 

Despite this, GI planet formation for both core-dominated (small) planets and gas giants is {\em partially} suppressed in close binaries. To understand this, we need to consider what may happen in these systems on timescales longer than  the $\sim 10$~kyrs our simulations cover. Fig. \ref{fig:Sigma_in_binaries} shows the azimuthally averaged disc surface density prior to the secondary injection into the disc  with the solid blue curve. This is the initial condition for all of our ``binary formation'' simulations (see the right panel of Fig. \ref{fig:Initial_discs}).

The dashed and dot-dash curves in Fig. \ref{fig:Sigma_in_binaries} show the disc surface density at the end of two of our binary formation simulations from \S \ref{sec:2D_binaries}, one that formed a close, $a_{\rm bin}\sim 25$~au, and the other an intermediate separation, $a_{\rm bin}\sim 90$~au, binary, respectively. The local peaks in $\Sigma$ at $R\approx 25$ and 90~au correspond to the circum-secondary discs of the respective binaries. The dotted curve in Fig. \ref{fig:Sigma_in_binaries} shows $\Sigma$ for an additional simulation that emulates a wide binary formation. Here, we injected a very massive initial seed, $M_{\rm s} = 0.1\msun$ on a very wide, $R_{\rm in,s} = 400$~au, orbit. During the 35 kyr, this wide proto-binary grew in mass slightly and shrunk to $a_{\rm bin}\sim 350$~au. 

For all of the three binary systems in Fig. \ref{fig:Sigma_in_binaries}, the secondary tends to empty out the region immediately around it by accreting the gas, and also by the tidal torques pushing the gas away. However, what this disc sculpting by the secondary does to the continuing GI planet formation is strongly dependent on the size of the binary's orbit. Fig. \ref{fig:Sigma_in_binaries} demonstrates that close binaries empty out the region where planets are expected to form (tens to $\sim 100$~au). Hence, {\em close ($a_{\rm bin} \lesssim $ tens of au) binary formation terminates GI planet formation}. On the other hand, wide binary formation leaves the GI-planet forming region intact.

Summarising, in close binaries, planets formed before the binaries stand a decent chance of surviving as S-type planets, but further formation of planets is difficult. This explains why GI can form S-type planets even in very tight binaries, and yet their frequency may be suppressed with respect to single star systems. This is not so for wide binaries, as they leave the planet-forming region intact. Hence, our theory predicts a partial suppression of GI planet formation in close binaries but not in wide binaries.

\subsection{Wide orbit circum-binary planets}\label{sec:Ptype}

Fig. \ref{fig:Sigma_in_binaries} indicates that for the tightest of the binaries, $a_{\rm bin} \leq 25$~au,  $\Sigma$ is slightly enhanced at $R\gtrsim 80$~au. Further, in realistic systems, external mass deposition beyond the binary orbit may continue, re-supplying the planet-forming region with new gas. Thus, the closest of binaries may continue to hatch GI planets {\em in the circumbinary disc} after formation.

To gain some insight, we explored the dynamics of such planets in the following 16 experiments. We selected one of the tightest binaries formed in the runs presented in \S \ref{sec:2D_binaries}, i.e., the one with initial parameters $M_{\rm s}=10\mj$, $R_{\rm in,s}=100$~au. At time $t=20$~kyr, $a_{\rm bin}$ shrank to $\approx 18$~au. We restart the simulation at this time, and inject a circum-binary planet with $M_{\rm p}=5\mj$ at the distance of $R= 3, 4, 5 $ or $6\times a_{\rm bin}$. The planets were injected at four different azimuthal positions, $\phi_0 = 0, \pi/2, \pi, 3\pi/2$,  and the simulations were continued in exactly the same way as described in \S \ref{sec:2D_TD_planets_in_binaries}, following the cooling tracks with $f_{\rm op} = 100$.

\begin{figure}
    \centering
   \includegraphics[width=0.48\textwidth]{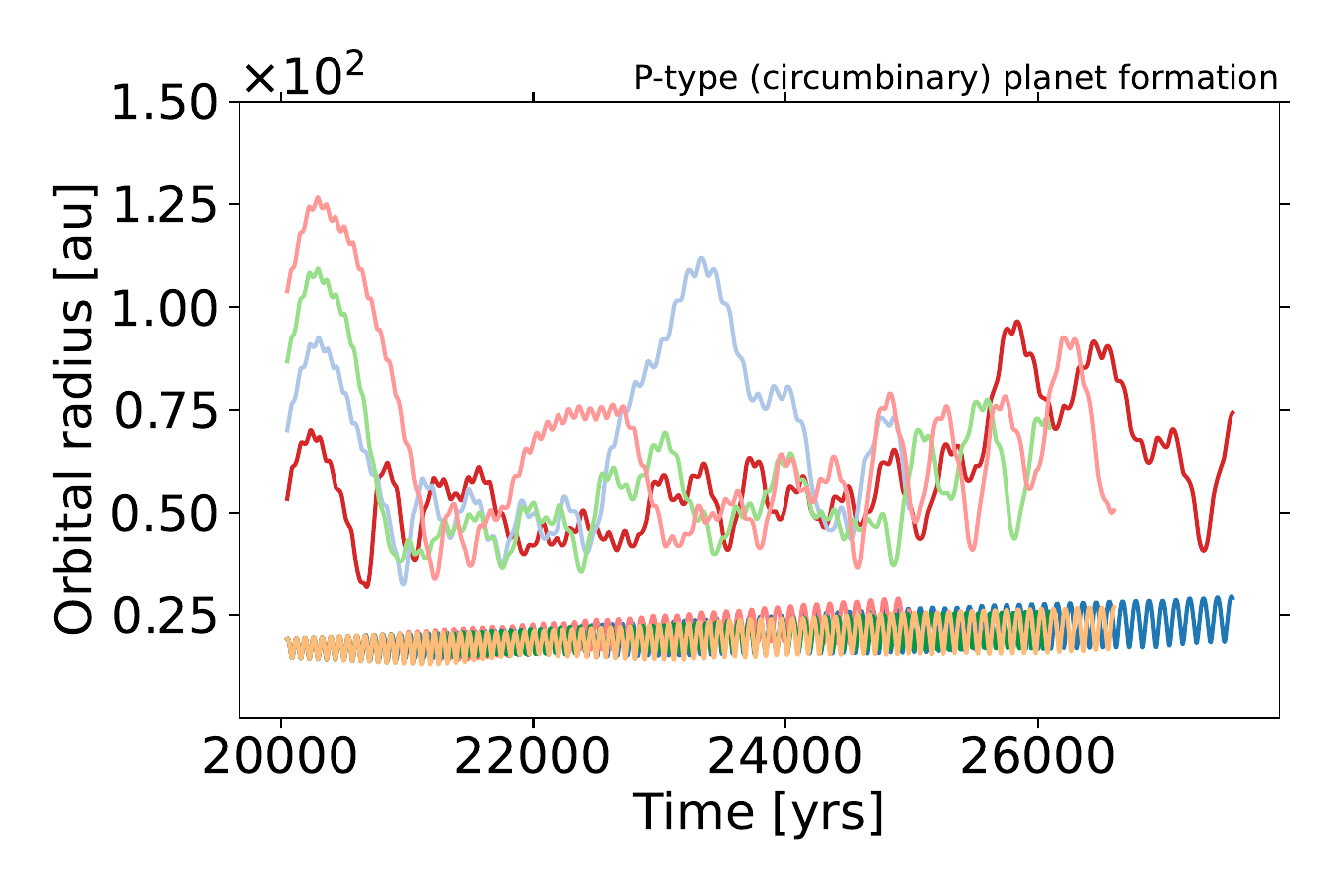}
    \caption{Orbital evolution of 4 planets initialised in the same circum-binary configuration as described in \S \ref{sec:Ptype}. This shows that Kuiper's scenario may also produce wide orbit P-type binary planets. }
    \label{fig:t_r_Ptypes}
\end{figure}

Fig. \ref{fig:t_r_Ptypes} shows the orbital radius evolution of the planets and their secondaries for $\phi_0=\pi$. Similar to the case shown in the left panel of Fig. \ref{fig:t_r_Ptype_FFP}, the planets get locked into a stochatsic quasi-equilibrium in which they receive outward and inward kicks from the secondary and the disc, oscillating on orbits with $a\sim 3-5$ times $a_{\rm bin}$, hence being just outside the outer \cite{Holman_Wiegert_99} instability zone. This equilibrium is the mode -- only one of the 16 planets was ejected as an FFP. None of these were tidally disrupted\footnote{Although we note that such dynamic evolution as this may strip pre-collapse planet envelopes by violent hydrodynamical planet-disc interaction through envelope ablation or over-heating \citep[e.g.,][]{VazanHelled12}, which we do not take into account in this paper.}. The end conclusion is that circumbinary GI planet formation does not enhance S-type planet presence, but it does predict wide orbit ($a\sim$ tens of au) circumbinary planets.

We must also mention that, if our numerical grid could be extended to much smaller scales, and if further mass deposition into the disc was permitted, it is possible that our tightest binaries would shrink even more. While we do not attempt to simulate this here, it is qualitatively clear that binaries with separation smaller than a few au are unlikely to prevent GI disc fragmentation on scales of $\sim 100$~au. Circumbinary GI-made planets around binaries smaller than a few au could be quite abundant.

\subsection{Wide binaries encourage formation of GI gas giants/BDs and tiny planets}\label{sec:wider_binaries_encourage_planets}

Ever since \cite{Zucker02_giants_in_binaries}, it is apparent that presence of massive gas giants and BDs may actually be encouraged if a stellar companion on a wide ($a_{\rm bin} \gtrsim 100-300$~au) orbit exists \citep{FC_BG_21}. For instance, \cite{Ziegler_20_planets_in_binaries} notes that the multiplicity rate of their gas giant planet candidate hosts is $\sim 3.5$ times higher than that of field stars at binary separations between 200 and 1000 au. This giant-planet boost may be even more significant at wider $a_{\rm bin}$ (cf. their Fig. 8). Tantalisingly, this effect does not extend to the intermediate mass planet candidates, which show stellar multiplicity rates (for $a_{\rm bin} > 200$~au) comparable to that of field stars.
Similar enhancement in the binarity fraction of gas giants orbiting M-dwarf stars is starting to emerge \citep{Messamah_26_planets_in_binaries}. For gas giants on short period (less than 10 days) orbits around M-dwarf stars, \cite{Gan_26_planets_in_Mdwarfs} finds a factor $\sim 6$ increase in the binarity rate for $a_{\rm bin}$ exceeding 100 au.

In the context of GI theory, these observations have a natural explanation. Wide binaries leave the planet-forming region of the disc relatively unperturbed (Fig. \ref{fig:Sigma_in_binaries}). We argued that binary discs are more massive than their single star counterparts, so they can form more GI planets and BDs. In fact, \cite{Cadman_22_triggered_fragm_binary,Teasdale_25_trig_fragm} find that wide orbit secondaries may trigger fragmentation in discs that would not fragment around single stars. Our simulations also predict that massive GI planets have small cores (\S \ref{sec:Implications_PMF_binaries}), hence the presence of small cores (but not large) in wide binaries should be also enhanced compared to that in single star systems.

\subsection{Global suppression of intermediate mass planets, but not gas giants?}

The separation-integrated multiplicity rate of giant-planet hosts is higher than that of intermediate ($M_{\rm p}\sim 10 \mearth$) mass planet hosts \citep[e.g.,][]{FC_BG_21,Michael_24_Binary_GAIA}. These differences between giant and intermediate mass planet hosts are even more apparent for binaries with $50< a_{\rm bin} <1000$ au and close-in planets, for which the binarity rate of giant planet hosts is up to one order of magnitude higher than that for intermediate mass planet hosts, and can even exceed that of field stars \citep{Ngo_16_Friends_of_HJ,Fontanive_19_giants_in_wide_binaries,Moe_21_planets_in_binaries}. 

These observational results are puzzling in the framework of the CA planet formation scenario. If cores with mass $M_{\rm p}\sim 10 \mearth$ are needed to make gas giants, then to have more gas giants we must have more cores. Further, gas giant planet  formation is always more restrictive in CA compared to lower mass planets; for instance, it requires more massive discs \citep{IdaLin04a,MordasiniEtal12}. CA population synthesis modelling shows 
that gas giant planet formation in binaries is suppressed more  than that of smaller planets \citep{Nigioni_26_planets_in_binaries,Venturini_26_planets_in_binaries}. 

In contrast, in this paper we show that forming more massive gas giants via GI simulataneously implies making less massive cores \bref{(due to the physics of dust sedimentation inside GI fragments)}. It is perfectly plausible in the GI scenario to enhance the gas giant population yet suppress the intermediate mass planets. Further, in our picture the binary discs are more massive than those of single stars, so disc-mediated planet migration may push the planets closer to their stars in binaries, perhaps explaining why close planets are so sensitive to host's binarity \citep{Gan_26_planets_in_Mdwarfs}.

\subsection{Planet-binary orbital alignment}\label{sec:orbit_alignment}

\cite{Christian_22_planet_binary_alignment} found that orbits of transiting planet candidates and binaries wider than $a_{\rm bin}\sim 100$~au tend to be aligned. \cite{Lester_23_Stype_planets_alignment} extended this for binaries with $a_{\rm bin} < 100$~au. \cite{Zhang_26_alignment_of_planets} finds that S-type planets are split on a well aligned and a more inclined populations. Significantly, the
misaligned population only becomes evident in binaries with periastron distances $>$ 40~au, while binaries with close-in or eccentric stellar companions with peri-astron distances $\leq 40$~au show a good planet-binary alignment. 

This emerging observational evidence for alignment of planets and close binary systems is very significant. First of all, it is reminiscent of the orbital alignment in triple star systems, as discussed in the previous section, hinting that the two populations may indeed form through a similar process.

Second, orbital alignment of planets and binaries indicate that planets and binaries most likely formed in the same gas disc, and that the process that shrank binary separations must not disturb S-type planet(s) orbital orientation. This rules out binary shriniking through stochastic N-body interactions (flybys) in stellar clusters, since such interactions would alter binary orbital plane in general. 

Planet-binary orbit alingment also demands S-type planet formation to be very rapid, i.e., definitely faster than a 1 Myr, since observations show that by that age the binary separation distribution is already consistent with that of present day binaries \citep[see][]{Offner_23_binaries_review}. 

Interestingly, \cite{Xiao_26_planetary_inclinations_multies} find that the transiting planetary systems and distant gas giant planets are moderately well aligned, similarly to what is found for the planet-binary alignment. This is natural in our scenario for binary formation. The secondary stars are simply ``more successful'' planets, i.e., GI fragments that managed to accrete much more gas either because they were more massive at birth, there was more gas in the disc, they had less competition for that gas, or all of the above.

\subsection{Caveats}\label{sec:caveats}

As discussed in the Introduction (and in greater detail in section 3 of paper II), there are many quantitative uncertainties about the process of disc fragmentation, especially the properties of the fragments. Simulations in the field show that the outcome of disc fragmentation can vary very strongly, resulting in planets, BDs, or stellar mass companions to stars. While our simulations are a significant step forward in incorporating the realistic physics of internal fragment evolutions in multi-D simulations, this is only the first step. For example, we neglected GI fragment irradiation by the disc. This is an important effect that can slow down fragment contraction and even completely unbind the fragment \citep[e.g.,][]{VazanHelled12,NayakshinFletcher15,Schib_25_dipsy_2}. 

Accordingly, while we consider our results very promising, it is incorrect to say that we {\em show} that disc fragmentation results in formation of the observed planets in binary systems, or the binaries themselves. A more accurate statement is this.  Within the scope of current uncertaties in the GI scenario, there exists parameter space, and a logical set of assumptions (such as binary discs and fragments being more massive than they are in single star discs), that leads to systems with properties reminiscent of currently observed population and statisics of planets in tight binary systems.  The importance of this result is that, in comparison, Core Accretion struggles to make such systems. 

Future GI simulations should be greatly improved in both the disc and fragment physics, and also in the scope of system parameters, e.g., the mass of the central star, disc initial conditions, etc. Predictions of these simulations should be compared with observations in a more systematic manner to test our scenario further.

\section{Conclusions}

Here we presented 2D simulations of planet formation in tight binary systems that follow the ideas we presented in papers I-III and \cite{Lee_26_planet_feedback}. For the first time, the simulations include the physics of dust sedimentation inside GI fragments and their possible tidal disruptions. These two processes have been hypothesised by \cite{Kuiper51b} to result in formation of small core-dominated planets. Our main key {\em assumption} is that GI-born planets in binary systems start off massive ($\sim 4-5\mj$), whereas in single star systems, GI planets tend to be less massive. We find that, with this assumption, the scenario produces a powerful  framework for understanding of all types of planets in S-type (satellite-type) configuration within tight binary systems. 

The value of planets observed in binaries goes far beyond these systems. We believe that (1) Binaries provide us with a laboratory dominated by the modern version of Kuiper's GI, where Core Accretion plays at best a supporting role. (2) Planets in binaries provide pivotal constraints on the inner workings of disc fragmentation and what becomes of the fragments. In the future, these constraints may help us build a predictive theory of planet and BD formation in single star systems.



\section{Acknowledgement}

SN and LZ acknowledge support from the COST Action CA22133 PLANETS.
LZ is supported by a scollarship awarded jointly by the China Scholarship Council (CSC)  and the University of Leicester.  This research used the ALICE High Performance Computing facility at the University of Leicester, and the DiRAC Data Intensive service at Leicester, operated by the University of Leicester IT Services, which forms part of the STFC DiRAC HPC Facility (\href{www.dirac.ac.uk}{www.dirac.ac.uk}). 

\section{Data availability}

The data obtained in our simulations can be made available on reasonable request to the corresponding author.

\bibliographystyle{mnras}
\bibliography{../../nayakshin}

%
%

%
%
%
%
%
%
%
%
%
%
%
%
%
%
%
%
%
%
%
%
%
%
%
%
%


\newpage
\appendix
\centerline{{\bf NOTE: Appendices to appear online only}}

\section{Core formation experiments}\label{sec:appendix_ioslated_cores}

\begin{figure*}
    \centering
    \includegraphics[width=0.32\textwidth]{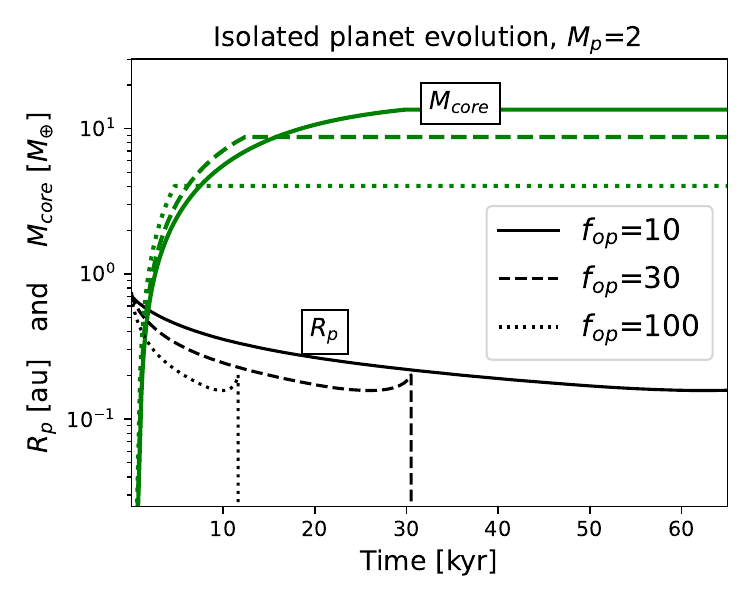}
    \includegraphics[width=0.32\textwidth]{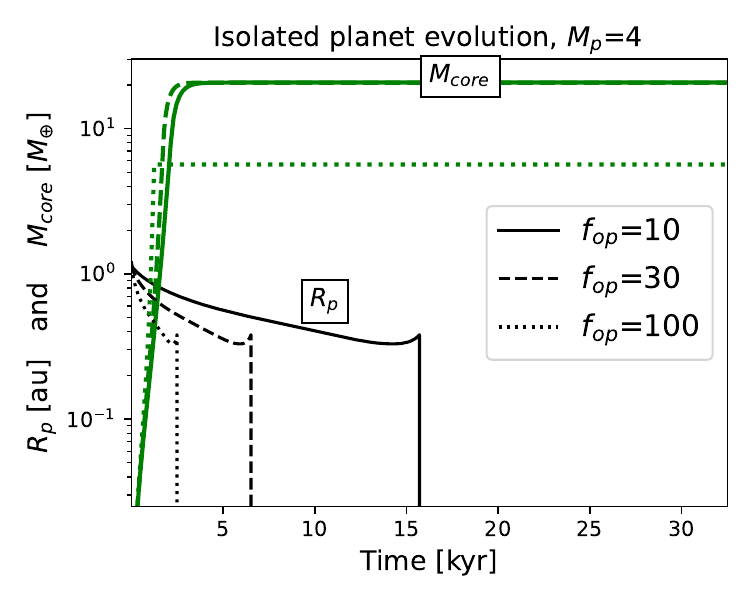}
    \includegraphics[width=0.32\textwidth]{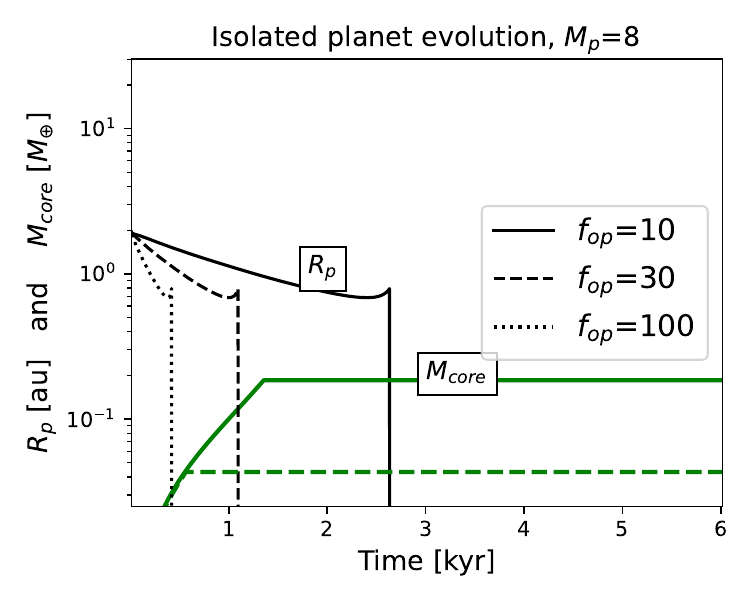}
    \caption{Similar to Fig. 7 but with initial grain size and dust fragmentation velocity both increased by an order of magnitude.}
    \label{fig:isolated_core_appendix}
\end{figure*}

In Fig. \ref{fig:isolated_core_appendix} we present similar calculations as shown in Fig. 7 in the main text, but here increasing the initial grain size and the dust fragmentation velocity, both by a factor of 10 from their values in Fig. 7. We see that the respective assymptotic core mass is somewhat larger than in Fig. 7, since core growth can proceed more rapidly, but the effect is relatively small.

\section{Planet formation in close binaries}\label{sec:App_Mp5}

\begin{figure*}
    \centering
  \includegraphics[width=0.99\textwidth]{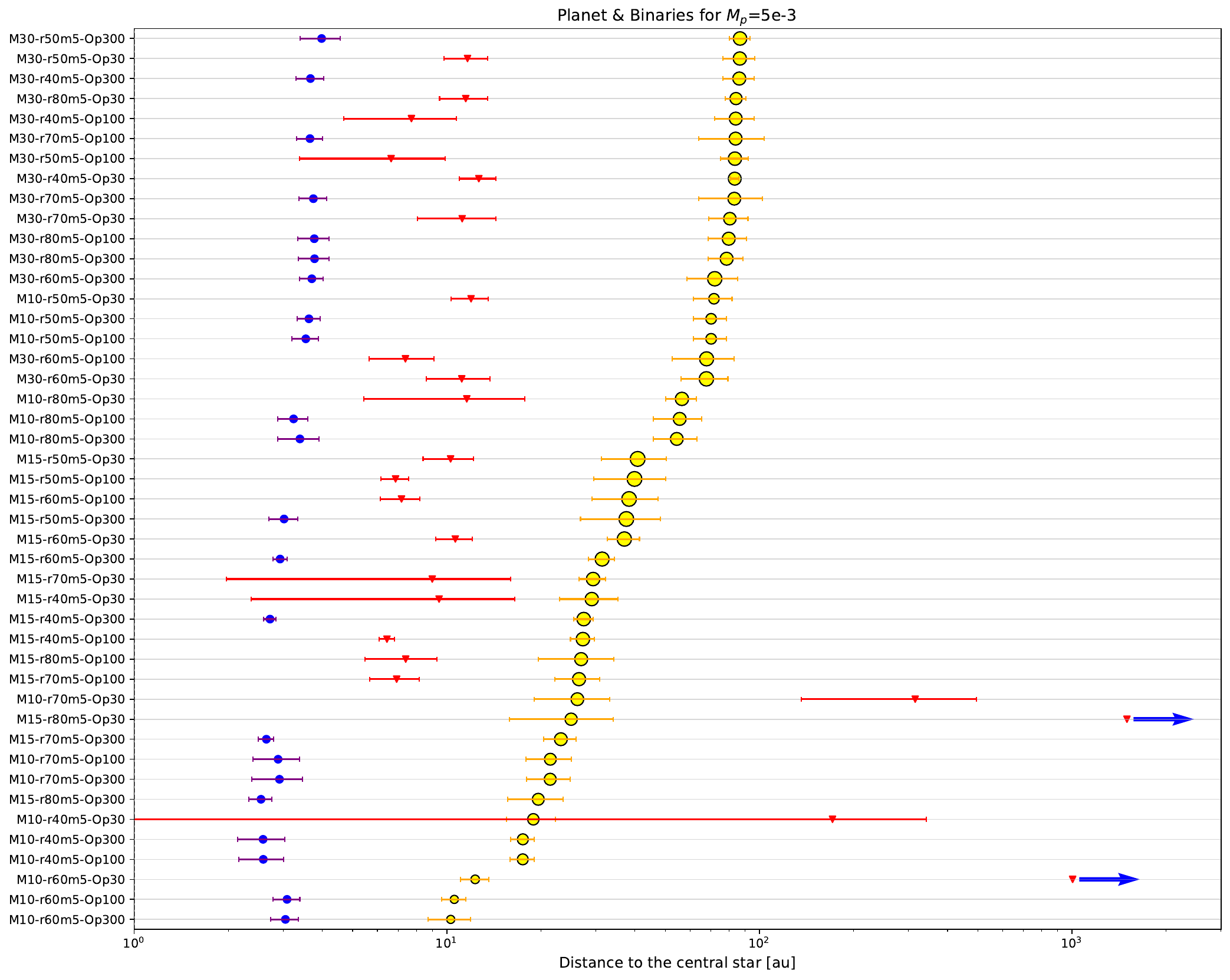}
    \caption{The popultion of planets in binaries formed in the 2D-1D simulations for three initial secondary star seed configurations. Same as Fig. \ref{fig:planets_in_binaries_population} but for initial planet mass $M_{\rm p} = 5\mj$.}
    \label{fig:planets_in_binaries_Mp5}
\end{figure*}

In \S 7.2 we presented simulations of planet formation in binaries with three representative initial configurations, and a range of initial planetary orbits. The initial planet mass was set to either 4 or $5\mj$, and the final configuration of the planetary and binary orbits for the case of $M_{\rm p}=4\mj$ was shown in Fig.15, and discussed in \S 7.2.3. Here in Fig. B1 we present the same but for $M_{\rm p} =5\mj$. Comparing this with Fig. \ref{fig:planets_in_binaries_population}, we observe that more massive planets shown in Fig. \ref{fig:planets_in_binaries_Mp5} are significantly more likely to avoid tidal disruption, and survive as an S-type gas giant planets than their equivalents for $M_{\rm p}=4\mj$. This is expected because the more massive planets contract more rapidly.

\section{Low mass fragments in the binary disc}\label{sec:Mp_1_2_binary}

\begin{figure}
    \centering
    \includegraphics[width=0.47\textwidth]{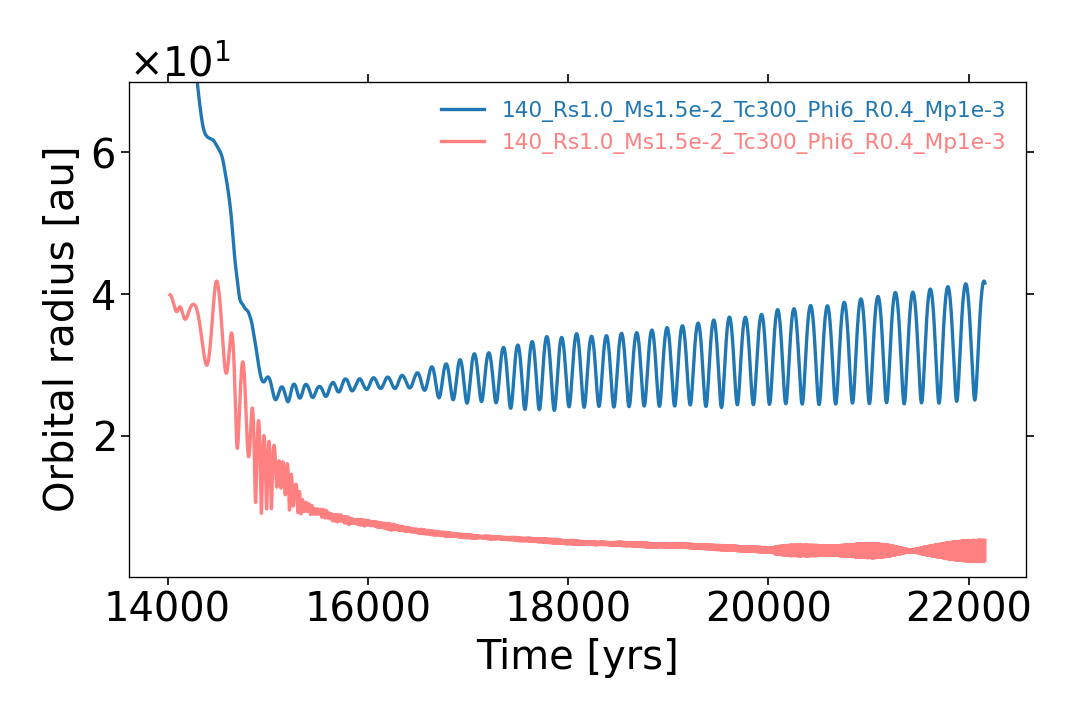}
    \includegraphics[width=0.47\textwidth]{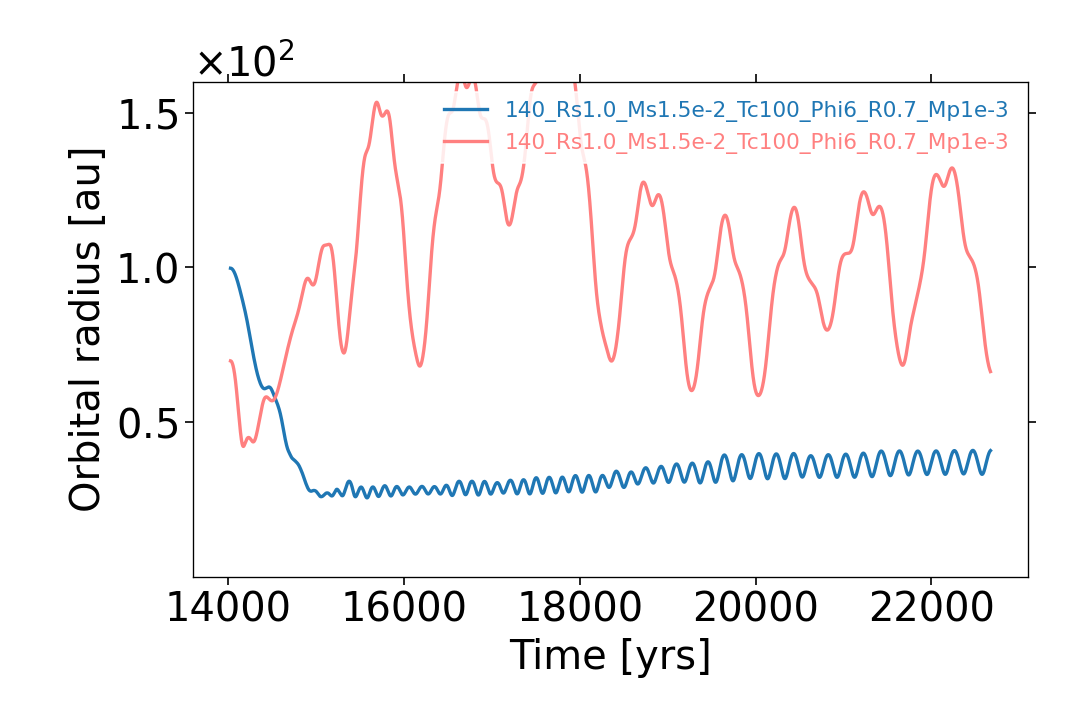}
    \includegraphics[width=0.47\textwidth]{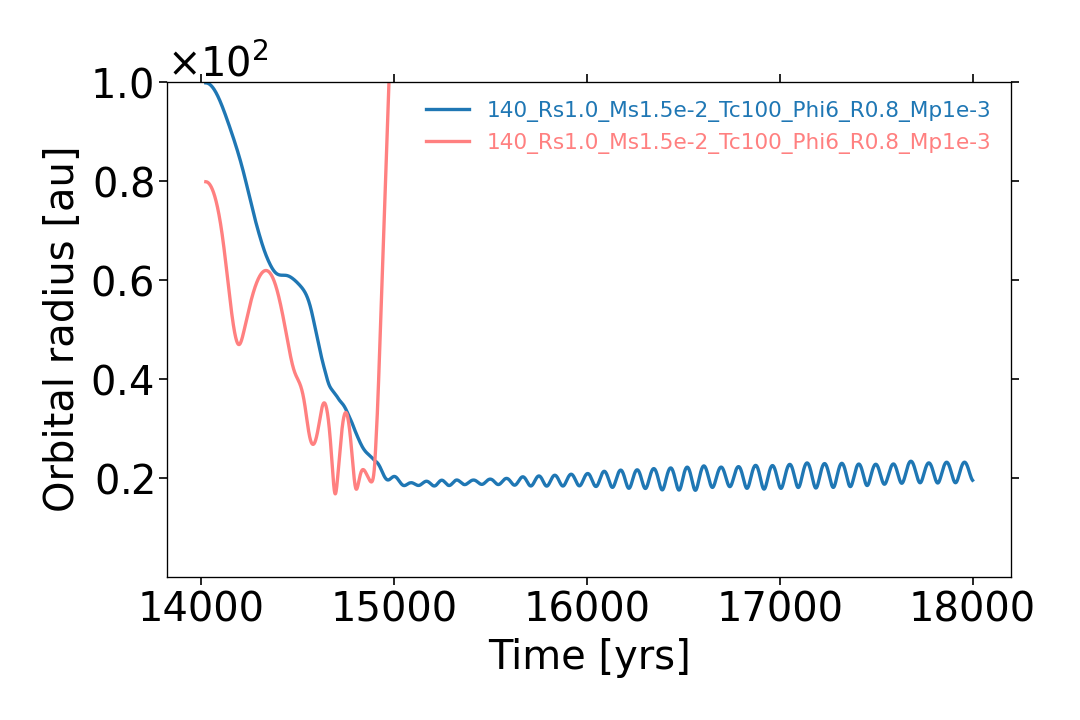}
    \caption{Examples of simulations analogous to those from \S \ref{sec:subsection_2D_planets_binaries} but for $M_{\rm p}=1\mj$ planet. Only one of 10 simulations (the top panel) resulted in an S-type planet, the rest are either ejected as FFPs or put on a wide circumbinary orbit. See text in appendix \S C (online) for detail.}
    \label{fig:m1r40-op300}
\end{figure}

\bref{A key assumption of our scenario is that initial fragment mass in binary system discs is higher than it is in single planet discs. Specifically, we assumed $M_{\rm p} = 4$ and $5\mj$ in \S \ref{sec:subsection_2D_planets_binaries}. Without repeating all of the experiments presented here, we resimulated the cases $M_{\rm s} = 15\mj$ and $R_{\rm in,s}=100$~au, $f_{\rm op} = 100$ and $300$, for two lower planet masses, $M_{\rm p} = 1$ and $2\mj$. This corresponds to 20 additional simulations.

For $M_{\rm p}=1\mj$, only one of 10 runs, M15-r40m1-Op300, resulted in a massive core delivered into an S-type configuration in a tight binary, $a_{\rm bin} = 34$~au (see the top panel in Fig. \ref{fig:m1r40-op300}). The fragment is tidally disrupted in this case, leaving behind $M_{\rm core} = 12\mearth$ in $a\approx 4$~au orbit with eccentricity of $\approx 0.5$. It is possible that the core would migrate into the sub-au region by the time the disc is dispersed, although that depends on disc viscosity and other assumptions about the system. The rest of $M_{\rm p}=1\mj$ experiments resulted in the planet being ejected from the system as an FFP (cf. M15-r80m1-Op100 shown in the bottom of Fig. \ref{fig:m1r40-op300}) or put on a wide circumbinary orbit (e.g., see the middle panel in Fig. \ref{fig:m1r40-op300} for the case M15-r70m1-Op100). This is consistent with the results of \cite{Zhang_26_planets_in_binaries}, paper III, where we found that low mass gas giants, $M_{\rm p}\lesssim 1\mj$, struggle to evolve into S-type planets. For these low mass giants, the secondary star catches up with them before they migrate sufficiently close to the primary, and hence they are ejected. 4 out of 9 such $M_{\rm p}=1\mj$ planets were tidally disrupted in the simulations presented in this section.}

\bref{Heavier giants, $M_{\rm p}=2\mj$, are less likely to be ejected. Out of 10 experiments, 4 were ejected or put on wide P-type orbits. The planets that survive are in S-type configuration, but at wider binaries than for $M_{\rm p} =4 $ and $5\mj$. Only two of them resulted in a binary with $a_{\rm bin}< 50$~au. The most compact binary is shown in Fig. M15-r60m2-Op300, with $a_{\rm bin}=42$~au. The planet in this case has been disrupted, has $M_{\rm core}=9.8\mearth$, and is in orbit $a\approx 4$~au and $e\approx 0.3$.}

\bref{Summarising, low mass gas giants injected into the binary disc can produce S-type massive gas cores, $M_{\rm p} \sim 10\mearth$, but this occurs rather infrequently. Lower mass gas giants tend to be ejected as FFPs whereas intermediate gas giants result in a mixed bag outcomes. In agreement with paper III, planets need to be more massive, $M_{\rm p}\gtrsim 3\mj$, to reliably outrun the embryo of the growing secondary, and produce an S-type planet.}

\section{HD42936, the tightest known system}\label{sec:HD42936_appendix}

\begin{figure*}
    \centering
    \includegraphics[width=0.98\textwidth]{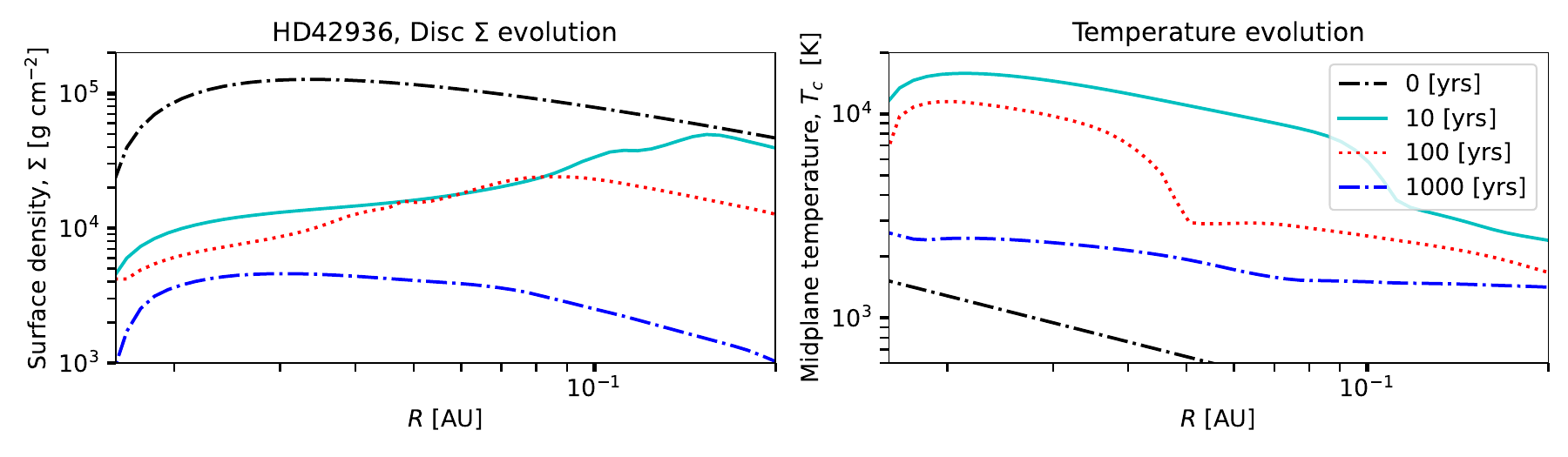}
    \caption{Disc evolution in HD42936 computed with an azimuthally symmetric 1D code (see \S \ref{sec:HD42936}). Right panel: disc surface density at several times, as indicated in the Left panel, which shows the corresponding disc midplane temperature profiles. The disc is too hot for dust to exist, and is accreted onto the central star very rapidly.}
    \label{fig:HD42936}
\end{figure*}

This champion tightest planet-hosting binary is made up of $M_A = 0.9\msun$ and $M_B\approx 0.09\msun$ stars on a strongly eccentric orbit, $e=0.6$, with orbital separation of only $a_{\rm bin}\approx 1.2$ au \citep{Barnes_20_DMPP3,Stevenson_23_DMPP3}, making this system the tightest binary system currently known to host an S-type planet in the \cite{Thebault_25_planets_in_binaries} catalogue. The planet is discovered through RV observations and has a minimum mass of $2.7\mearth$ and is on an eccentric orbit with $e=0.4$ and $a_{\rm p}  = 0.066$ au around the primary \citep{Standing_26_DMPP_planets}. There is an additional candidate planet with $M_{\rm p} \approx 1\mearth$ and $a_{\rm p}\approx 0.04$~au, but more observations are needed to confirm the planet \citep{Standing_26_DMPP_planets}.

Making the planet(s) in this sytem is an extreme challenge for any planet formation theory {\em if} the planet is made after the binary system took its current configuration. In addition to the well known challenges of forming planets in tight binaries \citep[e.g.,][]{Thebault_15_Stype_binaries}, for extremely tight systems such as HD42936 there is another one: the circum-primary disc able to make the planet(s) is inevitably too hot to permit dust existence, and it would also be very short lived. 

We present a 1D disc calculation to show this. We use the code of \cite{Nayakshin-24-classic-TI} that uses vertically-integrated thermal balance equations \citep{Hameury98-alpha,Lasota01-Review} to model thermal-viscous Hydrogen ionisation instability (TI hereafter) of protoplanetary discs \citep{Bell94} that may power some of the FU Ori outbusts of young stars. Assuming rocky composition, and given the minimum mass of the planet, we require at least $1\mj$ gas disc to aid formation of the planet.  The pericentre of the binary orbit is $1.2 (1-e) \approx 0.5$~au, thus we can expect the circum-primary disc to be truncated \citep{Artymowicz94} at $R_{\rm tr}\sim 0.2$~au. Following the common practice, we simulate the evolution of the circumprimary disc with a reflecting outer boundary \citep[e.g.,][]{Rosotti_18_binary_discs,Venturini_26_planets_in_binaries,Nigioni_26_planets_in_binaries} at the truncation radius, $R_{\rm out}=0.2$~au. Our computational domain extends from $R_*=2\rsun$ to $R_{\rm tr}$. We assume that $\Sigma(R)\propto (1- \sqrt{R_*/R})R^{-1}$ at $t=0$, and the total disc mass is $1\mj$, whereas the disc midplane temperature is given by the irradiation from the central star. The disc viscosity follows that inferred from 3D ideal MHD simulations \citep{Hirose15,Scepi-18-TI-alpha}, see \cite{Nayakshin-24-classic-TI} for detail.

Fig. \ref{fig:HD42936} shows several snapshots of disc surface density and disc midplane temperature. Since the initial $\Sigma$ exceeds $\Sigma_{\rm max}$ required for triggering TI \citep[section 2.4 in][]{Nayakshin-24-classic-TI} at $R\lesssim 0.1$~au, the disc heats up to $T\gtrsim 10^4$~K immediately. The corresponding viscous time is in years, which fuels an FU Ori like accretion outburst on the primary, with an accretion rate initially exceeding $10^{-4}$\MSunPerYear. This quickly subsides, but TI outbursts continue for a while, and by $\sim 100$~yrs $\sim 90$\% of initial disc mass is lost into the primary star. As the disc temperature exceeds silicates dust vaporisation temperature everywhere inside the simulated disc, the metals in the disc are accreted by the star as well. By $10^3$~yrs, only $\sim 1$\% of initial gas and metal mass remains in the disc. Note that our 1D disc calculation did not include disc heating by the shocks driven by the eccentric secondary, which would increase the disc temperature even further, as we shall see in \S \ref{sec:Kepler1130}. 

\section{Kepler 1130 system}\label{sec:Kepler1130_appendix}

The binary is comprised of a Solar-type primary ($M_A\approx 0.95\msun$) and the secondary with a minimum mass of $M_B\gtrsim 0.2\msun$ (the binary orbital plane inclination is not known at the moment), orbiting each other at separation $a_{\rm bin} \approx 12$~au and a significant eccentricity, $e\approx 0.67$ \citep{Weiss_24_Keck_obs_planets}. The primary is graced by three confirmed small planets, with masses $\sim 0.2, 0.2, 0.4\mearth$, on orbits with semi-major axis $a$ between $0.04$ to 0.06 au \citep{Valizadegan_22_ExoMiner_planets}. There is also a fourth candidate planet, with mass of only $M_{\rm p} \sim 0.033\mearth$ at $a \approx 0.032$~au \citep{Valizadegan_22_ExoMiner_planets}. 
The peri-centre of the binary orbit is only 4 au, so that the circum-primary disc would have been tidally truncated by the secondary at $\sim 1.5$~au \citep{Artymowicz_91_binaries,Artymowicz94}, depending on disc viscosity, and this is the main challenge in forming planets in this system.

Here we present 2D simulations of circum-primary disc dynamics in Kepler 1130. The initial surface density of the disc follows $\Sigma(R)= \Sigma_0 (R_0/R)^{1.5} \exp[-R/R_{\rm cut}]$, normalised such that the initial mass of the gas disc is about $9\mj$. Here $R_{\rm cut}=10$ and $R_0 = 1$~au. As in papers II-III we use the one zone approximation for radiative cooling of the disc in the vertical direction. The binary is initialized with the present day parameters of Keppler 1130. 

Here our grid extends from $R_{\rm in}=0.2$~au to $R_{\rm out} =40$~au with $400\times 460$ approximately square cells, with a radial spacing uniform in $\log R$. The simulations are performed in the non-inertial frame centred on and moving with the primary star.  We will find below that a large fraction of the circum-primary disc is hotter than 800 K, therefore we assume that the disc is sufficiently ionised \citep{Gammie96,ArmitageEtal01} to support MRI \citep{BH98}, and thus we set the disc viscosity parameter $\alpha = 0.01$ \citep[e.g.,][]{Hirose15,Scepi-18-TI-alpha}. Our simulations include the full viscous stress tensor and the associated disc heating.

\begin{figure*}
    \centering
    \includegraphics[width=0.32\textwidth]{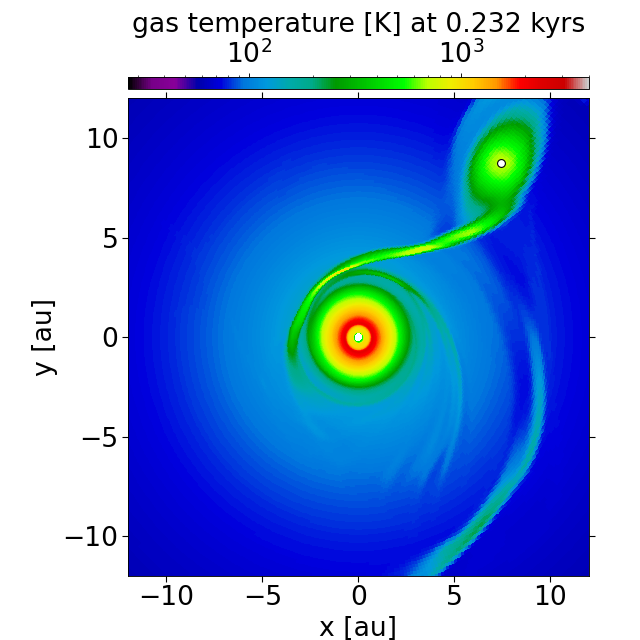}
    \includegraphics[width=0.32\textwidth]{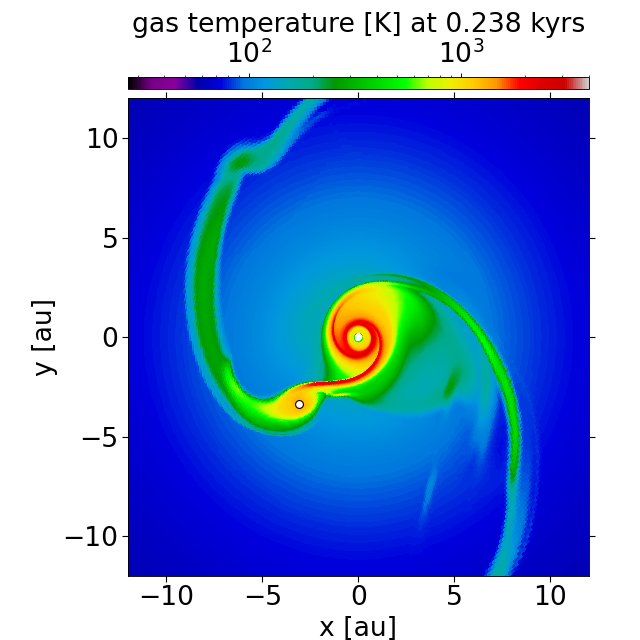}
   \includegraphics[width=0.32\textwidth]{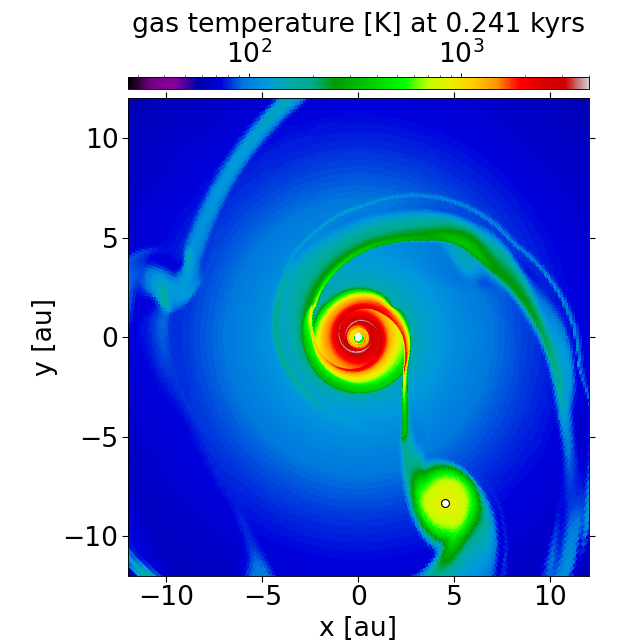}
    \caption{Disc temperature for three times around the Kepler 1130 binary pericentre passage. White dots with black edges indicate the secondary. Note that shocks driven by the secondary torques heat the circum-primary disc to the temperature exceeding 2,000 K.}
    \label{fig:2D_temperature}
\end{figure*}

Fig. \ref{fig:2D_temperature} shows three snapshots of the disc midplane temperature enveloping the sevenths binary pericentre passage (one orbit corresponds to $\sim 40$ years). The grid is centred on the primary, which is moving in the lab frame in responce to the secondary and the disc gravitational forces. The secondary is in the centre of the smaller disc. We observe that as the binary passes the pericentre, the circum-primary disc is heated to over 2,000 K in the inner few au. This indicates that planetesimal formation in the inner few au is very unlikely already due to thermal constraints: dust particles in the disc are vaporised. 

As the result of the disc being so hot, it looses  mass very rapidly by accretion onto the primary. The viscous time is
\begin{equation}
    t_{\rm visc} = \frac{1}{\alpha \Omega} \frac{R^2}{H^2} \approx 2,000 \text{ yr } \alpha_{-2}^{-1} T_{2000}^{-1}\, (R/1\text{ au})^{1/2}\;,
    \label{tvisc2D}
\end{equation}
where $T_{2000} = T/2000$~K, $\alpha_{-2}=\alpha/0.01$.

\begin{figure*}
    \centering
    \includegraphics[width=0.48\textwidth]{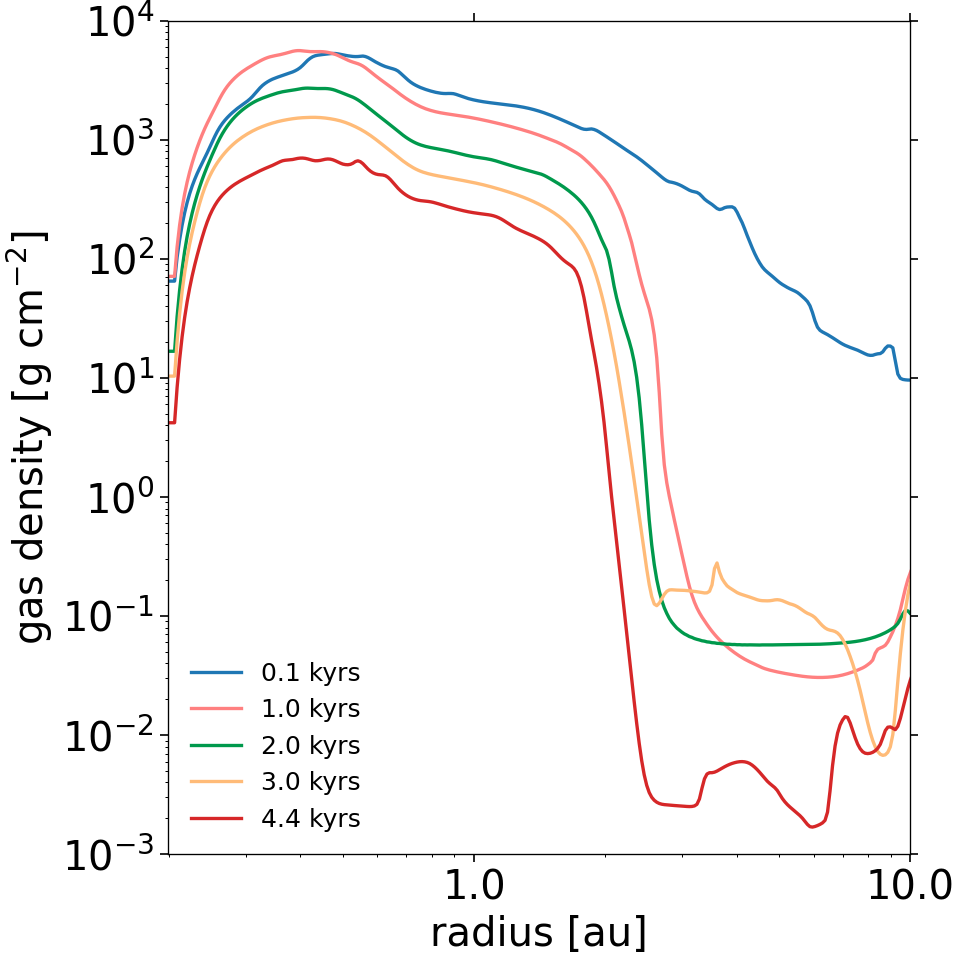}
    \includegraphics[width=0.48\textwidth]{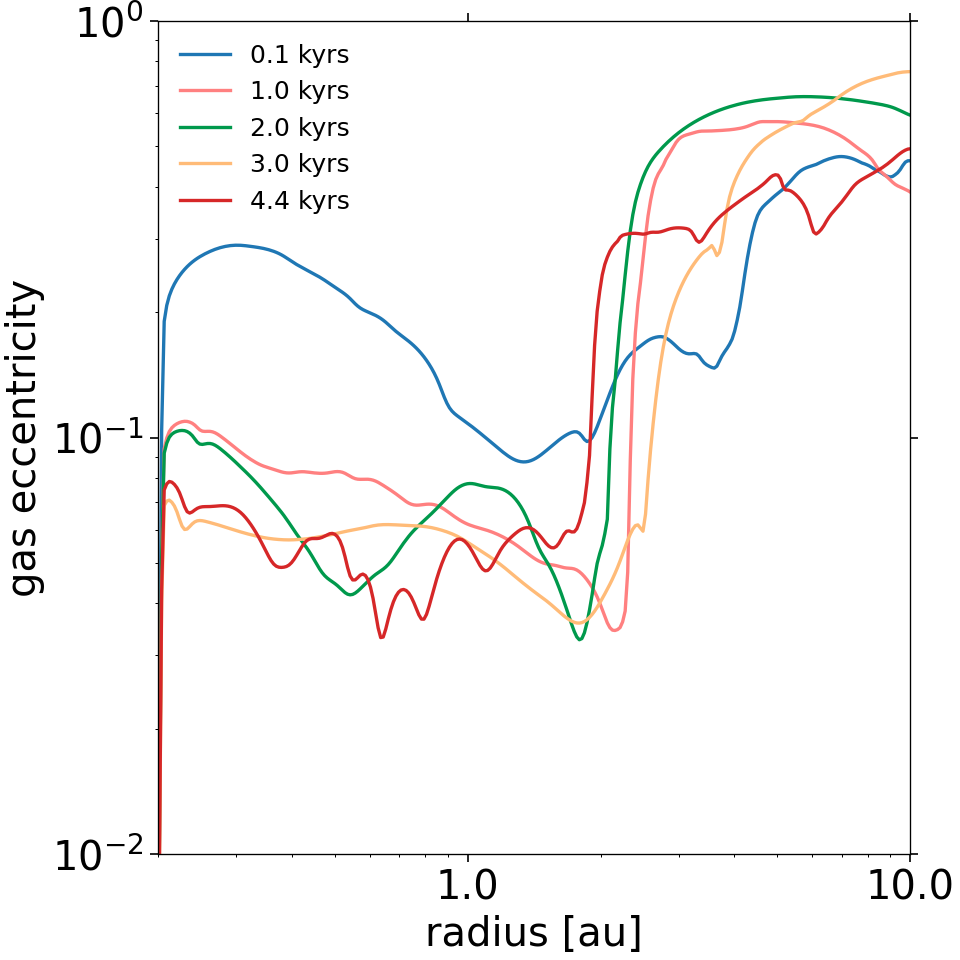}
    \caption{Azimuthally averaged disc surface density (Left) and eccentricity profiles (Right).}
    \label{fig:circum_primary_disc}
\end{figure*}

\begin{figure}
    \centering
    \includegraphics[width=0.48\textwidth]{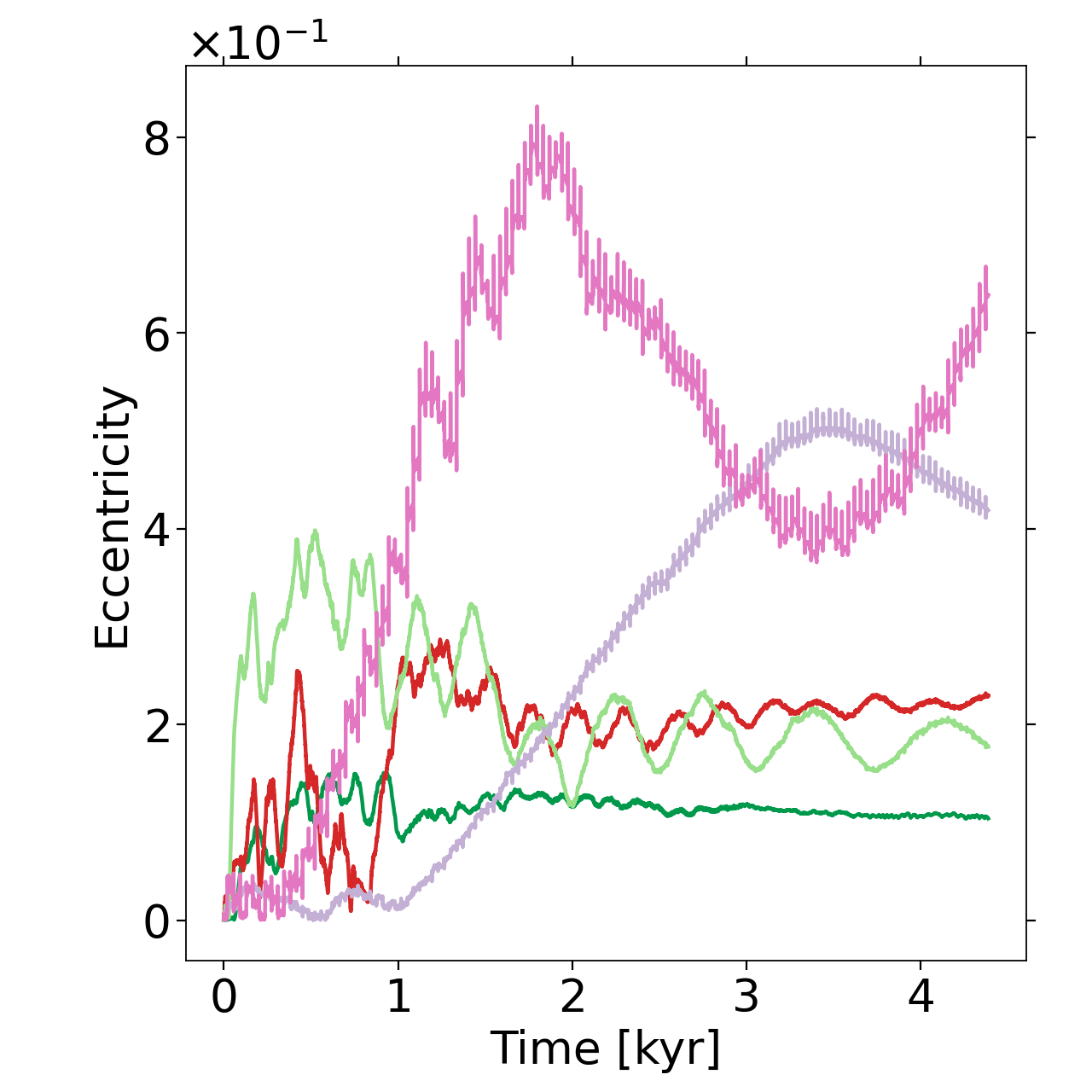}
    \caption{Eccentricity evolution of the planets in the simulations.}
    \label{fig:planet_ecc}
\end{figure}

Fig. \ref{fig:circum_primary_disc} shows several snapshots for the azimuthally averaged disc surface density and eccentricity profiles. The secondary star truncates the disc strongly to $R\approx 2$~au. The violent shocks driven by the secondary pump the circum-primary disc eccentricity rapidly to an azimuthally averaged value of $\sim 0.05-0.1$. Planetesimal formation and further growth in such an environment is very unlikely. Assuming that planetesimals collide with velocities $\Delta v = \xi_{\rm coll} e v_k$, where $v_k = (GM_*/R)^{1/2}$ is the circum-primary Keplerian velocity, yields
\begin{equation}
    \Delta v \approx 1\hbox{ km/s } (e/0.1)\, (\xi_{\rm coll}/0.3)\;,
    \label{Deltav_coll}
\end{equation}
which is sufficintly large to break up even $\sim 10^3$~km sized bodies.   Our simulations also included 16 very small planets with masses all set to $M_{\rm p} = 10^{-8} \msun$ to test dynamics of such small bodies in the circum-primary disc. The planets are sufficiently low mass to be effectively test particles, as their (softened) mutual gravitational interactions do not affect their or stellar dynamics. We placed the planets on circular orbits around the primary at the start of the simulations, with planet orbital radii ranging from $R=0.2$~au to 2~au. Planets with initial semi-major axes exceeding 1.4 au were ejected to be Free-Floating Planets (FFPs; although we do not focus on the topic here at all). Planets on smaller orbits remained bound to the primary during the simulations, but all developed significant eccentricity, none smaller than $\sim 0.1$ averaged over the course of the simulations. As an example, eccentricity evolution for planets 2,4,6,9 and 12 with initial orbital radii $R= 0.25, 0.35, 0.5, 0.8, and 1.2$~au, respectively, are shown in Fig. \ref{fig:planet_ecc}.

\begin{figure}
    \centering
    \includegraphics[width=0.48\textwidth]{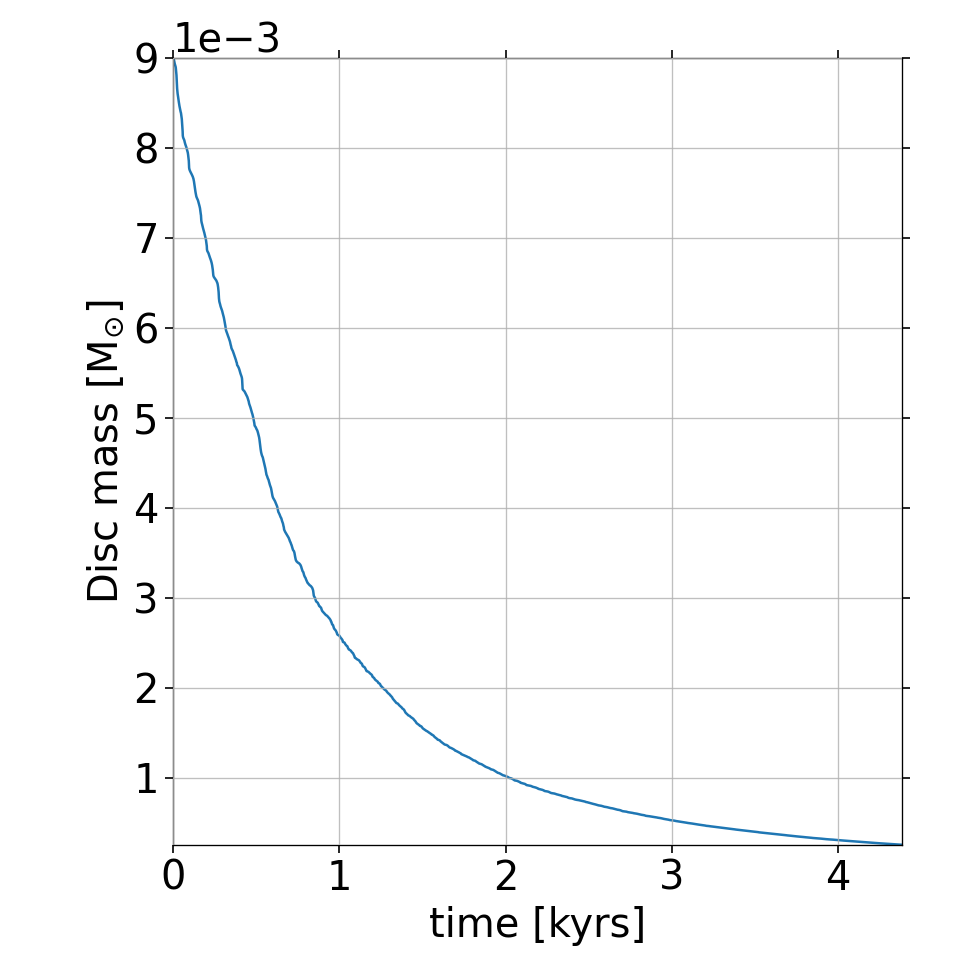}
    \caption{Integrated disc mass (from 0.1 to 40 au) vs time.}
    \label{fig:discmass}
\end{figure}

Fig. \ref{fig:discmass} shows time evolution of the total disc mass (integrated from the inner to the outer boundary of the computational domain). We see that the disc mass decreases very rapidly, in approximate agreement with eq. \ref{tvisc2D}.

We conclude that planet formation by either Core Accretion or disc fragmentation (GI) in the circum-primary disc of Kepler 1130A is not feasible after the secondary star Kepler 1130B present at its current orbital configuration.

\bsp	
\label{lastpage}
\end{document}